\documentclass[11pt]{article}
\usepackage[T1]{fontenc}
\usepackage[utf8]{inputenc}

\usepackage[a4paper,margin=2.5cm]{geometry}

\usepackage[pdfusetitle,hidelinks]{hyperref}
\usepackage{extarrows}
\usepackage{enumitem}
\usepackage{placeins}
\usepackage{array}
\usepackage{tikz}
\usetikzlibrary{trees}
\usetikzlibrary{decorations.pathmorphing}
\usetikzlibrary{decorations.markings}
\usetikzlibrary{arrows.meta,decorations.pathreplacing,calc}
\usepackage{bm}

\RequirePackage[numbers,sort&compress]{natbib}

\usepackage{color}
\usepackage{graphicx}
\usepackage{datetime}
\usepackage[printonlyused]{acronym}
\usepackage{multicol}
\usepackage{axodraw2}
\usepackage{xcolor}
\usepackage[normalem]{ulem}
\usepackage{verbatim}

\usepackage{setspace}          
\usepackage{xspace}      

\usepackage{eso-pic}

\usepackage{amsmath,amsthm,amsfonts,amssymb}
\usepackage{mathrsfs} 

\numberwithin{equation}{section}

\usepackage{slashed}

\usepackage{comment}

\newcommand{\nloq}{\mathrm{nlo}}
\newcommand{\mceq}{\underset{\mathrm{\tiny MC}}{=}}
\newcommand{\mcint}{\int_{\mathrm{\tiny MC}}}

\newcommand{\addedSP}[1]{{\color{orange} #1}}
\newcommand{\deletedSP}[1]{\ifmmode{\color{orange}\text{\sout{$#1$}}}\else{\color{orange}\sout{#1}}\fi}
\newcommand{\replacedSP}[2]{\deletedSP{#2}\ifmmode\else\ \fi\addedSP{#1}}
\newcommand{\addedJL}[1]{{\color{teal}#1}}
\newcommand{\deletedJL}[1]{\ifmmode{\color{red}\text{\sout{$#1$}}}\else{\color{red}\sout{#1}}\fi}
\newcommand{\replacedJL}[2]{\deletedJL{#2}\ifmmode\else\ \fi\addedJL{#1}}

\newcommand{\deletedGB}[1]{\ifmmode{\color{red}\text{\sout{$#1$}}}\else{\color{red}\sout{#1}}\fi}

\newcommand{\addedNG}[1]{{\color{magenta}#1}}
\newcommand{\deletedNG}[1]{\ifmmode{\color{magenta}\text{\sout{$#1$}}}\else{\color{magenta}\sout{#1}}\fi}
\newcommand{\replacedNG}[2]{\deletedNG{#2}\ifmmode\else\ \fi\addedNG{#1}}

\newcommand{\addedFH}[1]{{\color{blue} #1}}

\newcommand{\replacedFH}[2]{\deletedJL{#2}\ifmmode\else\ \fi\addedFH{#1}}

\newcommand{\OpenLoops}{{\sc OpenLoops}\xspace}
\newcommand{\OLTD}{{\sc OLTD}\xspace}

\newcommand{\Rivet}{{\sc Rivet}\xspace}
\newcommand{\Sherpa}{{\sc Sherpa}\xspace}
\newcommand{\reffi}[1]{Figure~\ref{#1}}%
\newcommand{\Icolor}{}
\newcommand{\wsymb}{w}
\newcommand{\wsymbhat}{\hat w}
\newcommand{\uI}{\wsymb}
\newcommand{\uInLO}{\wsymb_{\nloq}}
\newcommand{\baruInLO}{\overline\wsymb_{\nloq}}
\newcommand{\uIV}{\Delta{\wsymbhat}_{\rV}}
\newcommand{\uIVbare}{\wsymbhat_{\rV}}
\newcommand{\uIR}{\wsymb_{\rR}}
\newcommand{\calF}{\mathcal{F}}
\newcommand{\calW}{\mathcal{W}}

\newcommand{\calIini}{{\Icolor\mathcal{I}}}
\newcommand{\Ifin}{{\Icolor\hat I}}
\newcommand{\Iini}{{\Icolor I}}
\newcommand{\Isubtini}{\Delta{\Icolor I}}
\newcommand{\Isubtfin}{\Delta{\Icolor\hat I}}

\newcommand{\calC}{\mathcal{C}}

\newcommand{\rth}{{\mathrm{th}}}
\newcommand{\rA}{\mathrm{A}}
\newcommand{\rF}{\mathrm{F}}
\newcommand{\rB}{\mathrm{B}}
\newcommand{\rR}{\mathrm{R}}
\newcommand{\rS}{\mathrm{S}}
\newcommand{\rV}{\mathrm{V}}
\renewcommand{\rq}{\mathrm{q}}
\newcommand{\rg}{\mathrm{g}}

\newcommand{\tOLTD}{\text{\tiny (OLTD)}}
\newcommand{\tOL}{\text{\tiny (OL2)}}
\newcommand{\RSE}{\text{\tiny RSE}}
\newcommand{\dRSEB}{\delta_{\RSE,\Phi_\rB}}
\newcommand{\dRSEx}{\delta_{\RSE,\vecx}}

\newcommand{\rUV}{\mathrm{UV}}
\newcommand{\rST}{\mathrm{ST}}
\newcommand{\rCT}{\rm CT}
\newcommand{\rren}{\mathrm{ren}}

\newcommand{\rIR}{\mathrm{IR}}
\newcommand{\rFR}{\mathrm{FR}}

\newcommand{\rsoft}{\mathrm{soft}}
\newcommand{\rs}{\mathrm{s}}
\newcommand{\rc}{\mathrm{c}}

\newcommand{\GeV}{{\mathrm{GeV}}}

\newcommand{\nc}{\newcommand}

\newcommand{\ord}{\mathcal{O}}

\nc{\cmm}[1]{\ensuremath{#1}\ifmmode\else{}\fi}
\nc{\nmc}[2]{\newcommand{#1}{\cmm{#2}}}
\nmc{\dS}{\delta \mathrm{S}}
\nmc{\calA}{\mathcal{A}}
\nmc{\calP}{\mathcal{P}}
\nmc{\calS}{\mathcal{S}}
\nmc{\mA}{\mathcal{A}}
\nmc{\mG}{\mathcal{G}}
\nmc{\mM}{\mathcal{M}}
\nmc{\mN}{\mathcal{N}}
\nmc{\mT}{\mathcal{T}}
\nmc{\mL}{\mathcal{L}}
\nmc{\mS}{\mathcal{S}}
\nmc{\mD}{\mathcal{D}}
\nmc{\mO}{\mathcal{O}}
\nmc{\mI}{\mathcal{I}}
\nmc{\mR}{\mathcal{R}}
\nmc{\bR}{\mathbb{R}}
\nmc{\bC}{\mathbb{C}}
\nmc{\bN}{\mathbb{N}}
\nmc{\eps}{\epsilon}
\nmc{\pmL}{\partial\mathcal{L}}
\nmc{\vP}{\varphi}
\nmc{\vp}{\varphi}
\nmc{\ovp}{\overline\varphi}
\nmc{\pvP}{\partial\varphi}
\nmc{\ii}{\mathrm{i}}
\nmc{\FP}{\Delta_\mathrm{F}}
\nmc{\FPmunu}{\Delta_{\mathrm{F},\mu\nu}}
\nmc{\msbar}{{\overline{\mathrm{MS}}}}
\nmc{\pole}{\mathrm{pole}}
\nc{\ie}{i.e.\ }
\nc{\eg}{e.g.\ }
\nmc{\rmTr}{\mathrm{Tr}}
\nmc{\rmin}{\mathrm{min}}
\nmc{\rmax}{\mathrm{max}}
\nmc{\rmT}{\mathrm{T}}
\nmc{\rmL}{\mathrm{L}}
\nmc{\rmR}{\mathrm{R}}
\nmc{\rmV}{\mathrm{V}}
\nmc{\rmS}{\mathrm{S}}
\nmc{\rmd}{\mathrm{d}}
\nc{\rmdop}[1]{\frac{\rmd}{\rmd #1}}
\nc{\rmpdop}[1]{\frac{\partial}{\partial #1}}
\nmc{\rmE}{\mathrm{E}}
\nmc{\rmB}{\mathrm{B}}
\nmc{\rmP}{\mathrm{P}}
\nmc{\rmY}{\mathrm{Y}}
\nmc{\rmadj}{\mathrm{adj}}
\nmc{\dx}{\mathrm{d}x}
\nmc{\rme}{\mathrm{e}}
\nmc{\PL}{\rmP_\rmL}
\nmc{\PR}{\rmP_\rmR}
\nmc{\rmuv}{\mathrm{UV}}
\nmc{\reik}{\mathrm{eik}}
\nmc{\duv}{\Delta^\mathrm{UV}}
\nmc{\rmir}{\mathrm{IR}}
\nmc{\dir}{\Delta^\mathrm{IR}}
\nmc{\dsmu}{\partial_\mu}
\nmc{\dgmu}{\partial^\mu}
\nc{\idx}{\int\rmd x\;}
\nc{\idxfp}{\int_0^1\rmd x\;}
\nc{\idyfp}{\int_0^1\rmd y\;}
\nc{\idfour}{\int\rmd^{4}}
\nc{\idfourx}{\int\rmd^{4}x\;}
\nc{\idfoury}{\int\rmd^{4}y\;}
\nc{\idfourz}{\int\rmd^{4}z\;}
\nc{\idfourq}{\int\frac{\rmd^{4}\lmone}{\pare{2\pi}^4}\;}
\nc{\iddpi}[1]{\int\frac{\rmd^{\di} #1}{\pare{2\pi}^\di}\;}
\nc{\idd}[1]{\int\rmd^{\di} #1\;}
\nc{\iddq}{\iddpi{\lmone}}
\nc{\di}{d}
\nc{\lm}{q}
\nc{\lmE}{\lm_\rmE}
\nc{\lmone}{\lm}
\nc{\lmtwo}{k}
\nc{\lmoneE}{\lmone_\rmE}
\nc{\lmtwoE}{\lmtwo_\rmE}
\nc{\siprefac}{\frac{\pare{2\pi\mu}^{4-\di}}{\ii \pi^2}}
\nc{\si}{\siprefac\int\rmd^\di\lm\;}
\nc{\sitwo}{\frac{\pare{2\pi\mu}^{4-\di}}{\pi^2}\int\rmd^\di\lm\;\rmd^\di\lmtwo\;}
\nc{\sidtwo}{\frac{\pare{2\pi\mu}^{2-\di}}{\ii \pi^2}\int\rmd^\di\lm\;}
\nc{\sidone}{\frac{\pare{2\pi\mu}^{1-\di}}{\ii \pi^2}\int\rmd^\di\lm\;}
\nc{\siEprefac}{\frac{\pare{2\pi\mu}^{4-\di}}{\pi^2}}
\nc{\siE}{\siEprefac\int\rmd^\di\lmE\;}
\nc{\prop}[2]{D\pare{{#1},{#2}}}

\newcommand{\epsloop}{\epsilon^{(\rloop)}}
\newcommand{\rholoop}{\rho^{(\rloop)}}

\newcommand{\vecqdef}{{\mathbf{q_\mathrm{d}}}}

\newcommand{\shift}{{\mathrm{sh}}}

\nmc{\Rone}{\rmR_1}
\nmc{\Rtwo}{\rmR_2}
\nmc{\NC}{N_c}
\nmc{\CF}{C_\mathrm{F}}
\nmc{\CA}{C_\mathrm{A}}

\nc{\ket}[1]{\left|#1\right\rangle}
\nc{\bra}[1]{\left\langle#1\right|}
\nc{\expf}[1]{\mathrm{e}^{#1}}
\nc{\abs}[1]{\left|#1\right|}
\nc{\pare}[1]{\left({#1}\right)}
\nc{\parb}[1]{\left[{#1}\right]}
\nc{\parc}[1]{\left\{{#1}\right\}}
\nc{\plus}[1]{\left({#1}\right)_+}
\nc{\ls}[1]{\slashed{#1}}

\nc{\GF}[1]{\Gamma\pare{#1}}
\nc{\BETA}[2]{\rmB\pare{#1,#2}}

\nmc{\TC}{Z_\mathrm{c}}
\nmc{\GC}{\Gamma}
\nmc{\HGC}{\hat\Gamma}
\nmc{\TB}{Z_{\mathrm{BFM}}}
\nmc{\TCB}{Z_{\mathrm{c},\mathrm{BFM}}}
\nmc{\GCB}{\Gamma_\mathrm{BFM}}

\nc{\SE}[2]{\Sigma^{#1 #2}}
\nc{\SEP}[2]{\Sigma'^{#1 #2}}
\nc{\SER}[2]{\Sigma^{#1 #2}_\rmR}
\nc{\SERV}[2]{\Sigma^{#1 #2}_{\rmR,\rmV}}
\nc{\SERS}[2]{\Sigma^{#1 #2}_{\rmR,\rmS}}
\nc{\SERT}[2]{\Sigma^{#1 #2}_{\rmR,\rmT}}
\nc{\SERL}[2]{\Sigma^{#1 #2}_{\rmR,\rmL}}

\nmc{\A}{A}
\nmc{\HA}{{\hat A}}
\nmc{\HW}{\hat{ W}}
\nmc{\HWpm}{\hat{ W}^\pm}
\nmc{\HZ}{\hat{ Z}}
\nmc{\HX}{\hat{ \chi}}
\nmc{\HH}{\hat{ h}}
\nmc{\G}{G}
\nmc{\HG}{\hat{G}}
\nmc{\HP}{\hat{\Phi}}
\nmc{\Hp}{\hat{\phi}}

\nc{\SM}{\ac{SM}}
\nc{\QM}{\ac{QM}}
\nc{\QFT}{\ac{QFT}}
\nc{\vev}{\ac{vev}}
\nc{\LSZ}{\ac{LSZ}}
\nc{\wrt}{\ac{wrt}}
\nc{\lhs}{\ac{lhs}}
\nc{\rhs}{\ac{rhs}}
\nc{\OPI}{\ac{1PI}}
\nc{\QCD}{\ac{QCD}}
\nc{\QED}{\ac{QED}}
\nc{\EW}{\ac{EW}}
\nc{\BEH}{\ac{BEH}}
\nc{\SSB}{\ac{SSB}}
\nc{\dof}{\ac{dof}}
\nc{\sdof}{\ac{sdof}}
\nc{\STI}{\ac{STI}}
\nc{\WI}{\ac{WI}}
\nc{\BFM}{\ac{BFM}}
\nc{\BF}{\ac{BF}}
\nc{\BRST}{\ac{BRST}}
\nc{\sdod}{\ac{sdod}}
\nc{\PVR}{\ac{PVR}}
\nc{\IBP}{\ac{IBP}}
\nc{\OPP}{\ac{OPP}}
\nc{\RGE}{\ac{RGE}}
\nc{\CMS}{\ac{CMS}}
\nc{\CDR}{\ac{CDR}}
\nc{\KLN}{\ac{KLN}}

\nmc{\Pp}{\mathrm{p}}
\nmc{\PW}{\mathrm{W}}
\nmc{\PA}{\mathrm{A}}
\nmc{\PZ}{\mathrm{Z}}
\nmc{\PG}{\mathrm{G}_0}
\nmc{\PV}{\mathrm{V}}
\nmc{\PH}{\mathrm{H}}
\nmc{\Pl}{\mathrm{l}}
\nmc{\Pm}{\mathrm{\mu}}
\nmc{\Pv}{\mathrm{v}}
\nmc{\Pg}{\mathrm{g}}
\nmc{\Pu}{\mathrm{u}}
\nmc{\Pux}{\bar{\mathrm{u}}}
\nmc{\Pd}{\mathrm{d}}
\nmc{\Pdx}{\bar{\mathrm{d}}}
\nmc{\Pb}{\mathrm{b}}
\nmc{\Pbx}{\bar{\mathrm{b}}}
\nmc{\Pt}{\mathrm{t}}
\nmc{\Ptx}{\bar{\mathrm{t}}}
\nmc{\Pc}{\mathrm{c}}
\nmc{\Pcx}{\bar{\mathrm{c}}}
\nmc{\Ps}{\mathrm{s}}
\nmc{\Psx}{\bar{\mathrm{s}}}
\nmc{\Pe}{\mathrm{e}}
\nmc{\h}{\mathrm{h}}
\nmc{\vh}{v_{\h}}
\nmc{\mf}{m_f}
\nmc{\mz}{M_\mathrm{Z}}
\nmc{\mw}{M_\mathrm{W}}
\nmc{\mt}{M_\mathrm{t}}
\nmc{\mh}{M_\h}
\nmc{\sw}{s_\mathrm{w}}
\nmc{\cw}{c_\mathrm{w}}

\nmc{\SU}{\mathrm{SU}}
\nmc{\U}{\mathrm{U}}

\nmc{\ee}{e}
\nmc{\g}{g}
\nmc{\gw}{g}
\nmc{\gy}{{g^\prime}}
\nmc{\gs}{{g_\mathrm{s}}}
\nmc{\Gf}{G_\mathrm{F}}
\nmc{\slo}{\sigma_\mathrm{LO}}
\nmc{\snlo}{\sigma_\mathrm{NLO}}
\nmc{\ssnlo}{\sigma_\mathrm{nLO}}
\nmc{\snloew}{\sigma^\mathrm{EW}_\mathrm{NLO}}
\nmc{\dew}{\delta_\mathrm{EW}}
\nmc{\dewm}{\dew^{\msbar}}
\nmc{\dewb}{\dew^{\mathrm{BFM}}}
\nmc{\dewps}{\dew^{p^*}}
\nmc{\alphas}{\alpha_\mathrm{s}}

\nc{\smatrix}{$S$-Matrix}

\newcommand{\refse}[1]{Section~\ref{#1}}%
\newcommand{\refses}[2]{Sections~\ref{#1}--\ref{#2}}%
\newcommand{\refeq}[1]{\eqref{#1}}%

\newcommand{\PVal}{\mathrm{PV}}
\newcommand{\rd}{\mathrm d}
\newcommand{\rD}{\mathrm D}
\newcommand{\ri}{\mathrm i}
\newcommand{\rT}{\mathrm T}
\newcommand{\rf}{\mathrm f}

\newcommand{\rloop}{\mathrm{loop}}
\newcommand{\rtrunc}{\mathrm{trunc}}

\newcommand{\rcut}{\mathrm{cut}}

\newcommand{\Dcut}{\Delta^{(\mathrm{cut})}}
\newcommand{\Scut}[1]{\mathbf{S}_{#1}^{(\mathrm{cut})}}
\newcommand{\Scutsigned}[2]{\mathbf{S}_{#1}^{(#2)}}
\newcommand{\hatScut}[1]{\widehat{\mathbf{S}}_{#1}^{(\mathrm{cut})}}

\newcommand{\beqar}{\begin{eqnarray}}
\newcommand{\eeqar}{\end{eqnarray}}

\newcommand{\beq}{\begin{equation}}
\newcommand{\eeq}{\end{equation}}

\newcommand{\bit}{\begin{itemize}}
\newcommand{\eit}{\end{itemize}}

\newcommand{\ssrCM}{{\scriptscriptstyle \mathrm{CM}}}

\newcommand{\collsymm}[1]{\big\langle#1\big\rangle_{\hspace{-.3ex}\rc}}
\newcommand{\collsoftsymm}[1]{\big\langle#1\big\rangle_{\hspace{-.3ex}\rc\rs}}
\newcommand{\softsymm}[1]{\big\langle#1\big\rangle_{\hspace{-.3ex}\rs}}
\newcommand{\Softsymm}[1]{\bigg\langle#1\bigg\rangle_{\hspace{-.5ex}\rs}}

\newcommand{\cutsymb}[2]{{#1|#2}}

\newcommand{\cmsymb}[3]{{#1}_{#2}^{#3 ({\ssrCM})}}%
\newcommand{\cmsymbC}[3]{{#1}_{#2}^{(#3,{\ssrCM})}}%

\newcommand{\veck}{\mathbf{k}}

\newcommand{\vecp}{\mathbf{p}}
\newcommand{\vecP}{\mathbf{P}}
\newcommand{\vecq}{\mathbf{q}}

\newcommand{\vecx}{\mathbf{x}}

\newcommand{\tad}{\mathrm{tad}}
\newcommand{\mutad}{\mu_{\tad}}
\newcommand{\mutan}{\mu_{\rm tan}}

\newcommand{\bce}{\begin{center}}
\newcommand{\ece}{\end{center}}
\newcommand{\bea}{\begin{eqnarray}}
\newcommand{\eea}{\end{eqnarray}}

\newcommand{\sfdlmeasure}{{\mathrm{D}}^{D}q}

\newcommand{\stdlmeasure}{{\mathrm{D}}^{D-1}\vecq}
\newcommand{\stdVmeasure}{{\mathrm{D}}\Phi_\rV}

\usepackage{authblk}

\title{A locally finite NLO formulation of Loop--Tree Duality \\  and its automation in OpenLoops}

\author[1,2]{Gloria Bertolotti}
\author[1]{Nicol{\`o} Giraudo}
\author[1,3]{Florian Herren}
\author[1]{Jean-Nicolas Lang}
\author[2]{\\Jonas M. Lindert}
\author[1]{Stefano Pozzorini}

\affil[1]{Physik Institut, Universit\"at Z\"urich, 8057 Z\"urich, Switzerland}
\affil[2]{Department of Physics and Astronomy, University of Sussex, Brighton BN1 9QH, UK}
\affil[3]{CERN, Theory Department, CH-1211 Geneva 23, Switzerland}

\date{}

\begin{document}

\AddToShipoutPictureFG*{%
  \AtPageUpperLeft{%
    \put(\LenToUnit{\dimexpr 1in+\hoffset+\oddsidemargin+\textwidth\relax},\LenToUnit{-2.cm}){%
      \makebox[0pt][r]{\normalsize\shortstack[r]{ZU-TH 67/26\\ CERN-TH-2026-368}}}}}

\maketitle

\begin{abstract}
\noindent We present an algorithm for fully numerical next-to-leading order (NLO) calculations
that combines the OpenLoops matrix-element generator
with the Loop-Tree Duality (LTD) approach.
For the first time, virtual and real corrections are combined into a single, locally	
finite integrand in a fully automated and process-independent way, such that NLO
predictions for multi-leg processes can be obtained through a single numerical integration.
Ultraviolet singularities are removed through standard tadpole
subtraction terms, while the cancellation of threshold singularities is a
significantly more challenging task. 
To solve this problem in a systematic
way, we propose a novel method, based on the nested subtraction of triple and
double cuts in combination with a dedicated treatment of the intersections of
threshold and infrared singularities.
Infrared singularities, in turn, are aligned via loop sectors and cancelled locally against the real emission
through inverse dipole mappings and phase-space sectors.
We perform the phase-space integration by reweighting leading-order event samples 
such that the NLO corrections enter as a local, fully differential $K$-factor
for arbitrary infrared-safe observables.
For NLO QCD corrections to $e^+e^-$ processes with up to
four jets and up to two $Z$ bosons, we find agreement with conventional NLO predictions,
both for fiducial cross sections and differential distributions.
These results motivate further development of the presented
techniques towards an automated numerical algorithm at NNLO.

\end{abstract}

\thispagestyle{empty}

\newpage
\setcounter{page}{1}
\tableofcontents

\newpage

\newcommand{\topic}[2]{{\color{blue}  {\noindent \bf #1} \vspace{2mm} #2 \vspace{4mm}}}

\section{Introduction}
\label{se:intro}

The interpretation of experimental measurements
at the LHC and at future high-energy colliders 
requires
theoretical predictions with uncertainties
comparable to the experimental ones, which for a wide range of observables
calls for theoretical calculations at higher orders in perturbation theory.
At next-to-leading order (NLO),
 QCD and electroweak (EW) corrections are nowadays fully automated. This
is achieved thanks to tree-level and one-loop amplitude
generators~\cite{%
Cascioli:2011va,
Buccioni:2017yxi,
Buccioni:2019sur,
Actis:2012qn,
Actis:2016mpe,
Hirschi:2011pa,
Alwall:2014hca,
Cullen:2011ac,
Cullen:2014yla,
Bevilacqua:2011xh,
Badger:2012pg
}
in combination with Monte Carlo (MC) programs~\cite{%
Gleisberg:2008ta,
Sherpa:2019gpd,
Alwall:2014hca,
Alioli:2010xd,
Bellm:2015jjp
}
that cancel infrared (IR) singularities through process-independent
subtraction schemes, such as Catani--Seymour (CS) dipole
subtraction~\cite{Catani:1997vz,Catani:2002hc} or FKS
subtraction~\cite{Frixione:1995ms}.
In this approach, virtual and real corrections are integrated separately over
phase spaces of different dimensionality, and their IR poles, regularised in
$D=4-2\epsilon$ dimensions, cancel only after integration.
This requires subtraction terms that are local in the real-emission phase
space and can be integrated analytically over the phase space of the
unresolved parton, while the virtual corrections are typically computed by
reducing one-loop amplitudes to master integrals known in analytic form.
This combination of numerical and analytic ingredients is tailored to the
structure of one-loop calculations, and its extension to higher orders is
highly non-trivial: the automation of two-loop calculations is still at an
early stage~\cite{Pozzorini:2022ohr}, and, despite a variety of subtraction
and slicing methods~\cite{%
GehrmannDeRidder:2005cm,
Catani:2007vq,
Czakon:2010td,
Boughezal:2015dva,
Gaunt:2015pea,
Cacciari:2015jma,
DelDuca:2016ily,
Caola:2017dug,
Magnea:2018hab,
Bertolotti:2022aih
},
the complexity of handling multiple unresolved emissions
grows rapidly with the process multiplicity.

These limitations motivated the exploration of alternative strategies in which loop integrals
are computed numerically. A promising approach in this direction is offered by the Loop-Tree
Duality (LTD). 
Its key idea, which goes
back to the work of Soper~\cite{Soper:1998ye,Soper:1999xk,Soper:2001hu,Kramer:2002cd} and was
later formalised at one~\cite{Catani:2008xa} and higher loops~\cite{Bierenbaum:2010cy}, is to
split each four-dimensional loop integration into a one-dimensional integration over the loop
energy, carried out analytically with Cauchy's residue theorem, and a three-dimensional
numerical integration over the spatial loop-momentum components.
As a result, the loop integration acquires the same dimensionality as the phase space of one
additional real emission.
Upon a suitable mapping, this enables the direct combination of
virtual and real corrections into a single integrand in which IR singularities cancel locally,
potentially paving the way to fully numerical computations at NLO and beyond.

Loop integrals in the LTD representation are affected by spurious (unphysical) singularities as well as physical singularities of IR, UV and 
threshold kind,
which need to be locally removed in momentum space prior to numerical integration.
Spurious singularities 
disappear through dual cancellations between different residues, 
as proven at
one~\cite{Buchta:2014dfa} and higher
loops~\cite{Aguilera-Verdugo:2019kbz,Capatti:2019ypt,Runkel:2019yrs} (see
also~\cite{Buchta:2015wna,Runkel:2019zbm}).
This motivated causal representations, where dual cancellations take place analytically and
only causal singularities
remain~\cite{Capatti:2020ytd,Aguilera-Verdugo:2020set,Aguilera-Verdugo:2020kzc,JesusAguilera-Verdugo:2020fsn,Sborlini:2021owe,Kromin:2022txz,Capatti:2022mly}.
As for physical singularities, UV singularities 
can be
removed by local
counterterms~\cite{Nagy:2003qn,Becker:2010ng,Sborlini:2016gbr,Runkel:2019zbm,Capatti:2022tit}, while
threshold singularities 
can be
handled through contour
deformation~\cite{Gong:2008ww,Becker:2012nk,Becker:2012bi,Buchta:2015wna,Capatti:2019edf} or
local subtraction~\cite{Kilian:2009wy,Kermanschah:2021wbk,Kermanschah:2026ptv}.
Within LTD, IR singularities cancel locally between virtual and real corrections, either by
matching the two integrands through a mapping between their
phase spaces~\cite{Hernandez-Pinto:2015ysa,Sborlini:2016gbr,Sborlini:2016hat}, or by deriving
both corrections from a common forward-scattering representation, as in LTD vacuum
amplitudes~\cite{Ramirez-Uribe:2024rjg,LTD:2024yrb} and Local
Unitarity~\cite{Capatti:2020xjc,Capatti:2022tit}, recently extended to hadronic initial
states~\cite{Capatti:2026krr}.

Applications of LTD-like methods include the two-loop 
 $H\to\gamma\gamma$ amplitude~\cite{Driencourt-Mangin:2019aix} and NNLO QCD
corrections to $\gamma\gamma\to Q\bar Q$~\cite{Capatti:2025khs}. 
Combined with two-loop
amplitudes rendered locally finite by IR and UV
counterterms~\cite{Anastasiou:2020sdt,Anastasiou:2022eym}, the integration over loop energies
and  
threshold-subtraction methods
have enabled the numerical computation of 
fermionic contributions to two-loop finite remainders for multiple electroweak vector-boson production, up to high multiplicities~\cite{Kermanschah:2024utt,Kermanschah:2025wlo,Kermanschah:2026ptv}.
LTD has also been used to construct local
subtraction terms for standard subtraction schemes~\cite{Prisco:2020kyb}. Dedicated codes
generate LTD representations~\cite{Bobadilla:2021pvr,Capatti:2020ytd}, and efficient methods
have been explored for their numerical integration~\cite{Dolz:2026vdi}. For a review, see
Ref.~\cite{deJesusAguilera-Verdugo:2021mvg}.
Despite this progress, the potential of LTD for collider phenomenology has yet to be fully 
realised. Most applications so far have addressed specific processes, individual
amplitudes, or cross sections at low multiplicity or at (semi-)inclusive level. A general,
automated implementation of LTD that delivers fully differential predictions for multi-leg
processes, with the reliability of established tools, is still missing.

Providing such a
framework, and thereby assessing the potential of LTD for phenomenological applications,
is the aim of this work.
We present an automated, fully numerical NLO generator
that combines the \OpenLoops
algorithm~\cite{Cascioli:2011va,Buccioni:2017yxi,Buccioni:2019sur} with the LTD approach.
The virtual corrections are evaluated in the three-dimensional LTD
representation, with loop numerators built from the \OpenLoops tensor
coefficients. UV and threshold singularities are locally subtracted and IR singularities
are aligned such that they cancel locally against real radiation, without
auxiliary IR subtraction terms. 
In this way we arrive at a locally finite NLO integrand which can be integrated with standard MC 
methods. It allows to compute arbitrary IR-safe
observables with the same flexibility as in conventional
subtraction methods.
The current generator supports NLO QCD corrections to any Standard Model process in
$e^+e^-$ collisions, and as a first application we consider final states with
massless quarks, gluons and electroweak vector bosons. The
extension to initial-state radiation is left to future work.

In more detail, the virtual corrections are evaluated in the standard LTD representation,
i.e.~as a sum of residues in the loop energy, with numerators built from the
\OpenLoops tensor coefficients (see \refse{se:numgen}). Since the latter depend only on the Born
kinematics, they are computed once per Born phase-space point, which makes
the evaluation of LTD residues for many loop momenta very fast and allows for
analytic operations on the numerator, such as the derivatives and expansions
needed for local subtraction terms.
UV singularities are subtracted through tadpole expansions  (see \refse{se:uvcutsing}), 
similarly to~\cite{Nagy:2003qn,Becker:2010ng,Becker:2012aqa,Sborlini:2016gbr,Driencourt-Mangin:2017gop,Capatti:2019edf} . Individual LTD residues are strongly enhanced in the UV, and their dual cancellations lead to severe numerical instabilities. We cure them
by extending the tadpole expansion to UV-finite terms in the deep UV region.
Double-cut threshold singularities are subtracted similar to~\cite{Kermanschah:2021wbk}, exploiting the spherical
geometry of the cut surface in the centre-of-mass frame of the relevant cut 
(see \refse{se:cutsubtr}).
Their intersections are handled through a new nested subtraction of triple
and double cuts, which is complemented by a dedicated method 
to avoid spurious poles stemming from  
the intersections of threshols and IR singularities.
To align virtual IR singularities with their real counterparts, the loop
integrand is split into loop sectors, and in each sector the loop momentum is
identified, through a shift and possibly a reflection, with the internal
momentum that becomes soft or collinear (see \refse{se:IRvirt}). In this way, all virtual IR
singularities arise at vanishing loop momentum or collinear to the external
partons.
On the real-emission side, the loop momentum is identified with the momentum
of the unresolved parton through inverse CS dipole mappings (see \refse{se:Real}).
The mappings required in different collinear regions are combined through global sectors,
such that real IR singularities
assume the same 
form as the virtual ones and cancel locally.

The resulting locally finite integrand is integrated with an MC generator
based on the reweighting of leading-order (LO) event samples, which can be
generated with standard tools, combined with a numerical integration over the
loop momentum for each Born event (see \refse{se:genimp}). 
The NLO corrections are applied as a
local, fully differential $K$-factor, and any standard \Rivet analysis can be used to
histogram arbitrary IR-safe observables.
We show that, thanks to the fully local cancellation of UV, threshold and IR
singularities, the relative MC uncertainty of the NLO corrections scales like
the statistical uncertainty of the underlying LO sample.
The various ingredients are validated against
\OpenLoops~2~\cite{Buccioni:2019sur} for virtual corrections at fixed Born
kinematics, and against \Sherpa with CS
subtraction~\cite{Catani:1997vz,Gleisberg:2007md} for NLO fiducial cross
sections and differential distributions of multi-leg NLO QCD processes in
$e^+e^-$ collisions (see \refse{se:numerics}).

\section{General framework for virtual and real corrections}
\label{se:numgen}

In this section we introduce the main ingredients of our NLO algorithm and
discuss key structural aspects, such as the combination of virtual and real
corrections, the form of IR singularities, the LTD representation of
loop diagrams, and the associated physical and spurious singularities.

\subsection{Numerical integration of virtual and real corrections}
\label{subse:NLOMC}

Let us consider the NLO cross section for a generic $2\to N$ partonic process, 
\beqar
\label{eq:sigmaNLO}
\snlo &=& 
\int \rd\Phi_\rB\, 
\big[
\calW_{\rB}(\Phi_\rB)
\,+\,
\calW_{\rV}(\Phi_\rB)
\big]
\,+\,
\int \rd\Phi_\rR\, \calW_{\rR}(\Phi_\rR)
\,,
\eeqar
where $\Phi_\rB$ and $\Phi_\rR$ are, respectively, the 
$N$-particle Born phase space and the $(N+1)$-particle real phase space.
The various integrands represent the 
Born~($\rB$), virtual~($\rV$), and real~($\rR$)
contributions. By definition, they involve the
relevant squared matrix elements or Born--virtual interferences,
sums and averages over external colours and helicities,
as well as the flux factor.

For non-trivial processes and observables, the integrations over the
$\Phi_\rB$ and $\Phi_\rR$ phase spaces must be performed numerically by means
of Monte Carlo methods. However, this is possible only upon cancellation 
of the relevant IR singularities.
In conventional NLO calculations, virtual amplitudes are obtained through
analytic loop integration in dimensional regularisation, 
where IR singularities assume the form of $1/\eps_\rIR$ poles
in $D=4-2\eps$ dimensions, and their cancellation is achieved through
general subtraction methods~\cite{Catani:1997vz,Catani:2002hc,Frixione:1995ms}. The latter rely on universal subtraction
terms, which locally cancel the IR singularities in
$\Phi_\rR$ space, and, once analytically integrated and added back in $\Phi_\rB$ space, cancel the virtual $1/\eps_\rIR$  poles.

In contrast to this well-established approach,
in the LTD framework the integrations over the
unresolved degrees of freedom of virtual and real kind
are treated on the same footing.
This is achieved through analytic integration over the energy component
of the loop momentum, for which we use the notation 
$q^\mu=(q^0,\vecq)^\rT$.
In this way, loop amplitudes become integrals over 
the $(D-1)$-dimensional loop momentum $\vecq$,
and the virtual corrections assume the form
\beqar
\label{eq:virtintegdef}
\calW_{\rV}(\Phi_\rB)
\,=\, \calW^{(\rren)}_{\rCT}(\Phi_\rB)
\,+\,
\int \stdlmeasure\; \Iini_\rV(\Phi_\rB, \vecq)
\,,
\eeqar
where we use the abbreviation
\beqar
\label{eq:integmeasure}
\mathrm{D}^d \ell\;=\;\mu^{2\eps}
\frac{\rd^d \ell}{(2\pi)^d}
\eeqar
for the integration measure in $d=D-1$ or 
$D$ dimensions, and $\mu$ is the scale of 
dimensional regularisation.
The first term on the r.h.s.~of~\refeq{eq:virtintegdef} embodies
all relevant UV  counterterms, which contain UV singularities in the form of
$1/\eps_\rUV$ poles, while the remaining integral originates from 
truncated loop diagrams. As discussed in~\refses{se:uvcutsing}{se:IRvirt},
the numerical integration of $\Iini_\rV(\Phi_\rB, \vecq)$ is hindered by the presence of UV, IR and 
threshold singularities, and this 
obstacle is circumvented by means of local subtraction terms (STs) that turn the virtual
integrand into 
\beqar
\label{eq:Isubtdef}
\Isubtini_\rV(\Phi_\rB, \vecq)
\,=\,
\Iini_\rV(\Phi_\rB, \vecq)
\,-\, 
\Iini^{(\rUV)}_\rST(\Phi_\rB, \vecq)
\,-\, 
\Iini^{(\rcut)}_\rST(\Phi_\rB, \vecq)
\,+\, 
\Iini^{(\rFR)}_\rST(\Phi_\rB, \vecq)
\,.
\eeqar
The first two STs remove UV and threshold (cut) singularities, respectively, while
the last one provides an unintegrated representation of the IR-singular parts
of the external-field renormalisation (FR) constants, as detailed
in~\refse{subse:FRC}.
In this way, the subtracted integrand $\Delta \Iini_\rV(\Phi_\rB,\vecq)$ is free from 
UV and threshold singularities, while it contains all 
IR singularities of virtual origin. All auxiliary subtraction terms 
in~\refeq {eq:Isubtdef} are compensated by adding them back 
upon analytic integration over $\vecq$, and such integrated STs are
combined with the renormalisation CT on the r.h.s.~of~\refeq{eq:virtintegdef} 
to form a finite counterterm
\beqar
\label{eq:genvirtsubt}
\calW_{\rCT}(\Phi_\rB)
 &=& 
\calW^{(\rren)}_{\rCT}(\Phi_\rB)
\,+\,
\int \stdlmeasure\; \left[
\Iini^{(\rUV)}_\rST(\Phi_\rB, \vecq)
\,+\, 
\Iini^{(\rcut)}_\rST(\Phi_\rB, \vecq)
\,-\, 
\Iini^{(\rFR)}_\rST(\Phi_\rB, \vecq)
\right]
\,.
\eeqar
Here the integrated threshold STs are free of singularities, while
the integration of UV and FR subtraction terms yields $1/\eps_{\rUV}$ and
$1/\eps_{\rIR}$ poles that cancel all UV and IR singularities 
stemming from the renormalisation CT. In this way, the 
complete virtual correction,
\beqar
\label{eq:subtvirtdef}
\calW_{\rV}(\Phi_\rB)
\,=\, \calW_{\rCT}(\Phi_\rB)
\,+\,
\int \stdlmeasure\; \Isubtini_\rV(\Phi_\rB, \vecq)
\,,
\eeqar
consists of the finite counterterm~\refeq{eq:genvirtsubt} plus a UV-convergent integral
that involves only singularities of IR kind.

One of the most attractive features of the LTD framework is that 
the cancellation of IR singularities can be achieved through the direct combination of the virtual and real
integrands, without any auxiliary IR subtraction terms. To this end,
the integrations over the virtual and real phase spaces 
need to be connected through appropriate mappings, 
\beqar
\label{eq:genmap}
(\Phi_\rB,\vecq)\;\longrightarrow\; \Phi_\rR \equiv
\Phi_\rR(\Phi_\rB,\vecq)
\qquad\mbox{with}\qquad
\frac{\rd\Phi_\rR}{\rd\Phi_\rB\,\stdlmeasure}
\,=:\,
J(\Phi_\rB, \vecq)
\,.
\eeqar
In this way, the real corrections can be written as
\beqar
\label{eq:gennloxsR}
\int \rd\Phi_\rR\, 
\calW_{\rR}(\Phi_\rR)
&=& 
\int \rd\Phi_\rB\, 
\int \stdlmeasure\; I_\rR(\Phi_\rR)\Big|_{\Phi_\rR=\Phi_\rR(\Phi_\rB,\vecq)}
\,,
\eeqar
where $I_\rR(\Phi_\rR)$ involves the original real integrand together with the Jacobian of the
mapping, i.e. 
\beqar
\label{eq:RJacgen}
I_\rR(\Phi_\rR)\Big|_{\Phi_\rR=\Phi_\rR(\Phi_\rB,\vecq)}
\,=\,
\calW_{\rR}(\Phi_\rR)\,
J(\Phi_\rB,\vecq)
\, .
\eeqar
The complete NLO correction, $\delta\snlo=\snlo-\sigma_{\mathrm{LO}}$, 
can then be recast as
\beqar
\label{eq:gennloxsB}
\delta \snlo &=& 
\int \rd\Phi_\rB\, 
\left\{
\calW_{\rCT}(\Phi_\rB)
\,+\,
\int \stdlmeasure\; \Big[
\Isubtfin_\rV(\Phi_\rB, \vecq)
\,+\,
I_\rR(\Phi_\rR)%
\Big]
\right\}_{\Phi_\rR=\Phi_\rR(\Phi_\rB,\vecq)}
\,,
\eeqar
where all IR singularities of real and virtual origin are combined in a
single integral over the loop momentum $\vecq$. The latter is
identified with the momentum of the unresolved real parton through
the mapping~\refeq{eq:genmap}, thereby 
setting the stage for local IR cancellations.
As we will see in~\refse{subse:loopsect}, 
the exact matching of virtual and real
singularities is going to be achieved 
through a dedicated alignment procedure,
which is based on the
systematic reparametrisation
of virtual integrands. In~\refeq{eq:gennloxsB} 
this operation is reflected in the replacement
\beqar
\label{eq:loopreparam}
\Isubtini_\rV(\Phi_\rB, \vecq)\;\;\to\;\; \Isubtfin_\rV(\Phi_\rB, \vecq)\,,
\eeqar
and throughout the paper we will use symbols 
without and with a hat to denote, respectively, 
virtual integrands before and after the loop reparametrisation
described in~\refse{subse:loopsect}.

\subsection{Infrared singularities}
\label{se:IRsing}

As a guiding reference for establishing the local cancellation of 
IR singularities in~\refeq{eq:gennloxsB},
we exploit the well-known universal form of 
real IR singularities in $\Phi_\rR$ space, which can be summarised through the factorisation formula
\beqar
\label{eq:realIRfactform}
I_{\rR}(\Phi_\rR) &\underset{\mathrm{IR}}{\xrightarrow{\hspace{5mm}}}&
K_\rR(\vecq)\odot \calW_\rB(\Phi_\rB)\,.
\eeqar
Here the singularities are captured by the process-independent kernel $K_\rR(\vecq)$, 
and the symbol $\odot$ is a schematic representation of possible 
convolutions and helicity/colour correlations.
Note that, by definition, $K_\rR(\vecq)$ captures the IR limits of $\calW_\rR(\Phi_\rR)$
in combination with the Jacobian in~\refeq{eq:RJacgen}.

For $e^+e^-$ processes at NLO QCD, assuming that the momentum $\vecq$ 
is assigned to a radiated gluon, 
the explicit form of real soft singularities is
\beqar
\label{eq:univRsoftsing}
K_\rR(\vecq)  &\underset{\vecq\to 0 }{\xrightarrow{\hspace{5mm}}} &
{}- \frac{g^2}{2|\vecq|}
\sum_{i,j\neq i}
\mathbf{T}_i\cdot \mathbf{T}_j\;
\frac{P_i\cdot P_j}{(P_i\cdot q)(P_j \cdot q)}\,\bigg|_{q^\mu=(|\vecq|,\vecq)^\rT}
\,,
\eeqar
where  $g^2=4\pi\alpha_\rS$, the sum runs over all pairs of colour-charged 
final-state particles at Born level, and $(2|\vecq|)^{-1}$ is due to the Jacobian. 
$P_k$ and $\mathbf{T}_k$ denote the outgoing momentum and the colour-insertion operator
associated with parton $k$. 

For what concerns collinear singularities, assuming
a generic $e\to ab$ splitting,
where a Born parton 
$e$ fragments into two partons $a$ and $b$,
and assigning the momentum $\vecq$ to the unresolved parton $a$, 
in the collinear limit we have\footnote{The following collinear limit 
involves a term 
$(2 z_b|\vecq|)^{-1}$ stemming from the Jacobian.}
\beqar
\label{eq:univRcollsing}
K_\rR (\vecq)  
\;{\underset{\vecq\to z_a \vecP_e}{\xrightarrow{\hspace{12mm}}}} \;
\frac{g^2}{2}\,\frac{{\hat P}_{ea}(z_a,q_\perp)}
{|\vecq|\,(P_e \cdot q)}\bigg|_{q^\mu=(|\vecq|,\vecq)^\rT}
=\;
g^2\,\frac{{\hat P}_{ea}(z_a,q_\perp)}
{|\vecP_e|\,|\vecq_\perp|^2}\,.
\eeqar
Here ${\hat P}_{ea}(z_a,q_\perp) = {\hat P}_{eb}(z_b,q_\perp)$
are the unregularised splitting functions for the splitting
$e\to ab$, where $z_a$ and $z_b=1-z_a$ 
are the momentum fractions carried by the partons $a$ and $b$, 
while $q_\perp^\mu =(0,\vecq_\perp)^{\rT}$ 
is the transverse part of the unresolved momentum, i.e.~$\vecq_\perp\!\cdot \vecP_e =0$. 
These kinematic quantities are 
related to the momenta of the unresolved partons through the 
Sudakov parametrisation
\beqar
\label{eq:Sudakovparam}
P^\mu_a\,=\, q^\mu \,=\, z_a P^\mu_e + q^\mu_\perp 
- \frac{q_\perp^2}{z_a}\,\frac{n^\mu}{2 P_e\cdot n}\,
\,,\qquad
P^\mu_b\,=\, z_b P^\mu_e - q^\mu_\perp 
- \frac{q_\perp^2}{z_b}\,\frac{n^\mu}{2 P_e\cdot n}
\,,
\eeqar
where $n^\mu=(1,-\vecP_e/|\vecP_e|)^{\rT}$.

Note that the simple and transparent structure~\refeq{eq:realIRfactform}--\refeq{eq:univRcollsing} of 
the real IR
singularities emerges from squared real-emission matrix elements 
in their conventional form. For this reason,
our strategy for establishing local IR cancellations
consists in evaluating $I_\rR(\Phi_\rR)$ with standard methods, 
while 
the direct cancellation of IR singularities is achieved 
through the reparametrisation~\refeq{eq:loopreparam} of 
the virtual correction.
As discussed in \refse{subse:loopsect}, this is a nontrivial task.

\subsection{Loop diagrams in the LTD representation} 
\label{subse:bareLTD}

\begin{figure}[t]
\centering
\includegraphics[width=0.95\textwidth]{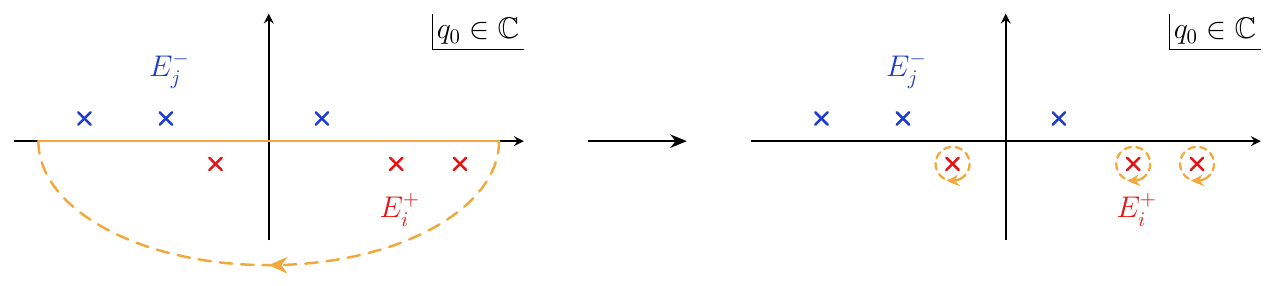}
\caption{Positive-energy poles (red) and negative-energy poles (blue) of a 
generic loop integrand
in the complex $q^0$-plane. As shown in~\refeq{eq:restheorem},
closing the integration contour in the lower half-plane (left)
turns the $q^0$-integral into a sum over the residues of the positive-energy poles,
which are represented as separate contour 
integrals around individual poles (right).}
\label{fig:q0poles}
\end{figure}

In this section we review the LTD representation of loop integrals, which
is a  cornerstone of our approach. Let us start from the
contribution of truncated loop diagrams to the virtual 
correction~\refeq{eq:virtintegdef}, i.e.
\beqar
\label{eq:loopdiagWV}
\calW_{\rV}(\Phi_\rB)
\,-\, \calW^{(\rren)}_{\rCT}(\Phi_\rB)
\;=\;
\sum_\Gamma
\calW_{\Gamma}(\Phi_\rB)
\,,
\eeqar
where $\calW_{\Gamma}\equiv\calW_{\Gamma}(\Phi_\rB)$ corresponds to a single loop diagram,
or a family of diagrams with the same loop topology. The 
conventional $D$-dimensional integral  representation of a generic one-loop diagram  with $n$ loop propagators
is
\begin{eqnarray}
\label{eq:Ifourdimdef}
\calW_\Gamma %
\,=\,
-\ri\int\frac{\rd q_0}{2\pi}
\int 
\stdlmeasure\; 
\calIini_\Gamma(q)\quad\;
\mbox{with}
\quad\;
\calIini_\Gamma(q)\,=\,\frac{N(q)}{ \prod_{i=0}^{n-1}
D_{i}(q)}\,.
\end{eqnarray}
Here we separate the integrations over $q_0$ and $\vecq$,
since the former is carried out analytically in the LTD approach.
As for the loop integrand, the numerator $N(q)$ is a polynomial of rank
$R\le n$ in $q$, while
the denominators $D_i(q)$ are quadratic polynomials. Their explicit form 
in terms of internal masses and momenta is 
\begin{eqnarray} 
\label{eq:PLP}
D_{i}(q) \,=\,k_{i}^2-m_{i}^2+\ri 0
\quad\;\mbox{with}\quad\;
k_i=q+p_i\quad
\mbox{for}\quad
0\le i \le n-1\,.
\end{eqnarray}
Focussing on the $q_0$-dependence, we have
\begin{eqnarray} 
\label{eq:LTDPLPrep}
D_{i}(q)
\;=\;\left(k_{i}^0-\eps_{i}\right)\left(k_{i}^0+\eps_{i}\right)
\;=\; \left(q^0-E^+_{i}\right)\left(q^0-E^-_{i}\right)\,,
\end{eqnarray} 
where the zeros depend on $\vecq$ and are located at 
\begin{eqnarray} 
\label{eq:LTDenergies}
E^\pm_{i}\,\equiv\, E^\pm_{i}(\vecq) \;=\;-p^0_i\pm\eps_i
\quad\;\mbox{with}\quad \;
\eps_{i}\equiv \eps_{i}(\vecq)\,=\,\sqrt{\veck_{i}^2 +m_{i}^2-\ri 0}\,.
\end{eqnarray} 
The singularities of the integrand at $q_0=E^+_i$ and $q_0=E_i^-$, 
which correspond to $k_i^0=\pm \eps_i$,
will be referred to as
positive- and negative-energy poles, respectively. Their location 
with respect to the $q_0$-integration contour is controlled by 
Feynman's $+\ri 0$~prescription, which implies $\mathrm{sign}(\mathrm{Im}(E^\pm_i))=\mp 1$, 
i.e.~positive- and negative-energy poles lie, respectively,  below and above 
the real $q_0$-axis as illustrated in~\reffi{fig:q0poles}.

The $q_0$-integration is carried out by closing the contour 
in the lower half-plane ($C_+$ contour),
and applying the residue theorem yields 
a sum over the residues of the positive-energy poles associated with each 
loop propagator,
\begin{eqnarray}
\label{eq:restheorem}
\calW_\Gamma %
\;=\;
-\ri\oint_{C_+} \hspace{-1mm}
\frac{\rd q_0}{2\pi}
\int %
\stdlmeasure\;\, 
\calIini_\Gamma(q)
\;=\;
{}-\sum_{i=0}^{n-1}
\int %
\stdlmeasure\; 
\mathrm{Res}_{E_i^+}\,\calIini_\Gamma(q_0,\vecq)
\,.
\end{eqnarray}
For this $(D-1)$-dimensional integral representation of loop integrals
we adopt the notation
\begin{eqnarray}
\label{eq:LTDintegAA}
\calW_\Gamma &=&  
\int \stdlmeasure\;\Iini_\Gamma(\vecq)
\quad\;\mbox{with}\quad\;
\Iini_\Gamma(\vecq)\,=\,
\sum_{i=0}^{n-1} R_\Gamma^{(i)}(\vecq)\,,
\end{eqnarray}
where the individual LTD residues read
\begin{eqnarray}
\label{eq:LTDintegB}
R_\Gamma^{(i)}(\vecq)\;=\;
{}-
\frac{N(q^0,\vecq)}{q^0-E^-_{i}} 
\prod_{j=0\atop j\neq i}^{n-1} \frac{1}{D_j(q^0,\vecq)}
\Bigg|_{q^0=E^+_{i}}
\;=\;
{}- \frac{N(E^+_{i},\vecq)}{2\eps_{i}} 
\prod_{j=0 \atop j\neq i}^{n-1} \frac{1}{(E^+_{i}-E^+_{j}) (E^+_{i}-E^-_{j})}\,.
\end{eqnarray}
Exploiting the similarity of~\refeq{eq:LTDintegAA}--\refeq{eq:LTDintegB}
with the conventional
representation~\refeq{eq:Ifourdimdef} of loop diagrams, we have automated
the calculation of $\Iini_\Gamma(\vecq)$ within the \OpenLoops framework. This
implementation supports the required LTD integrands for all relevant loop
diagrams and for arbitrary processes in the full Standard Model. From the
numerical viewpoint, the most expensive LTD ingredient is the loop numerator
$N(q)$. In \OpenLoops, this polynomial is separated into monomials as
\begin{eqnarray}
\label{eq:OLoneloopcoeff}
N(q) \,=\, \sum\limits_{r=0}^R
N_{\mu_1\ldots\mu_r}
q^{\mu_1}\ldots q^{\mu_r}\,,
\label{eq:Noneloop}
\end{eqnarray}
and the tensorial coefficients $N_{\mu_1\ldots\mu_r}$ are generated through
a numerical recursion. In doing so, \OpenLoops automatically merges diagrams
that share the same loop topology $\Gamma$ and also includes all relevant
ingredients of the virtual scattering probability~\refeq{eq:loopdiagWV},
i.e.~the loop--Born interference, colour and helicity sums, as well as 
the flux factor.
One of the attractive aspects of the polynomial representation~\refeq{eq:OLoneloopcoeff}
is that, once the
$N_{\mu_1\ldots\mu_r}$ coefficients are available, the polynomial
$N(q)$ can be evaluated at very high speed. This allows for an
efficient construction of the various subtraction terms that
enter~\refeq{eq:Isubtdef} and also helps boost the sampling in $q$ space
at fixed $\Phi_\rB$.
Note also that the polynomial representation~\refeq{eq:OLoneloopcoeff}
makes it possible to apply analytic operations, such as
derivatives and integrations, to $N(q)$, which are needed, for instance, in the
construction of UV subtraction terms.

\subsection[Physical and spurious singularities]{Physical and spurious singularities}
\label{eq:spursings}

\begin{figure}[t]
\centering
\includegraphics[width=0.95\textwidth]{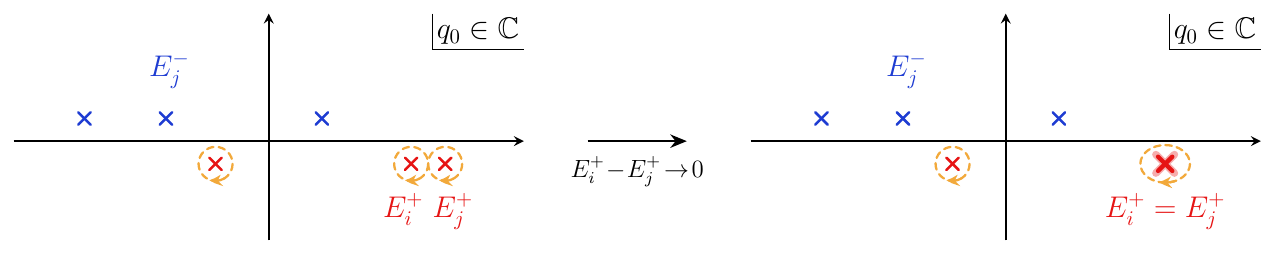}
\caption{Pole configuration with spurious singularities:
when two positive-energy poles approach each other (left), 
as shown in~\refeq{eq:dualcancA}
the respective residues feature spurious singularities that undergo 
dual cancellations. 
In the $E^+_i-E_j^+\to 0$ limit, 
the two poles merge into a  double pole (right), and the 
dual cancellation is guaranteed by the 
finiteness of closed contour integrals around higher-order poles,
see~\refeq{eq:dualcancB}.
}
\label{fig:spurpoles}
\end{figure}

The construction of the standard LTD integrands 
$\Iini_\Gamma(\vecq)$ does not pose any serious conceptual problem,
while the main challenge
is to find a fully general and algorithmic method 
to cancel their singularities in $\vecq$ space.
On the one hand, UV singularities depend only on the scaling of the LTD integrand at 
$|\vecq|\to \infty$, and the required subtractions can be 
constructed through appropriate asymptotic expansions
as discussed in \refse{subse:UV}.
On the other hand, the subtraction of local singularities, i.e.~singularities
that are confined to specific loci of $\vecq$ space, is significantly
more challenging. Local singularities can only arise from 
the denominators of the LTD residues~\refeq{eq:LTDintegB}, 
which feature two types of zeros corresponding to
\beqar
E_i^+(\vecq) \,=\, E_j^\sigma(\vecq)
\qquad\mbox{for}\quad \sigma\,=\,+
\quad\mbox{or}\quad
\sigma\,=\,-\,.
\eeqar
The case $\sigma=-$ corresponds to singularities of type $1/(E_i^+-E^-_j)$, 
which arise from
configurations where the integration contour in the complex $q_0$-plane
is pinched by a positive- and a negative-energy pole.
This gives rise to genuine poles of the LTD integrand, 
which represent physical IR or threshold singularities. Their
cancellation is the subject of 
\refses{se:cutsubtr}{se:Real}.
As for the case $\sigma=+$, i.e.~for singularities of type $1/(E_i^+-E^+_j)$,
the associated positive-energy poles in $q_0$ space are both on the 
same side of the real axis.
Thus, as illustrated in~\reffi{fig:spurpoles},
the $q_0$-integration contour is not pinched, and 
the $1/(E_i^+-E^+_j)$ poles  
do not give rise to 
any singularity in the full LTD integrand~\refeq{eq:LTDintegAA}.
For this reason, they are referred to as spurious singularities.

The fact that spurious singularities of the form $1/(E_i^+-E_j^+)$
are not present in the full LTD integrand
is due to subtle cancellations between
the LTD residues stemming from the $1/(q_0-E_i^+)$ and
$1/(q_0-E_j^+)$ poles in $q_0$ space.
In order to understand the general mechanism that governs these so-called 
dual cancellations, let us consider 
the example of a simple meromorphic function of $q_0$ 
with only two positive-energy poles at $q_0=E^+_i$ and $q_0=E^+_j$.
Closing the contour in the lower half-plane, integrating out $q_0$,
and taking the $E^+_j\to E_i^+$ limit yields
\beqar
\label{eq:dualcancA}
\frac{\ri}{2\pi}\oint_{C_+}\hspace{-2mm} \rd q^0 \frac{f(q^0)}{(q^0-E_i^+)(q^0-E_j^+)} 
\;=\; \frac{f(E_i^+)}{(E_i^+-E_j^+)} +\frac{f(E_j^+)}{(E_j^+-E_i^+)}
\;\underset{E_j^+\to E_i^+}{\xrightarrow{\hspace{6mm}}} \;
f^\prime(E_i^+)\,, 
\eeqar
where the dual singularity manifests itself in two residues, which cancel against each
other, giving rise to a finite result. The cancellation mechanism becomes
even clearer if one applies the $E^+_j\to E_i^+$ limit 
before the $q_0$ integration. In this case, the two nearby poles merge to form
a $1/(q_0-E^+_i)^2$ double pole, and the result of~\refeq{eq:dualcancA} is obtained through 
a Laurent expansion,
\beqar
\label{eq:dualcancB}
\frac{\ri}{2\pi}\oint_{C_+}\hspace{-2mm} \rd q^0 \frac{f(q^0)}{(q^0-E_i^+)^{2}} 
\;=\; \frac{\ri}{2\pi}\oint_{C_+}\hspace{-2mm} \rd q^0 \left[
\frac{f(E_i^+)}{(q^0-E_i^+)^2} 
+
\frac{f^\prime(E_i^+)}{q^0-E_i^+} 
+\dots
\right]
\;=\; f^\prime(E_i^+)\,.
\eeqar
This example shows that the underlying principle behind
dual cancellation is the vanishing of the integration along closed contours
enclosing isolated higher-order poles. For this reason, 
dual cancellations are at work also when several positive-energy poles
overlap, forming a single higher-order pole.

Finally, we observe that in~\refeq{eq:dualcancA}, which corresponds to the standard
LTD representation, the cancellation of dual singularities associated with 
different residues can give rise to severe 
numerical instabilities. On the contrary,
the use of expansions as in~\refeq{eq:dualcancB}
guarantees analytic cancellations and numerically
stable results. So far, the only problematic dual instabilities that we have encountered 
are the ones appearing in the deep UV regions,
for which we have developed dedicated expansions
as discussed in~\refse{se:dualUVinst}.

\FloatBarrier

\section{Ultraviolet singularities}
\label{se:uvcutsing}

In this section, we introduce tadpole subtraction terms
to cancel UV singularities in $\vecq$ space, and 
we match them to 
well-defined UV counterterms in combination with 
rational counterterms.
We also show that dual cancellations can lead to 
severe numerical instabilities in the UV regime, and
we present a systematic solution based on 
tadpole expansions.

\subsection{Local UV subtraction and renormalisation}
\label{subse:UV}

In the UV regime, the
scaling of $D$-dimensional loop integrands 
is characterised by their degree of divergence,
\beqar
X\,=\,D+R-2n\,,
\eeqar 
where $n$ is the number of loop propagators, $R$ is the rank
of the polynomial~\refeq{eq:OLoneloopcoeff}, and the 
loop integrand in~\refeq{eq:Ifourdimdef} scales as
\begin{eqnarray}
\label{eq:UVdivA}
\rd \calW_\Gamma 
\;\underset{q\to \infty}{\xrightarrow{\hspace{6mm}}}\;
{}-\ri 
\sfdlmeasure\;
\calIini_\Gamma(q)
\Big|_{q\to \infty}
\;\propto\;
\rd q\; q^{X-1}\,.
\end{eqnarray}
Loop integrands with $X\ge 0$ exhibit UV divergences that must be 
subtracted to render the integrals numerically tractable.
In the following, we first outline the subtraction procedure for standard
loop integrals in $D$ dimensions, and then extend it to $(D-1)$-dimensional LTD
integrals in~\refse{se:dualUVinst}. 
The key task is to construct an auxiliary subtraction term 
$\calIini^{(\mathrm{UV})}_\Gamma(q)$
that cancels the
UV singularity of the original integrand 
$\calIini_\Gamma(q)$ and is subsequently added back
upon analytic integration.
This operation is applied at the level of 
individual loop integrals~\refeq{eq:Ifourdimdef} and
results in 
\begin{eqnarray}
\label{eq:UVdivF}
\calW_{\Gamma}
\,=\,
{}-\ri \int \sfdlmeasure\;  
\left(\calIini_\Gamma(q)-\calIini^{(\mathrm{UV})}_\Gamma(q)\right)\bigg|_{D=4}
\;+\;
\calW_{\Gamma}^{(\rUV)}
\,,
\end{eqnarray}
where
\begin{eqnarray}
\label{eq:UVdivFb}
\calW^{(\rUV)}_\Gamma
&=&
{}-\ri \int \rD^D q\;
\calIini^{(\rUV)}_\Gamma(q)
\,.
\end{eqnarray}
Assuming the absence of 
IR singularities, the UV-subtracted integrand in~\refeq{eq:UVdivF}
can be integrated numerically in four dimensions, while
the subtraction term in~\refeq{eq:UVdivFb}
must be integrated analytically in $D=4-2\epsilon$ dimensions.\footnote{In practice, 
in \OpenLoops the coefficients of the loop numerators~\refeq{eq:OLoneloopcoeff}
are generated in four dimensions, and the rational terms 
associated with the missing $(D-4)$-dimensional parts of 
$N(q)$ are reconstructed through rational counterterms \cite{Ossola:2008xq,Draggiotis:2009yb,Garzelli:2009is,Shao:2011tg,Pittau:2011qp},
which are automatically generated together with
the usual UV CTs.} 
The resulting $1/\eps_\rUV$ poles correspond to the 
UV divergences of the original unsubtracted integrals,
and in~\refeq{eq:genvirtsubt} they cancel against the 
UV poles of the standard renormalisation counterterm
$\calW^{(\rren)}_{\rCT}(\Phi_\rB)$.
The remnant of this cancellation can be regarded as a finite matching term
that adapts the local UV subtraction to a well-defined renormalisation 
scheme, which can be controlled in a flexible way through the renormalisation 
constants implemented in \OpenLoops.

In order to cancel UV singularities in $q$ space,
the subtraction term in~\refeq{eq:UVdivF}
should correspond to an asymptotic UV expansion of the
original integrand, such that
\begin{eqnarray}
\label{eq:UVCTaa}
\lim_{q\to\infty}\calIini_\Gamma( q)
\;=\;\calIini_\Gamma^{(\mathrm{UV})}(q)\;+\;
\ord\left(q^{-p}\right)
\quad\;\mbox{with}\quad\;
p\,\ge\, D+1\,.
\end{eqnarray}
To this end, as in~\cite{%
Nagy:2003qn,
Becker:2010ng,
Becker:2012aqa,Sborlini:2016gbr,
Driencourt-Mangin:2017gop,
Capatti:2019edf},
we employ asymptotic expansions based on massive tadpole integrals~\cite{Misiak:1994zw,beta_den_comp}.
In this approach, loop propagators are recast into
\beqar
D_{i}( q) \;=\; (q+p_{i})^2-m_{i}^2
\,=\, \left( q^2-\mutad^2\right) - \Delta_{i}(q)
\,,
\eeqar
where $\Delta_{i}(q)={}-2 q p_i - p_i^2-\mutad^2+m_i^2$ and $\mutad$ is an auxiliary tadpole mass.
The required subtraction terms are generated by 
expanding the loop integrand in $\Delta_{i}(q)/(q^2-\mutad^2)$, 
which scales as $1/q$, and retaining 
only UV-divergent contributions. For an integrand with degree of divergence $X$,
this procedure yields a subtraction term of the form
\begin{eqnarray}
\label{eq:UVCTa}
\calIini_\Gamma^{(\mathrm{UV})}(q)
&=& 
\sum_{w=0}^{X}
\calIini_{\Gamma,w}^{(\mathrm{UV})}(q)
\quad\;\mbox{with}\quad\;
\calIini_{\Gamma,w}^{(\mathrm{UV})}(q)\;=\;
\sum_{p=n}^{n+X-w}
\frac{U_{w,p}(q)}{(q^2-\mutad^2)^{p}}\,,
\end{eqnarray}
where the expansion is split into contributions with homogeneous scaling behaviour,
$\calIini_{\Gamma,w}^{(\mathrm{UV})}(q)\propto q^{w-D}$,
where $w\in[0,X]$ is their degree of divergence,
while the tadpole-integral numerators $U_{w,p}(q)$
are homogeneous polynomials of degree $r=2p+w-D$,
and $n$ is the number of original loop propagators.

\subsection{LTD representation and dual UV instabilities}
\label{se:dualUVinst}

Let us now discuss the implementation of the 
tadpole subtraction~\refeq{eq:UVdivF}--\refeq{eq:UVCTa}
in the LTD framework and its contribution to the
$\Iini^{(\rUV)}_{\rST}$ terms in~\refeq{eq:Isubtdef}--\refeq{eq:genvirtsubt}.
The integrated UV subtraction term on the r.h.s.~of~\refeq{eq:genvirtsubt}
corresponds to the
integrals~\refeq{eq:UVdivFb}, which are computed analytically in 
$D$ dimensions\footnote{For convenience, 
in~\refeq{eq:genvirtsubt} all STs are represented as $(D-1)$-dimensional integrals.
However, the UV STs are directly integrated in $D$~dimensions.}
and implemented on a diagram-by-diagram basis. As for the 
$\Iini^{(\rUV)}_{\rST}$ term  on the r.h.s.~of~\refeq{eq:Isubtdef}, it corresponds to the
LTD representation of~\refeq{eq:UVCTa}, which is also 
implemented at the level of individual one-loop topologies. 
More explicitly, as for UV-convergent loop integrals, 
the UV-subtracted integrals in~\refeq{eq:UVdivF}
are also converted into $(D-1)$-dimensional LTD integrals
by closing the contour in the lower half-plane and integrating 
over $q_0$. This yields
\begin{eqnarray}
\label{eq:UVCTb}
{}-\ri \int \rD^4 q 
\;
\left[\calIini_\Gamma(q)-\calIini^{(\mathrm{UV})}_\Gamma(q)\right]
\,=\,
{}\int %
\rD^3 q 
\;
\left[\Iini_\Gamma(\vecq)-\Iini^{(\mathrm{UV})}_\Gamma(\vecq)\right]\,,
\eeqar
where the tadpole subtraction terms~\refeq{eq:UVCTa} assume the form
\beqar
\label{eq:LTDUVCTs}
\Iini^{(\mathrm{UV})}_\Gamma(\vecq)
\,=\,
\sum_{w=0}^{X} \Iini^{(\mathrm{UV})}_{\Gamma,w}(\vecq)
\quad\;\mbox{with}\quad\;
\Iini^{(\mathrm{UV})}_{\Gamma,w}(\vecq)
\;=\;
{}-\sum_{p=n}^{n+X-w}
\frac{1}{(p-1)!}
\,\frac{\partial^{p-1}}{
\partial q_0^{p-1}}
\Bigg|_{q_0=\eps_{\tad}}\,
\frac{U_{w,p}(q_0,\vecq)}{(q_0+\eps_{\tad})^{p}}
\,,
\nonumber\\
\end{eqnarray}
and $\eps_{\tad}=\sqrt{|\vecq|^2+\mutad^2}$\,.
In the \OpenLoops framework, 
the polynomials 
$U_{w,p}(q_0,\vecq)$ and their derivatives, which enter the residues
of $U_{w,p}(q)/(q^2-\mutad^2)^p$
on the r.h.s.~of~\refeq{eq:LTDUVCTs}, 
are implemented in a fully automated way thanks to the
tensor-coefficient representation~\refeq{eq:Noneloop} of the 
loop numerators.

Let us now focus on the UV scaling behaviour of the various terms in~\refeq{eq:UVCTb}. Since both sides of the equation must feature the same scaling~\refeq{eq:UVdivA}
as the original $D$-dimensional integral,
the LTD terms on the r.h.s.~should obey
\beqar
\label{eq:UVexpscaling}
\rd^{3}\vecq \,\Iini_\Gamma(\vecq)
\;\simeq\,
{}-\rd^{3}\vecq\,\Iini^{(\mathrm{UV})}_\Gamma(\vecq)
\;\propto\;
\rd^{4}q \,\calIini_\Gamma(q)
\;\propto\;
\rd|\vecq|\, |\vecq|^{X-1}\,.
\eeqar
In the case of the LTD subtraction term,
this scaling is respected by all ingredients of~\refeq{eq:LTDUVCTs}, 
where the various $\Iini^{(\mathrm{UV})}_{\Gamma,w}(\vecq)$ are sums of 
terms with fixed degree of divergence $w\le X$.
Instead, the individual LTD residues in the 
unsubtracted integrand~\refeq{eq:LTDintegAA}--\refeq{eq:LTDintegB} 
turn out to scale as
\beqar
\rd^{3}\vecq \,R^{(i)}_{\Gamma}(\vecq)
\;\propto\;
\rd|\vecq|\, |\vecq|^{X+n-2}\,,
\eeqar
i.e.~they feature a relative enhancement of order $|\vecq|^{n-1}$ 
as compared to the full integrand. 
This results in large cancellations that reduce the 
numerical accuracy by $(n-1)\times\mathrm{log}_{10}(|\vecq|/\sqrt{s})$ digits,
calling for an alternative representation of the LTD integrand in  the deep UV region.

\begin{figure}[t]
\centering
\includegraphics[width=0.991\textwidth]{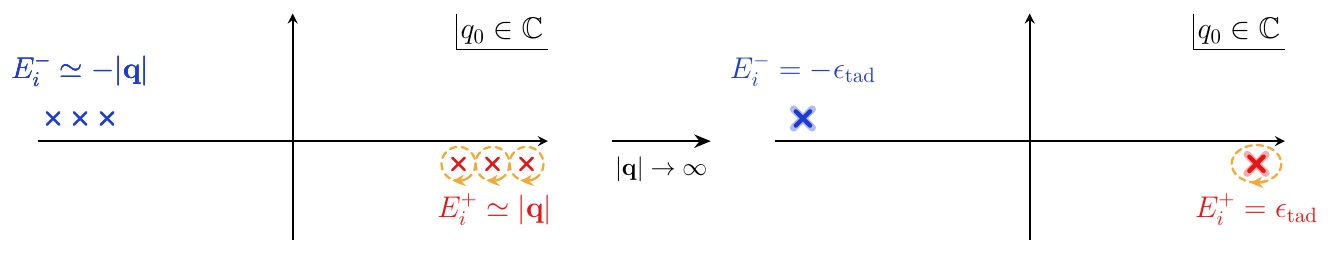}
\caption{Position of LTD poles in the UV regime: 
at $|\vecq|\to\infty$ all $E^\pm_i$ poles approach $\pm|\vecq|$ giving rise to
severe dual cancellations and numerical instabilities (left). 
This problem is cured by the tadpole expansion~\refeq{eq:fulltadexp}, which 
merges all nearby poles in a single higher-order pole (right), 
thereby ensuring analytic dual cancellations and
numerical stability.
}
\label{fig:UVpoles}
\end{figure}

As illustrated in~\reffi{fig:UVpoles}, the origin of the 
enhancement lies in the fact that 
the positions~\refeq{eq:LTDenergies} of all $E_i^\pm$ LTD poles
converge to $\pm |\vecq|$ in the UV limit. More precisely, as a result of 
\beq
\label{eq:UVCTd}
E_i^\pm \;=\; \pm |\vecq| + \delta E_i^\pm 
\quad\;\mbox{with}\quad\; \delta E_i^\pm \,=\,\ord\left(|\vecq|^{0}\right)\,,
\eeq
the contribution of each off-shell propagator $D_j(q)$ to the 
$i^{\mathrm{th}}$ LTD residue scales as
\beq
\label{eq:UVCTf}
\frac{1}{D_j(q)}\Bigg|_{q_0=E^+_i}\,=\,\frac{1}{(E^+_i-E^-_j)(E^+_i-E^+_j)}
\,\approx\,
\frac{1}{2|\vecq|(\delta E^+_i-\delta E^+_j)} 
\,=\,\ord\left(|\vecq|^{-1}\right)\,,
\eeq
i.e.~at variance with the usual $1/q^2$ scaling of off-shell loop propagators 
in $D$ dimensions, each of the $n-1$ off-shell propagators within an 
LTD residue is enhanced by a relative factor $|\vecq|$.
The origin of this behaviour lies in the $q_0=E^+_i$
on-shell condition, which implies $(q+p_i)^2=m_i^2$ and 
$(q+p_j)^2= 2q (p_j-p_i)+m_i^2+p_j^2-p_i^2 = \ord(q)$, while
in the LTD representation~\refeq{eq:UVCTf}
it manifests itself through
\beqar
\frac{|\vecq|}{E^+_i-E^+_j}
&\underset{\vecq \to\infty}{\xrightarrow{\hspace{5mm}}}&
\infty\quad\forall\quad j\neq i\,.
\eeqar 
This indicates that the $\ord(|\vecq|^{n-1})$ enhancement 
is due to the asymptotic convergence of all positive-energy LTD poles 
towards $|\vecq|$. Thus, we are dealing
with spurious UV singularities that
disappear through dual cancellations across different LTD residues,
as discussed in~\refse{eq:spursings}.

As for the UV subtraction term~\refeq{eq:LTDUVCTs}, 
thanks to the asymptotic tadpole expansion, 
dual cancellations are controlled in analytic form and 
become exact.
More explicitly, the tadpole expansion
replaces the $n$ positive-energy LTD poles 
at $q_0=E_i^+$ by higher-order poles that are
all located at $q_0=\eps_{\mathrm{tad}}$, and, 
after Laurent expansion, all remaining 
$1/(q_0-\eps_{\mathrm{tad}})^m$
poles with $m>1$  integrate to zero.
Since the asymptotic expansion does not suffer from large dual
cancellations, we have extended it to the whole LTD integrand on the
r.h.s.~of~\refeq{eq:UVCTb}, thereby curing the numerical 
instabilities of the original LTD integrand in the deep UV region.
More explicitly, 
applying the tadpole expansion to the original integrand up to
terms with negative degree of divergence $w=-Y$, 
and cancelling the UV-singular contributions with $w\in[0,X]$,  
we have generated manifestly UV-finite expansions
\beqar
\label{eq:fulltadexp}
\Iini_\Gamma(\vecq) - 
\Iini^{(\mathrm{UV})}_\Gamma(\vecq)
\,=\,
\sum_{w={}-Y}^{-1} \Iini^{(\mathrm{UV})}_{\Gamma,w}(\vecq)
\;+\;\mathcal{O}(|\vecq|^{-p})
\quad\;\mbox{with}\quad\;
p\ge D+1+Y\,,
\eeqar
which include terms up to relative order $|\vecq|^{1-Y}$ for the
UV-finite part of the LTD integrand. In~\OpenLoops, this
approach is currently implemented up to fourth-order terms in the full expansion,
which corresponds to $Y=4-X$, and is applied dynamically in the deep UV region.

\FloatBarrier

\section{Local threshold subtraction}
\label{se:cutsubtr}

In this section we present a general method for the local subtraction of
threshold singularities. 
\refse{subse:2cuts} is devoted to double cuts, 
which are subtracted along the lines of~\cite{Kermanschah:2021wbk,Kermanschah:2026ptv}.
In~\refse{subse:3cuts},
we introduce a new systematic framework, 
based on the nested subtraction of double and triple cuts, 
to handle intersections between double cuts and their interplay with spurious and IR singularities.

\subsection{Double cuts} 
\label{subse:2cuts}

\begin{figure}[t]
\centering
\raisebox{-0.5\height}{\includegraphics[width=0.45\linewidth]{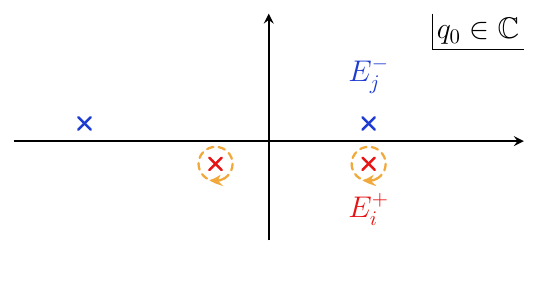}}%
\hspace{3em}%
\raisebox{-0.5\height}{\includegraphics[width=0.375\linewidth]{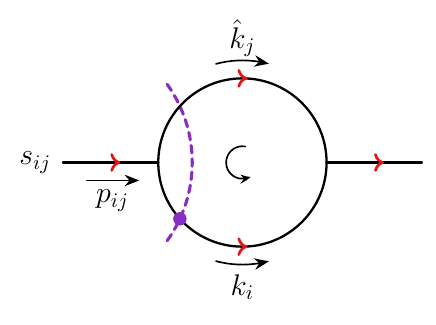}}
\vspace{-2mm}
\caption{LTD pole configuration of an $ij$ double cut (left):
the $q_0$-integration contour is pinched by 
a positive-energy pole at $E_i^+$ and a
negative-energy pole at $E_j^-$.
The corresponding bubble topology (right)
involves an $ij$ double cut
(dashed violet line), which originates from the
$i^\rth$ propagator as indicated by the dot.
The arrow in the centre indicates the routing of the
loop momentum $q$, 
and the red arrows on the internal lines indicate the direction of 
the loop-energy flow on the cut surface.
Since the cut is carried by the $i^\rth$ residue, the
$i^\rth$ and $j^\rth$ propagators feature, respectively, positive
($k_i^0= + \eps_i$) and negative ($k_j^0= - \eps_j$) 
energy flow w.r.t.~the routing of $q$.
For convenience,
we parametrise the double-cut kinematics in terms of the 
positive-energy loop four-momenta
$k_i$ and $\hat{k}_j=-k_j$.
}
\label{fig:2cutA}
\end{figure}

As discussed in~\refse{eq:spursings} and illustrated in~\reffi{fig:2cutA}, threshold singularities arise from the
interplay between positive-energy and negative-energy poles in $q_0$ space.
When the integration contour is pinched between two poles at
$E_i^+(\vecq)$ and $E_j^-(\vecq)$, 
the LTD integrand 
develops a double-cut singularity of the form
\begin{eqnarray}
\label{eq:thresholdE}
\frac{1}{E^+_i-E^-_j}
\;=\;
\frac{1}{E^+_i-E^-_j-\ri 0}
\;=\;
\PVal\left(\frac{1}{E^+_i-E^-_j}\right)
+\ri\pi\delta\left(E^+_i-E^-_j\right)\,,
\end{eqnarray}
where the $\ri\pi$ term contributes to the absorptive part of the scattering amplitude, 
and its sign is determined  by Feynman's 
causal prescription in~\refeq{eq:LTDenergies}.

For a systematic discussion of cut singularities in 
the complete LTD 
integral~\refeq{eq:LTDintegAA}--\refeq{eq:LTDintegB} we define 
the auxiliary functions
\begin{eqnarray}
\label{eq:LTDintegD}
g_\Gamma^{(i\,j_1\dots\,j_m)}(\vecq)\;=\, 
{}- N(E^+_{i},\vecq) 
\prod_{k=0 \atop k\neq i,j_1, \dots, j_m}^{n-1} \frac{1}{D_k(E^+_{i},\vecq)}\,,
\end{eqnarray}
which are related to the residues $R_\Gamma^{(i)}(\vecq)$  upon factorisation of the 
$1/2\epsilon_i$ and the 
$1/D_j(E^+_i,\vecq)$ terms with $j=j_1,\dots j_m$. In this way,
the contribution of the $i^\mathrm{th}$ LTD residue 
to~\refeq{eq:LTDintegAA} can be written as
\begin{eqnarray} 
\label{eq:thresholdK} 
\calW_\Gamma^{(i)}
\;=\;
\int 
\frac{\rD^3 \veck_i}{2\eps_i}\,
g^{(i)}_\Gamma(\vecq)
\;=\;
\int 
\frac{\rD^3 \veck_i}{2\eps_i}\,
\frac{g^{(ij)}_\Gamma(\vecq)}{D_j(E_i^+,\vecq)}
\,,\qquad\;\;
\end{eqnarray}
where on the r.h.s.~we have factorised the denominator that gives rise to the
$ij$-cut singularity~\refeq{eq:thresholdE},
\beqar
\label{eq:LTDintegC}
D_j(E^+_i,\vecq)
\;=\;
(E^+_i-E^+_j) (E^+_i-E^-_j)\,,
\eeqar
and $\veck_i=\vecq+\vecp_i$.
Note that the functions~\refeq{eq:LTDintegD}, the
integration measure $\mathrm{D}^3\veck_i/(2\eps_i)$,
and the off-shell denominator~\refeq{eq:LTDintegC}
are independently invariant w.r.t.~Lorentz transformations 
of the external momenta and of 
the on-shell loop momentum $k^\mu_i=(\eps_i,\veck_i)^\rT$.

In order to enable numerical integration
in the presence of single or multiple $ij$-cuts, we
cancel the associated $1/D_j(E_i^+,\vecq)$
singularities %
through local subtractions of the form
\beqar
\label{eq:custsubtidea}
g^{(i)}_\Gamma(\vecq)\;\;\longrightarrow\;\;
\left(1-\Scut{2,ij}\right)\; g^{(i)}_\Gamma(\vecq)
\;:=\;
\frac{1}{D_j(E_i^+,\vecq)}
\left[
g^{(ij)}_\Gamma(\vecq)
- 
\Scut{2,ij}
g^{(ij)}_\Gamma(\vecq)
\right]
\,.
\eeqar
The subtraction terms are derived from the general form of 
$ij$-cut singularities,
which depends only on the loop denominators
$D_i(q)$ and $D_j(q)$,
and can be understood at the level of the corresponding 
bubble topology shown in~\reffi{fig:2cutA}.
The relevant kinematic quantities are the internal masses $m_i$ and $m_j$,
as well as the four-momentum that flows through the cut,
\begin{eqnarray}
\label{eq:thresholdA}
p^\mu_{ij}
&=& 
k^\mu_{i}-k^\mu_{j}\,=\,
p^\mu_{i}-p^\mu_{j}\,.
\end{eqnarray}
The conditions for the existence of a cut singularity at $E_i^+=E_j^-$ are
\begin{eqnarray}
\label{eq:thresholdB}
s_{ij}\,=\,p^2_{ij}\,>\, (m_i+m_j)^2\,,
\qquad
p^0_{ij}> 0\,,
\end{eqnarray}
where $p^0_{ij}> 0$ implies that the singularity at hand belongs to the
$E_i^+$ residue. Vice versa, when $p^0_{ij}$ is negative, 
$p^0_{ji} = {}-p^0_{ij}> 0$ implies that we are dealing with a 
$ji$-cut, which shows up in the $E_j^+$ residue and has the form 
$1/(E_j^+-E_i^-)$.

\begin{figure}[t]
\centering
\includegraphics[width=0.82\linewidth]{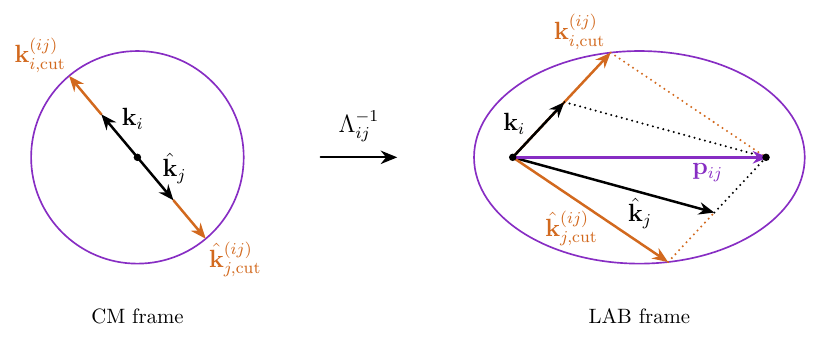}
\caption{Schematic representation of the geometry of the 
$ij$-cut singularity of~\reffi{fig:2cutA} in the
cut-CM frame of the $ij$-cut (left) and in the LAB frame (right).
In the CM frame, where $\vecp_{ij}=0$,
the loop momenta $\veck_i$ and $\hat\veck_j$ are back to back, 
the cut surface is a sphere, and the 
cut projection~\refeq{eq:cutrescaling} 
rescales both loop momenta while preserving their directions.
In the LAB frame, as a result of the boost $\Lambda^{-1}$ that connects 
it to the CM frame, the cut surface becomes an ellipsoid,
and the vector that connects its foci corresponds to the external momentum 
$\vecp_{ij}=\veck_i+\hat\veck_j$. Assuming $m_i=0$, 
the cut projection rescales the ``residue'' momentum $\veck_i$ 
without changing its direction also in the LAB frame. In contrast 
it does not preserve the direction of $\hat\veck_j$, and 
when $m_i>0$ it also changes the direction of $\veck_i$.
}
\label{fig:cutsphere}
\end{figure}

Exploiting the manifestly Lorentz-invariant form
of~\refeq{eq:thresholdK}, the
subtraction~\refeq{eq:custsubtidea} for each $ij$-cut can be defined in a
cut-dependent frame and boosted to the LAB frame
where  we compute~\refeq{eq:thresholdK} 
for all cuts and loop topologies.
In this way, one can take advantage of the 
symmetric form of double-cut singularities in 
the rest frame of the external cut momentum~\refeq{eq:thresholdA}, 
i.e.~the frame where
\begin{eqnarray}
\label{eq:cutCTC}
\vecp_{ij}^{(\ssrCM)} \;=\; 0\,,\qquad
\cmsymb{p}{ij}{0\,} \;=\;  \sqrt{s_{ij}}
\,.
\end{eqnarray}
This reference will be referred to as the centre-of-mass (CM) frame
of the $ij$-cut and is related to the LAB frame via a boost in the $\vecp_{ij}$ 
direction. In the cut-CM frame the cut propagators
have identical three-momenta  $\veck_{i}^{(\ssrCM)}=\veck_{j}^{(\ssrCM)}$.
Thus the geometry of the double-cut singularity 
corresponds to the kinematics of a two-body decay of a particle at rest,
i.e.~to a spherical surface, where the decay products are back-to-back
with a constant momentum as required by energy conservation 
(see~\reffi{fig:cutsphere}).

This spherical symmetry can be highlighted 
by expressing the 
off-shell loop denominator in~\refeq{eq:LTDintegC} in terms of the
energy $\cmsymb{\eps}{i}{}$ of the on-shell loop momentum $k_i$ as
\beqar
\label{eq:cutCTFb}
D_j(q)\Big|_{q^0=E_i^+}
\;=\;
\left(k_j^2- m_j^2+\ri 0\right) \Big|_{{k_i^2=m_i^2-\ri 0,\;k_i^0>0}}
\;=\;
-2 \sqrt{s_{ij}}\left(\cmsymb{\eps}{i}{} -  \cmsymbC{\eps}{i,\rcut}{ij}-\ri 0\right)\,, 
\eeqar
where $D_j$ features a linear dependence on $\cmsymb{\eps}{i}{}$, and its zero 
is located at the fixed cut energy 
\beqar
\label{eq:cutCTG}
\cmsymbC{\eps}{i,\rcut}{ij}
\;=\;
\frac{\sqrt{s_{ij}}}{2}\left[1
+\frac{m_i^2-m_j^2}{s_{ij}}
\right]\,.
\eeqar
Thus in $\veck_{i}^{(\ssrCM)}$~space the $ij$-cut surface defined by
\beqar
\cmsymb{\eps}{i}{}\;=\;\sqrt{\left(\veck_{i}^{(\ssrCM)}\right)^2+m_i^2}
\;=\; \cmsymbC{\eps}{i,\rcut}{ij}
\eeqar
is a sphere of squared 
radius 
\beqar
\label{eq:cutCTH}
\big|\cmsymbC{\veck}{i,\rcut}{ij}\big|^2
\;=\;
\left(\cmsymbC{\eps}{i,\rcut}{ij}\right)^2
-m_i^2
\;=\;
\frac{\lambda(s_{ij},m_i^2,m_j^2)}{4 s_{ij}}\,,
\eeqar
where $\lambda(x,y,z)$ 
is the K\"all\'en function.

In order to exploit the spherical geometry of 
the singularity in the cut-CM frame we adopt a spherical 
parametrisation of the on-shell loop momentum,
\beqar
\cmsymb{\veck}{i}{}
\;\equiv\;
\cmsymb{\veck}{i}{}\left(\cmsymb{\eps}{i}{},\cmsymb{\Omega}{i}{}\right)\,,
\eeqar
which turns the residue integral~\refeq{eq:thresholdK} into
\beqar
\label{eq:cutCTJ}
\calW_\Gamma^{(i)}
\,=\,
{}-
\frac{1}{\sqrt{s_{ij}}}
\int_{S^2} \frac{\rd \cmsymb{\Omega}{i}{}}{16\pi^3}
\int_{m_i}^\infty 
\frac{\rd \cmsymb{\eps}{i}{}}%
{\cmsymb{\eps}{i}{}-\cmsymbC{\eps}{i,\rcut}{ij}-\ri 0}\,
f^{(ij,\ssrCM)}_\Gamma\big(\cmsymb{\eps}{i}{},\cmsymb{\Omega}{i}{}\big)
\,,
\eeqar
with
\beqar
\label{eq:cutCTJa}
f^{(ij,\ssrCM)}_\Gamma\big(\cmsymb{\eps}{i}{},\cmsymb{\Omega}{i}{}\big)
\,=\,
\big|\cmsymb{\veck}{i}{}\big|
\; g^{(ij,\ssrCM)}_\Gamma\big(\cmsymb{\vecq}{}{}\big)\,,
\qquad
\cmsymb{\vecq}{}{}= \cmsymb{\veck}{i}{} -\vecp_i\,.
\eeqar
In this representation, it is natural to handle 
the singularity as a univariate function of $\cmsymb{\eps}{i}{}$
at fixed $\cmsymb{\Omega}{i}{}$
and to cancel it through a subtraction at
$\cmsymb{\eps}{i}{}\to \cmsymbC{\eps}{i,\rcut}{ij}$. 
More precisely, the cut subtraction is implemented
through the replacement
\beqar
\label{eq:cutCTCMa}
f^{(ij,\ssrCM)}_\Gamma
\big(\cmsymb{\eps}{i}{},\cmsymb{\Omega}{i}{}\big)
\,\longrightarrow\,
f^{(ij,\ssrCM)}_\Gamma\big(\cmsymb{\eps}{i}{},\cmsymb{\Omega}{i}{}\big)
\,-\,
\rho(\cmsymb{\eps}{i}{},\cmsymbC{\eps}{i,\rcut}{ij})\,
f^{(ij,\ssrCM)}_\Gamma\big(\cmsymbC{\eps}{i,\rcut}{ij},\cmsymb{\Omega}{i}{}\big)
\,,\eeqar
where the residue is supplemented by a smearing function that obeys
\beqar
\label{eq:cutsmearing}
\rho(\eps,\eps_\rcut)\; 
\underset{\eps \,\to\, \eps_\rcut}{\xrightarrow{\hspace{8mm}}}\; 1\,,
\qquad\quad%
\int \rd\eps\, \frac{\rho(\eps,\eps_\rcut)}{\eps-\eps_\rcut-\ri 0}
\;=\;0\,,
\eeqar
and can be obtained from any
real-valued $\rho_0(\eps,\eps_\rcut)$ 
with $\int \rd\eps\, \rho_0(\eps,\eps_\rcut)=1$
and $\rho_0(\eps_\rcut,\eps_\rcut)=1$
by setting
\beqar
\rho(\eps,\eps_\rcut) \;=\;
\big[1-C[\rho_0](\eps-\eps_\rcut)\big]
\rho_0(\eps,\eps_\rcut)\,,\qquad
C[\rho_0]
\;=\;
\int \rd\eps\, \frac{\rho_0(\eps,\eps_\rcut)}{\eps-\eps_\rcut-\ri 0}\,.
\eeqar
In this way, the absorptive contribution in~\refeq{eq:thresholdE}
is captured in analytic form through $\mathrm{Im}(C[\rho_0])=\pi$ and added back
through the cut subtraction term in the form of a smooth distribution.
As for the residue on the r.h.s.~of~\refeq{eq:cutCTCMa} we have
\beqar
f^{(ij,\ssrCM)}_\Gamma\big(\cmsymbC{\eps}{i,\rcut}{ij},\cmsymb{\Omega}{i}{}\big)
\;=\;
\big|\cmsymbC{\veck}{i,\rcut}{ij}\big|\,
g^{(ij,\ssrCM)}_\Gamma\big(\cmsymbC{\vecq}{\rcut}{ij}\big)\,,
\qquad
\cmsymbC{\vecq}{\rcut}{ij}\;=\;\cmsymbC{\veck}{i,\rcut}{ij}-\vecp_i\,, 
\eeqar
where $\cmsymb{\veck}{i,\rcut}{}$ is obtained from 
$\cmsymb{\veck}{i}{}$ via 
$\cmsymb{\eps}{i}{}\to\cmsymbC{\eps}{i,\rcut}{ij}$ projection at 
fixed $\cmsymb{\Omega}{i}{}$, i.e.
\beqar
\label{eq:cutrescaling} 
\cmsymb{\veck}{i,\rcut}{}\;\;\to\;\;
\cmsymbC{\veck}{i,\rcut}{ij}\;=\;
{x}_{\rcut}^{(ij)}\,
\cmsymb{\veck}{i}{}\,,
\qquad
{x}_{\rcut}^{(ij)}\,
\,\;=\;
\frac{\big|\cmsymbC{\veck}{i,\rcut}{ij}\big|}{\big|\cmsymb{\veck}{i}{}\big|}\,.
\eeqar
Thanks to the Lorentz-invariant form
of the ingredients of~\refeq{eq:thresholdK},
the subtraction~\refeq{eq:cutCTCMa}
can be easily transposed from the 
cut-CM frame to the LAB frame, where it corresponds to a 
subtraction of the form~\refeq{eq:custsubtidea} with
\beqar
\label{eq:cutCTLABb}
\left(1-\Scut{2,ij}\right)\; g^{(i)}_\Gamma(\vecq)
\;=\;
\frac{1}{D_j(E_i^+,\vecq)}
\left[
g^{(ij)}_\Gamma(\vecq)
\,-\,
\rho(\cmsymb{\eps}{i}{},\cmsymbC{\eps}{i,\rcut}{ij})\;
{x}_{\rcut}^{(ij)}\,
g^{(ij)}_\Gamma(\vecq_\rcut^{(ij)})
\right]
\,.
\eeqar
Here $\vecq^{(ij)}_\rcut$ should be derived from $\vecq$
by connecting the LAB momenta
$\veck_i\to \veck_{i,\rcut}^{(ij)}$
through the cut projection~\refeq{eq:cutrescaling}, which relates 
their counterparts in the cut-CM frame.
This requires boosting back and forth 
between LAB and cut-CM frame. 
However,  in the case of 
massless on-shell loop momenta
($k_i^2=m^2_i=0$), the rescaling~\refeq{eq:cutrescaling} is Lorentz
invariant, and also 
$\cmsymb{\eps}{i}{}$,
$\cmsymbC{\eps}{i,\rcut}{ij}$ and
${x}_{\rcut}^{(ij)}$ can be 
obtained from Lorentz-invariant quantities in the LAB frame.
Thus, as discussed in~\refse{subse:3cuts}, 
the subtractions of $ij$ double cuts with $m_i=0$ 
can be directly implemented in the form~\refeq{eq:cutCTCMa}
in the LAB frame.

At the level of the complete LTD integrand~\refeq{eq:LTDintegAA},
which can be decomposed into residues as 
\beqar
\label{eq:fulltwocutsubA}
\Iini_\Gamma(\vecq)
\;=\;
\sum_{i}
R^{(i)}_\Gamma(\vecq)
\;=\;
\sum_{i}
\frac{g^{(i)}_\Gamma(\vecq)}{2\eps_i}
\,,
\eeqar
the subtraction operator in~\refeq{eq:cutCTLABb} 
acts only on the $g^{(i)}_\Gamma(\vecq)$ function
of the relevant residue and subtracts only the $ij$-cut
singularity. For the subtraction of 
all double cuts of a given one-loop diagram
we define
\beqar
\label{eq:fulltwocutsubB}
\Big(1-\Scut{2}\Big)\, \Iini_\Gamma(\vecq)
\;=\;
\Big(1-\sum_{i,j}\Scut{2,ij}\Big)
\, \Iini_\Gamma(\vecq)\,,
\qquad
\Scut{2,ij}\, 
\Iini_\Gamma(\vecq)\;=\;
\frac{1}{2\eps_i}\,
\Scut{2,ij}\,
g^{(i)}_\Gamma(\vecq)\,,
\eeqar
where the operator $\Scut{2}$
subtracts one by one all $ij$-cut singularities of the 
diagram at hand. This subtraction approach 
applies to any
combination of double cuts with arbitrary internal masses.
As discussed in~\refse{subse:3cuts}, 
for the complete cancellation of 
threshold singularities it needs to be combined
with a special treatment of triple cuts and of the
intersections of threshold, IR, and spurious singularities.

\subsection{Triple cuts}
\label{subse:3cuts}

In this section we present a systematic approach to circumvent triple-cut
singularities for generic $e^+e^-$ processes in massless QCD,
i.e.~restricting ourselves to loop topologies with a single time-like
incoming momentum, $p_{\mathrm{in}}=p_{e^+}+p_{e^-}$, and with massless loop
propagators.

\begin{figure}[t] %
\centering
\raisebox{-0.5\height}{\includegraphics[width=0.45\linewidth]{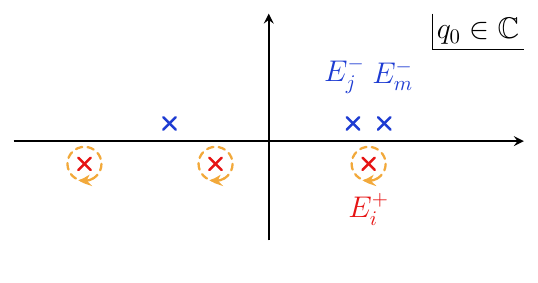}}%
\hspace{3em}%
\raisebox{-0.5\height}{\includegraphics[width=0.44\linewidth]{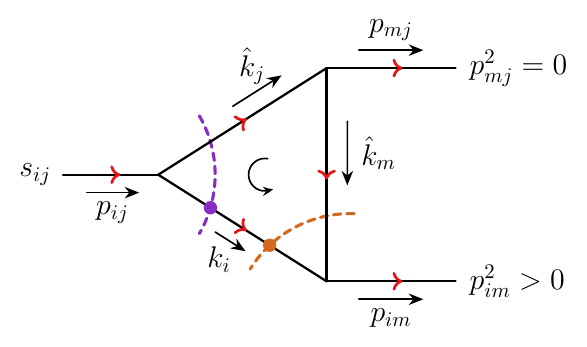}}
\caption{LTD pole configuration of an $\cutsymb{i}{jm}$ proper triple cut (left):
the $q_0$-integration contour is pinched by 
a positive-energy pole at $E_i^+$ and two
negative-energy poles at $E_j^-$ and $E^-_m$.
The corresponding triangle topology (right)
involves an $ij$ (violet) and an $im$ (orange) double cut, both originating from the
$i^\rth$ propagator, as indicated by the dots.
The arrow in the centre indicates the routing of the
loop momentum $q$, 
and the red arrows on the internal lines indicate the direction of 
the loop-energy flow on the cut surfaces.
Since both cuts originate from the $i^\rth$ residue,
the $i^\rth$ propagator and the other two propagators
feature, respectively,  positive
($k_i^0= +\eps_i$) and negative ($k_j^0= -\eps_j$, $k_m^0= -\eps_m$) 
energy flows w.r.t.~the routing of $q$.
For convenience,
we parametrise the triple-cut kinematics in terms of the 
positive-energy loop four-momenta
$k_i$, $\hat{k}_j= -k_j$ and $\hat{k}_m= -k_m$.
}
\label{fig:3cutA}
\end{figure}

\begin{figure}[t] %
\centering
\raisebox{-0.5\height}{\includegraphics[width=0.45\linewidth]{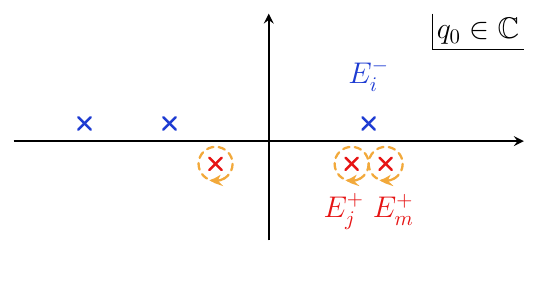}}%
\hspace{3em}%
\raisebox{-0.5\height}{\includegraphics[width=0.44\linewidth]{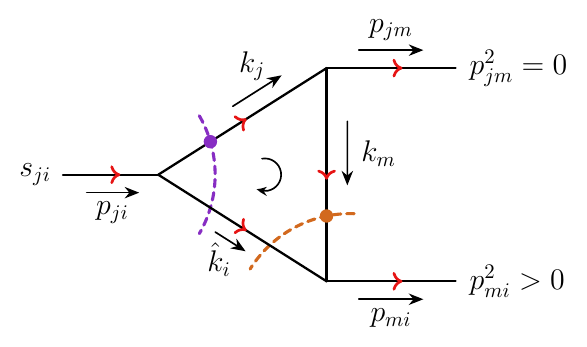}}
\caption{LTD pole configuration (left) and associated triangle topology
(right) for the $\cutsymb{jm}{i}$ split triple-cut counterpart of the 
$\cutsymb{i}{jm}$ proper tripe cut shown in \reffi{fig:3cutA}.
These two incarnations of the same $ijm$ triple cut are related to each other
through a flip of all loop momenta $k_s\to -k_s$ for $s=i,j,m$.
As a result of the inversion of the loop-momentum routing---which  turns positive-energy 
poles into  negative-energy poles and vice versa---the split triple cut
arises from a pinch configuration with $E_i^-=E_j^+=E_m^+$ 
and shows up in the $j^\rth$ and $m^\rth$ 
LTD residues.
}
\label{fig:3cutB}
\end{figure}

Triple cuts correspond to one-dimensional surfaces where  
three loop momenta $k_i$, $k_j$ and $k_m$ are simultaneously on-shell.
In general, any $ijm$ triple cut arises from the intersection
of two double cuts, 
and in the LTD framework each triple cut can assume two different forms
that will be referred to as proper and split triple cut.
A triple cut originating from the intersection of an
$ij$ with an $im$ double cut, both 
stemming from the $i^\rth$ LTD residue as in~\reffi{fig:3cutA}, 
will be referred to as an $\cutsymb{i}{jm}$ proper triple cut.
Vice versa, the intersection of a $ji$ with an $mi$ double cut,
stemming from the $j^{\mathrm{th}}$ and $m^{\mathrm{th}}$ LTD residues 
as in~\reffi{fig:3cutB}, will be called a split 
$\cutsymb{jm}{i}$ triple cut.

\begin{figure}[t] %
\centering
{\includegraphics[width=0.76\linewidth]{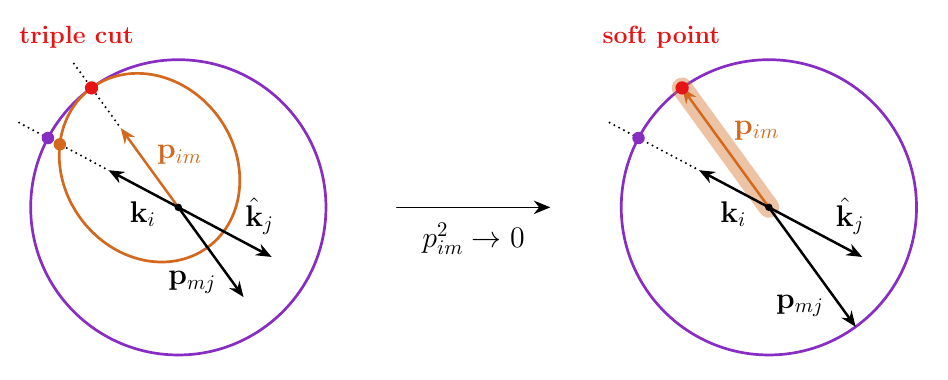}}
\caption{Schematic representation of 
the geometry of an $i|jm$ triple cut
(left) and its soft divergent limit (right) in the CM frame of the $ij$ cut.
The external and internal momenta are as in the triangle 
topology of~\reffi{fig:3cutA}.
For $p^2_{ij}>p^2_{im}>0$ and $p^2_{mj}=0$ 
(left), the spherical $ij$-cut surface (violet)
and the ellipsoidal $im$-cut surface (orange)
are tangent at the triple-cut point (red). 
The foci of the ellispoid are
connected by $\vecp_{im}$, and one of them lies in the center
of the $ij$-cut sphere.
The dotted lines represent cut-projection trajectories,
and the triple cut lies in the supercollinear region~\refeq{eq:3cutpoint},
which corresponds to $\veck_i= z_{j,\rcut}^{(\cutsymb{i}{jm})}\vecp_{im}$
in the CM frame of the $ij$~cut.
For $p^2_{im}\to 0$, the ellipsoidal $im$-cut surface degenerates
into a line segment (highlighted orange region) corresponding to the 
physical collinear region $\hat\veck_j = x \vecp_{mj}$ with $x\in[0,1]$,
while the triple cut is located on its $x=1$ endpoint,
which corresponds to the soft point, $\hat\veck_m=\hat\veck_j-\vecp_{mj}=0$.
}
\label{fig:3cutgeometry}
\end{figure}

\paragraph{Proper triple cuts.}
In analogy with the double-cut representation~\refeq{eq:LTDintegD}--~\refeq{eq:thresholdK},
in order to discuss an $\cutsymb{i}{jm}$ proper triple cut we write the $i^\rth$ LTD residue as
\beq
\label{eq:3cutD}
\calW_\Gamma^{(i)}
\;=\;
\int 
\frac{\rD^3 \veck_i}{2\eps_i}\,
g^{(i)}_\Gamma(\vecq)
\;=\;
\int 
\frac{\rD^3 \veck_i}{2\eps_i}\,
\frac{g^{(ijm)}_\Gamma(\vecq)}{D_j(E_i^+,\vecq)D_m(E_i^+,\vecq)}
\,,\qquad\;\;
\eeq
where the $j^\rth$ and $m^\rth$ propagators yield a two-fold cut singularity through
$1/[(E^+_i-E^-_j)(E^+_i-E^-_m)]$, and the triple cut is located at 
$E^+_i=E^-_j=E^-_m$. Its kinematics depends only on the loop denominators
$D_i(q)$, $D_j(q)$ and $D_m(q)$,
and can be understood at the level of the corresponding 
triangle topology presented in~\reffi{fig:3cutA}.
As shown there, in the triple-cut region the loop energy
flows in the direction of the loop momenta
$k_i$, $\hat k_j=- k_j$, and $\hat k_m=- k_m$.
Thus, when all loop propagators are massless,
an $\cutsymb{i}{jm}$ triple cut must obey
\beqar
k_i^2\;=\;0\,,\qquad
\hat k_j^2\;=\;(p_{ij}-k_i)^2\,=\,0\,,\qquad
\hat k_m^2\;=\;(\hat k_j-p_{mj})^2\,=\,0\,,
\eeqar
with $k^0_i>0$, $\hat k^0_j>0$ and $\hat k^0_m>0$. These conditions
can only be fulfilled when 
\beqar
p^2_{im}\;>\;0\,,\qquad
p^2_{mj}\;=\;0\,,
\eeqar
where $p^2_{im}\;>\;0$ is the necessary condition for the existence of the $im$ cut, while
the outgoing momenutm $p_{mj}$ must be massless due to
$p^2_{mj}=(\hat k_j-\hat k_m)^2= -2 \hat k_j \hat k_m \le 0$.
The latter condition also implies that 
the massless on-shell momenta $\hat k_j$ and $\hat k_m$ must be parallel to $p_{mj}$,
while their energies are fixed by the $ij$ cut.
As a consequence, in massless QCD the triple cut 
corresponds to a single point,
\beqar
\label{eq:3cutpoint}
\hat k_j\;=\;
\hat k_{j,\rcut}^{(\cutsymb{i}{jm})}\;=\;
z_{j,\rcut}^{(\cutsymb{i}{jm})}\, p_{mj}\,,
\qquad
z_{j,\rcut}^{(\cutsymb{i}{jm})} \;=\;\frac{s_{ij}}{s_{ij}-p^2_{im}}\,.
\eeqar
This means that the two cut surfaces are tangent to each other
as shown in~\reffi{fig:3cutgeometry}, 
and their contact point lies in the 
``supercollinear'' region where $\hat k_j\parallel p_{mj}$ with 
momentum fraction $z_{j,\rcut}^{(\cutsymb{i}{jm})}>1$, 
i.e.~beyond the region where the $j^\rth$ and $m^\rth$ propagators 
form a physical collinear singularity.

Let us now consider the interplay of double-cut singularities 
and their subtraction in the presence of a triple cut. 
Focussing on
massless QCD, we can exploit the fact that 
the cut-projection~\refeq{eq:cutrescaling} 
of the massless on-shell momentum  $k_i=(E^+_i,\veck_i)$
is Lorentz invariant, and can therefore be directly implemented 
in the LAB frame
as $k_{i,\rcut}^{(ij)}= {x}_{\rcut}^{(ij)}\,k_i$.
Moreover, all off-shell propagators~\refeq{eq:LTDintegC} 
feature a linear dependence on $\eps_i=|\veck_i|$, 
\beqar
\label{eq:simplLTDintegC}
D_j(E^+_i,\vecq)
\;=\; a_j(\Omega_i)\,\left(\eps_i - \eps^{(ij)}_{i,\rcut}(\Omega_i)\right)\,,
\eeqar
where $\Omega_i\equiv \veck_i/|\veck_i|$ in the LAB frame.
For these reasons, the CM-frame 
subtraction~\refeq{eq:cutCTJ}--\refeq{eq:cutCTCMa}
can be directly transposed to the LAB frame.
To this end, in analogy with~\refeq{eq:cutCTJa} we define
\beqar
\label{eq:LABffunctions}
f_\Gamma^{(ij_1\dots)}(\eps_i,\Omega_i)\;\equiv\;
f_\Gamma^{(ij_1\dots)}(\vecq)
\;:=\;|\veck_i|\,g_\Gamma^{(i\,j_1\dots\,j_m)}(\vecq)\,,
\eeqar
and we rewrite the $i^\rth$ residue as
\begin{eqnarray} 
\label{eq:masslesithres} 
\calW_\Gamma^{(i)}
\;=\;
\int 
\frac{\rD^3 \veck_i}{2\eps^2_i}\,
f^{(i)}_\Gamma(\eps_i,\Omega_i)
\;=\;
\int 
\frac{\rD^3 \veck_i}{2 \eps^2_i}\,
\frac{f^{(ij)}_\Gamma(\eps_i,\Omega_i)}{a_j\big(\eps_i - \eps^{(ij)}_{i,\rcut}\big)}\,,
\end{eqnarray}
where the angular dependence of $a_j$ and $\eps^{(ij)}_{i,\rcut}$ is kept implicit.
In this way, omitting for simplicity the smearing functions, the cut subtraction~\refeq{eq:cutCTLABb}
can be rephrased as
\beqar
\label{eq:masslesscutCT}
\left(1-\Scut{2,ij}\right)\; f^{(i)}_\Gamma(\eps_i,\Omega_i)
\;=\;
\frac{f^{(ij)}_\Gamma(\eps_i,\Omega_i)\,-\,
f^{(ij)}_\Gamma(\eps^{(ij)}_{i,\rcut},\Omega_i)
}{a_j\big(\eps_i - \eps^{(ij)}_{i,\rcut}\big)}
\,,
\eeqar
i.e.~as a residue subtraction in 
$\eps_i$-space at fixed LAB-frame angle $\Omega_i$. 
The combined subtraction of the $ij$ and $im$ double cuts 
that form an $\cutsymb{i}{jm}$ triple cut in~\refeq{eq:3cutD} yields
\beqar
\label{eq:direct3cutsubt}
\left(1-\Scut{2,ij}-\Scut{2,im}\right) f^{(i)}_\Gamma(\eps_i,\Omega_i)
\;=\,
\frac{1}{a_ja_m}
&&\hspace{-7mm}\left[
\frac{f^{(ijm)}_\Gamma(\eps_i,\Omega_i)
}{\Big(\eps_i - \eps^{(ij)}_{i,\rcut}\Big)
\Big(\eps_i - \eps^{(im)}_{i,\rcut}\Big)} 
\;-\;
\frac{f^{(ijm)}_\Gamma(\eps^{(ij)}_{i,\rcut},\Omega_i)
}{\Big(\eps_i - \eps^{(ij)}_{i,\rcut}\Big)
\Big(\eps^{(ij)}_{i,\rcut} - \eps^{(im)}_{i,\rcut}\Big)}
\right.
\nonumber\\[3mm]
&&\hspace{-7mm}
{}-\,
\left.\frac{f^{(ijm)}_\Gamma(\eps^{(im)}_{i,\rcut},\Omega_i)
}{\Big(\eps^{(im)}_{i,\rcut} - \eps^{(ij)}_{i,\rcut}\Big)
\Big(\eps_i - \eps^{(im)}_{i,\rcut}\Big)}
\right]\,,
\eeqar
where each subtraction term cancels the corresponding 
double-cut singularity and also involves a
$1/(\eps^{(ij)}_{i,\rcut}-\eps^{(im)}_{i,\rcut})$ contribution 
that diverges in the triple-cut limit. However, the latter singularity
cancels in the sum of the two subtraction terms, 
and one can show that all singularities at
$\eps_i \to \eps^{(ij)}_{i,\rcut}$,
$\eps_i\to \eps^{(im)}_{i,\rcut}$,
and
$\eps^{(ij)}_{i,\rcut}\to\eps^{(im)}_{i,\rcut}$, 
cancel in~\refeq{eq:direct3cutsubt}. 
The key to this cancellation mechanism lies in the fact that the cut 
singularities at hand are poles of a univariate function of $\eps_i$.
This is in turn guaranteed by the fact that proper triple cuts
involve double cuts that originate from the same LTD residue.
Thus proper triple cuts do not give rise to any singularity upon 
subtraction of the relevant double cuts.

\paragraph{Split triple cuts.}
We now turn to split triple cuts, i.e.~intersections of double cuts that
arise from different LTD residues. As shown in~\reffi{fig:3cutB}, inverting
the loop-momentum routing in the $\cutsymb{i}{jm}$ proper triple cut
of~\reffi{fig:3cutA} yields a split $\cutsymb{jm}{i}$ triple cut, which
consists of the combination of a $ji$ and an $mi$ double cut.
The associated cut singularities in the $j^\rth$ and $m^\rth$ 
residues arise from\footnote{Note that the existence of a double singularity of type 
$[(E^+_j-E^-_i)(E^+_j-E^+_m)]^{-1}$ in the $j^\rth$ residue
necessarily implies the presence of a dual singularity
$[(E^+_m-E^-_i)(E^+_m-E^+_i)]^{-1}$  in the $m^\rth$ residue.
Thus overlapping cut and dual singularities in the same sector
are necessarily part of a split triple cut.}
\beqar
\label{eq:split3cutsing}
\frac{1}{(E^+_j-E^-_i)(E^+_j-E^+_m)}\;\in\;
R^{(j)}\,,
\qquad
\frac{1}{(E^+_m-E^-_i)(E^+_m-E^+_j)}\;\in\;
R^{(m)}\,,
\eeqar
i.e.~the individual residues carry single threshold singularities,
$1/(E^+_j-E^-_i)$ or $1/(E^+_m-E^-_i)$, which overlap at the triple-cut
point $E^-_i=E^+_j=E^+_m$. Moreover, each cut singularity is accompanied by
a $1/(E^+_m-E^+_j)$ term that gives rise to spurious poles in the
supercollinear region $k_j = z p_{mj}$ with $z>1$, where the triple cut is
located. Combining the $j^\rth$ and $m^\rth$ residues such spurious poles
undergo a dual cancellation, and the remaining cut singularities are
equivalent to the ones stemming from a proper triple-cut configuration. 
However, since the double cuts at hand originate from different LTD residues, 
the respective subtractions involve independent cut projections~\refeq{eq:cutrescaling},
which jeopardise the above mentioned dual cancellation
and give rise to spurious singularities in the subtraction terms.

This problem can be circumvented by exploiting the fact that,
depending on the choice of the loop-momentum routing,
each triple cut can assume the form of a proper or a split  
triple cut. Thus $jm|i$ split triple cuts can be turned into
$i|jm$ proper triple cuts by inverting the routing of the 
loop momentum. More precisely, in order to keep $\vecq$ unchanged,
we will only invert the routing of $q_0$. This operation is 
equivalent to inverting the role of positive- and negative-energy poles 
in the LTD master formula~\refeq{eq:restheorem}
by closing the integration contour in the
upper half plane ($C_-$ contour). 
The resulting LTD integrand,
\begin{eqnarray}
\label{eq:restheoremflip}
\calF \Iini_\Gamma(\vecq)
\;=\;
-\ri\oint_{C_-} \hspace{-1mm}
\frac{\rd q_0}{2\pi}
\;\, 
\calIini_\Gamma(q)
\;=\;
\sum_{i=0}^{n-1}
\; 
\mathrm{Res}_{E_i^-}\,\calIini_\Gamma(q_0,\vecq)
\,,
\end{eqnarray}
is identical to $\Iini_\Gamma(\vecq)$, but the various singularities are distributed in 
a different way across individual residues.
The transformation $\Iini_\Gamma\to \calF \Iini_\Gamma $ will be referred to as a
contour flip. Since it turns proper triple cuts into split triple cuts, 
and vice versa, this transformation enables the elimination of 
all split triple cuts in any loop topology that is free from proper
triple cuts.

\begin{figure}[t] %
\centering
{\includegraphics[width=0.95\linewidth]{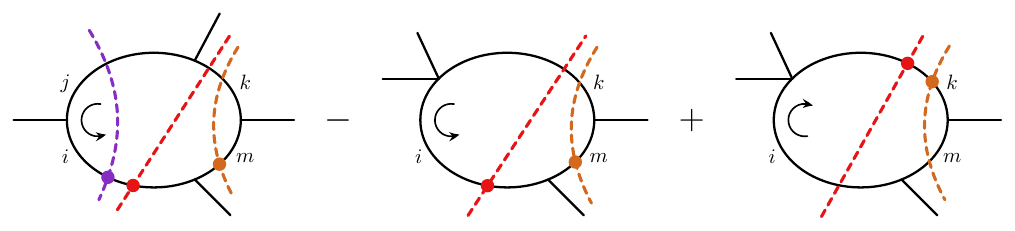}}
\caption{Example of a topology with a non-trivial triple-cut configuration
and schematic representation of the transformation~\refeq{eq:3cutsubopA}--\refeq{eq:split3cutsubt},
which converts split triple cuts into proper triple cuts.
The external legs on the left and right sides of the diagrams 
correspond, respectively, to incoming and outgoing momenta.
The box topology on the left side involves
an $\cutsymb{i}{jk}$ proper triple cut
and an $\cutsymb{im}{k}$ split triple cut.
The two triangle topologies represent the
subtraction of the $\cutsymb{im}{k}$ split triple cut
through $\Scut{3,imk}$
and its restoration in the form of 
a $\cutsymb{k}{im}$ proper triple cut
through $\hatScut{3,imk}$.
}
\label{fig:box3cutsubt}
\end{figure}

\paragraph{Nested cut subtraction.}
As illustrated in~\reffi{fig:box3cutsubt},
diagrams with $n\ge 4$ loop propagators can involve
combinations of proper and split triple cuts,
which need to be separated from each other 
and treated in a different way. 
To this end we introduce a decomposition of the LTD integrand into 
a triple-cut free contribution and a sum of independent triple cuts,
\beqar
\label{eq:3cutsubopA}
\Iini_\Gamma (\vecq)\;=\; \left(1-\Scut{3}\,\right)\Iini_\Gamma (\vecq)\,+\,
\hatScut{3} \Iini_\Gamma (\vecq)\,,
\eeqar
where 
\beqar
\label{eq:3cutsubopB}
\Scut{3}\,\Iini_\Gamma (\vecq)\;=\; \sum_{ijm}\Scut{3,ijm}\,\Iini_\Gamma (\vecq)
\eeqar
subtracts all proper and split $ijm$ triple cuts, while
\beqar
\label{eq:3cutsubopC}
\hatScut{3}\,\Iini_\Gamma (\vecq)\;=\; \sum_{ijm}\hatScut{3,ijm}\,\Iini_\Gamma (\vecq)
\eeqar
adds them back as separate triangle contributions 
that involve each a single proper triple cut.

In order to subtract and add back triple cuts with a flexible 
choice of integration contour we define the signed triple-cut projections
\beqar
\label{eq:gen3cutsubt}
\Scutsigned{3,ijm}{\pm}\, \Iini_\Gamma(\vecq)
\;=\;
-\ri\oint_{C_\pm} \hspace{-1mm}
\frac{\rd q_0}{2\pi}
\, 
\frac{g^{(ijm)}_\Gamma(q^{ijm}_\rcut)}{D_i(q)D_j(q)D_m(q)}\,,
\eeqar
which isolate individual $ijm$ triple cuts in the form of 
scalar three-point integrals involving the loop 
propagators $i$, $j$ and $m$, while 
$g^{(ijm)}_\Gamma(q^{ijm}_\rcut)$ embodies the loop numerator
together with the remaining denominators, 
which are all projected on the relevant triple-cut point.
For the subtraction of proper and split triple cuts we use
\beqar
\label{eq:dir3cutsubt}
\Scut{3,ijm}\, \Iini_\Gamma(\vecq)
\;\;=\;\;
\Scutsigned{3,ijm}{+}\, \Iini_\Gamma(\vecq)\,,
\eeqar
where the integration contour ($C_+$) 
is chosen as in the 
original LTD integrand.  Instead, 
in the cut projections~\refeq{eq:3cutsubopC} 
we use different contour prescriptions depending on the type of triple cut,
\beqar
\label{eq:split3cutsubt}
\hatScut{3,ijm}\, \Iini_\Gamma(\vecq)
\;\;\underset{\mathrm{proper}}{{=}}\;\;
\Scutsigned{3,ijm}{+}\, \Iini_\Gamma(\vecq)
\,,\qquad
\hatScut{3,ijm}\, \Iini_\Gamma(\vecq)
\;\;\underset{\mathrm{split}}{{=}}\;\;
\Scutsigned{3,ijm}{-}\, \Iini_\Gamma(\vecq)
\;=\;
\Scut{3,ijm}\, \calF\,\Iini_\Gamma(\vecq)\,.
\eeqar
In this way, proper triple cuts are added back with unchanged integration
contour, while split triple cuts are turned into proper triple cuts
by inverting the integration contour. As a result,
since the r.h.s.~of~\refeq{eq:3cutsubopA} is free from
split triple cuts, all remaining 
double- and proper triple-cut singularities 
can be removed through double-cut subtractions of type~\refeq{eq:fulltwocutsubB}.
This approach corresponds to a nested subtraction of triple and double cuts,
and is implemented as
\beqar
\label{eq:3cutA}
\Dcut \Iini_{\Gamma} (\vecq)\;=\; 
\Big(1-\Scut{2}\Big)\Big(1-\Scut{3}\Big)\, \Iini_\Gamma(\vecq)
\;+\;
\Big(1-\hatScut{2}\Big)\,\hatScut{3}\, \Iini_\Gamma(\vecq)\,,
\eeqar
where the triple-cut subtracted term undergoes
a standard double-cut subtraction, 
while the second term, which consists 
of proper triple cuts, 
is subject to a modified double-cut subtraction 
$\hatScut{2}$ as detailed below.
Note that the two triple-cut terms that are not 
subject to double-cut subtraction in~\refeq{eq:3cutA}
fulfill\footnote{This is 
due to the fact that contour flips,
$\Iini_\Gamma(\vecq)\to \calF \Iini_\Gamma(\vecq)$,
modify only the individual LTD residues and their
double-cut subtraction, while the 
whole LTD integrand and its triple cuts
remain invariant.} 
$\hatScut{3} \Iini_\Gamma(\vecq)
=\Scut{3} \calF \Iini_\Gamma(\vecq)
=\Scut{3} \Iini_\Gamma(\vecq)$. Thus 
our nested subtraction formula
can be simplified as
\beqar
\label{eq:3cutB}
\Dcut \Iini_{\Gamma} (\vecq)\;=\; 
\left[1\,-\,\Scut{2}\Big(1-\Scut{3}\Big)%
\;-\;
\hatScut{2}\,\,\hatScut{3}\right]\Iini_\Gamma(\vecq)\,.
\eeqar
As for the double-cut subtraction operators
$\Scut{2}$ and $\hatScut{2}$ on the r.h.s.~of~\refeq{eq:3cutB},
apart from two special cases, one can always set $\hatScut{2,ij}=\Scut{2,ij}$. 
The first special case concerns the triple-cut cancellation 
mechanism~\refeq{eq:direct3cutsubt}, 
which should not be jeopardised by the smearing functions 
in the cut-subtraction terms.
For this reason, if needed, the smearing functions that enter 
$\hatScut{2,ij}\hatScut{3,ijm}$ and $\hatScut{2,im}\hatScut{3,ijm}$
should be adapted in such a way that they 
match each other in the region where
$\eps_{i,\rcut}^{(ij)}(\Omega_i)=\eps_{i,\rcut}^{(im)}(\Omega_i)$,
which corresponds to the cut-projection trajectory that 
contains the triple cut. The second exception concerns the intersection of
soft and threshold singularities, as discussed in the following.

\paragraph{Soft-divergent quasi triple cuts.}
The intersection of
soft and threshold singularities, which manifests itself in
the massless limit of triple cuts,
i.e.~in singular configurations~\refeq{eq:3cutD}--\refeq{eq:3cutpoint} with
$p^2_{im}\to 0$, which correspond to the exchange of a massless 
virtual particle between two massless on-shell particles.
As illustrated in~\reffi{fig:3cutgeometry}, 
in the massless limit the $im$-cut surface degenerates into a line segment, 
$k_i = x p_{im}$ with $x\in[0,1]$, i.e.~we are dealing with a
``quasi triple cut'', where the $im$-cut singularity 
is replaced by a physical collinear singularity.
As for the quasi triple cut, its location at $\hat k_{j,\rcut}^{(\cutsymb{i}{jm})}=p_{mj} 
\Rightarrow
\hat k_{m,\rcut}^{(\cutsymb{i}{jm})}=0$ indicates that we are dealing with
a spurious soft singularity, while---due to the 
absence of the $im$ double cut---the cancellation
mechanism~\refeq{eq:direct3cutsubt} is not at work.
For this reason, if used in the 
$\hatScut{2,ij}\,\hatScut{3,ijm}$ 
term on the r.h.s.~of~\refeq{eq:3cutB},
our default double-cut subtraction
would generate a spurious singularity.
Note that such potential spurious singularities 
originate from the soft divergence 
and extend over the $k_i\parallel p_{im}$
collinear region as a result of the
cut projection.

The strategy we adopt to avoid such spurious soft singularities 
is the following: (i) each quasi triple cut with $p^2_{im}=0$ is included 
in the list of triple cuts that are
subtracted and added back in~\refeq{eq:3cutB};
(ii) once added back in the form of a (quasi) proper triple cut, 
its threshold singularity is 
cancelled through a 
which is designed such as to avoid the spurious singularity 
in the hard-collinear $k_i\parallel p_{im}$ region;
(iii) this special cut subtraction also respects 
the anti-symmetric form of spurious soft 
singularities~\refeq{eq:fakeVsoftsing},
thereby enabling their cancellation via soft symmetrisation 
as discussed in \refse{subse:IRvirtSing}.

In combination with the above mentioned 
collinear-regularised double-cut subtraction,
the nested cut subtraction \refeq{eq:3cutB}
guarantees the local cancellation of any double- and 
triple-cut singularity in generic $e^+e^-$ processes at NLO QCD.
This is an essential prerequisite for obtaining finite predictions for
arbitrary differential observables,
and the entire subtraction algorithm has been 
implemented in \OpenLoops in a fully automated way.

\FloatBarrier

%

\section{Virtual infrared divergences}
\label{se:IRvirt}

In this section, focussing on $e^+e^-$ processes at NLO QCD, 
we set the stage for the local cancellation of 
IR singularities associated with final-state external
legs. 
To this end, we present a systematic method---based on loop sectors and 
loop-momentum reparametrisations---that aligns virtual IR singularities to their
real counterparts.
Moreover, we introduce 
an unintegrated representation of the collinear
singularities associated with the renormalisation of external fields.

\begin{figure}[t]
\centering
\includegraphics[width=0.37\linewidth]{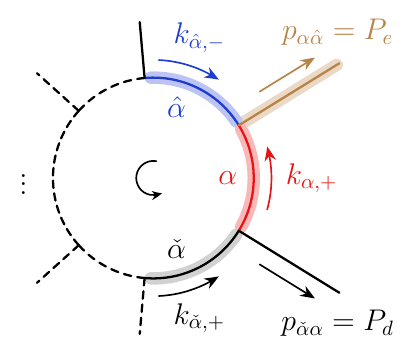} 
\caption{Parametrisation of a generic one-loop diagram.
Each $\alpha\in[0,n-1]$ corresponds to a loop propagator, while
$\hat\alpha=\mathrm{mod}(\alpha+1,n)$
and $\check\alpha=\mathrm{mod}(\alpha-1,n)$
correspond to its neighbouring propagators.
The indices $\check\alpha,\alpha, \hat\alpha$ are ordered according to the
default loop momentum routing for the diagram at hand, 
which is indicated by the circular arrow.
The internal momenta  $k_{\alpha,+}$ and $k_{\check\alpha,+}$ have default routing
while $k_{\hat\alpha,-}$ has opposite routing.
Internal momenta are related to the external ones and to the 
loop momentum through~\refeq{eq:extintmom} and~\refeq{eq:deflooppar}.
}
\label{fig:gencolltopology}
\end{figure}
%

\subsection{Aligning virtual IR divergences via loop sectors}
\label{subse:loopsect}

We consider the three-dimensional LTD integrals~\refeq{eq:LTDintegAA}--\refeq{eq:LTDintegB}
for a generic truncated loop diagram,
\begin{eqnarray}
\label{eq:gentruncint}
\calW_\Gamma(\Phi_\rB) \;=\;
\int \stdlmeasure\;\Delta \Iini_\Gamma(\Phi_\rB,\vecq)\,,
\end{eqnarray}
where, as detailed in~\refeq{eq:Isubtdef}, 
$\Delta \Iini_\Gamma(\Phi_\rB,\vecq)$ includes the UV and threshold subtraction terms 
introduced in \refses{se:uvcutsing}{se:cutsubtr}, 
while the field-renormalisation (FR) term $\Iini^{(\rFR)}_\rST(\Phi_\rB,\vecq)$ in~\refeq{eq:Isubtdef}
is not associated with individual loop diagrams and is discussed separately in \refse{subse:FRC}.

In order to achieve local IR cancellations, all virtual IR singularities
need to be aligned to their real
counterparts~\refeq{eq:realIRfactform}--\refeq{eq:univRcollsing}.
To this end we introduce a diagram-by-diagram
reparametrisation of loop integrands, which we denote as 
\beqar
\label{eq:diagrepar}
\Delta \Iini_\Gamma(\Phi_\rB,\vecq)\;\;\to\;\;
\Delta \Ifin_\Gamma(\Phi_\rB,\vecq)\,,
\eeqar
and which ensures that all virtual IR singularities are located in the regions
\beqar
\label{eq:standardIRregions}
\vecq\;=\; 0\,
\quad\;\mbox{and}\quad\;
\vecq
\parallel\,
\vecP_e\,=\,\vecp_{\alpha\hat\alpha}
\,.
\eeqar
Here $\vecP_e$ is the outgoing momentum of a generic 
on-shell QCD parton, 
which can be expressed in terms of internal loop momenta
(see~\reffi{fig:gencolltopology}) as
\beqar
\label{eq:extintmom}
\vecP_e\;=\;
\vecp_{\alpha\hat\alpha}\;=\;
\veck_\alpha-\veck_{\hat\alpha}\,=\, 
\vecp_\alpha-\vecp_{\hat\alpha}\,.
\eeqar
Once virtual IR singularities have been shifted 
into the regions~\refeq{eq:standardIRregions}, all logarithmic IR divergences
are locally cancelled, while
integrable singularities of the type
$\Delta \Ifin_\Gamma(\Phi_\rB,\vecq)\propto E^{-2}$ and
$\Delta \Ifin_\Gamma(\Phi_\rB,\vecq)\propto \theta^{-1}$,
where $E=|\vecq|$ and $\theta$ is the angle between $\vecq$ and 
$\vecp_{\alpha\hat\alpha}$,
can be suppressed through a
$\vecx \to \vecq(\vecx)$ parametrisation (see~\refse{subse:qpar})
such that
\beqar
\rd^3\vecq\, \Delta \Ifin_\Gamma(\Phi_\rB,\vecq)\,=\,
\rd^3\vecx\, J(\vecx)\, \Delta \Ifin_\Gamma(\Phi_\rB,\vecq(\vecx))
\quad\;\mbox{with}\quad\;
J(\vecx) \,\propto\,
E^2\,\theta\,.
\eeqar
This Jacobian suppression is crucial both for the suppression of
the remnants of $\Delta \Ifin_\Gamma(\Phi_\rB,\vecq)$ singularities after IR cancellations
and for the non-logarithmic soft and collinear singularities
that arise, for instance, from the exchange of soft virtual 
quarks. 
A similar suppression is also needed after the 
subtraction of triple cuts, which are located in 
the ``supercollinear'' regions where
$\vecq\parallel \vecp_{\alpha\hat\alpha}$ 
and $|\vecq| > |\vecp_{\alpha\hat\alpha}|$.

In order to confine virtual IR singularities to the
regions~\refeq{eq:standardIRregions}, let us first discuss 
their locations in the generic loop parametrisation
of~\reffi{fig:gencolltopology},
where for each loop propagator we define a
momentum $\veck_{\alpha,+}=\veck_{\alpha}$ with default routing
and its counterpart $\veck_{\alpha,-}=-\veck_{\alpha}$ with opposite routing. 
In $e^+e^-$ processes at NLO QCD, for each outgoing massless momentum
$p_{\alpha\hat\alpha}$ there is a collinear singularity in the 
(overlapping) regions $\calC_{\alpha,+}$ and  $\calC_{\alpha,-}$, which we define, respectively,
as the regions where the loop momenta   
$\veck_{\alpha,+}$ and $\veck_{\hat\alpha,-}$ 
are parallel to $\vecp_{\alpha\hat\alpha}$. 
Moreover, for each loop propagator
that is connected to two massless outgoing particles, i.e.~for each 
$\alpha$ such that $p^2_{\alpha\hat\alpha}=p^2_{\check\alpha\alpha}=0$,
there is a singularity in the soft region
$\calS_\alpha$, which we define as the region where
$\veck_{\alpha,\pm}=0$. 
As discussed in the following, these different regions of type $\calC_{\alpha,\pm}$ 
and $\calS_\alpha$ can be mapped onto the desired 
IR regions~\refeq{eq:standardIRregions} through 
targeted reparametrisations of the loop momenta.

By default, the various loop momenta are parametrised 
in terms of a certain loop momentum
$\veck_{0,+}=\vecqdef$ as 
\beqar
\label{eq:deflooppar}
\veck_{\alpha,\pm} \;=\;
{}\pm \veck_\alpha \;=\; 
{}\pm \left(\vecqdef  + \vecp_\alpha\right)
\quad\mbox{with}\quad
\vecp_0=0
\quad\mbox{and}\quad
0\le \alpha \le n-1\,.
\eeqar
In general, there are $2n$ possible parametrisations,
defined by $\veck_{\alpha,\pm}=\vecq$, which
are related to~\refeq{eq:deflooppar} through
the following shifts and flips of $\vecqdef$,
\begin{eqnarray}
\label{eq:sectorsG}
\vecqdef \;\to\;
\vecq^{(\shift)}_{\alpha,\pm} \;=\; \,\pm\vecq - \vecp_{\alpha}
\;\;\;\Leftrightarrow\;\;\,
\veck_{\alpha,\pm} \;\to\;\vecq\,.
\end{eqnarray}
Exploiting this shift and flip flexibility, 
all IR singularities can be confined to the 
regions~\refeq{eq:standardIRregions} by means of the 
reparametrisations listed in~Table~\ref{tab:remappings}.

\begin{table}[h]
    \centering
\begin{equation}
\setlength{\extrarowheight}{3mm}
\begin{array}{
>{\centering\arraybackslash}p{2cm}
|>{\centering\arraybackslash}p{2cm}
|>{\centering\arraybackslash}p{4cm}
|>{\centering\arraybackslash}p{6cm}
}
 \mbox{singularity} & \mbox{symbol} & \mbox{region} & \mbox{reparametrisation} 
\\[2mm] \hline
collinear & $\calC_{\alpha,+}$  &  $\veck_{\alpha,+}\parallel \vecp_{\alpha\hat\alpha}$ 
& $\vecq^{(\shift)}_{\alpha,+}\quad\Rightarrow\quad\veck_{\alpha,+}\to \vecq$ 
\\[0mm] 
  collinear & $\calC_{\hat\alpha,-}$  &$\veck_{\hat\alpha,-}\parallel \vecp_{\alpha\hat\alpha}$ 
& $\vecq^{(\shift)}_{\hat\alpha,-}\quad\Rightarrow\quad\veck_{\hat\alpha,-}\to \vecq$
\\[0mm] 
  soft  &$\mathcal{S}_{\alpha}$  &
$\veck_{\alpha,-}
\,=\,
\veck_{\alpha,+}
\,=\,0$
&
$\vecq^{(\shift)}_{\hat\alpha,\pm}\quad\Rightarrow\quad\veck_{\alpha,\pm}\to \vecq$
\end{array}
\vspace{2mm}\nonumber
\end{equation}
    \caption{Collinear and soft regions for the
generic one-loop topology of~\reffi{fig:gencolltopology} 
and required loop-momentum reparametrisations in order 
to align virtual and real IR singularities.
}
\label{tab:remappings}
\end{table}

Collinear singularities are shifted from each  
$\calC_{\alpha,\pm}$ region to
the $\vecq\parallel \vecp_{\alpha\hat\alpha}$ region 
by means of the reparametrisations 
$\veck_{\alpha,\pm}\to \vecq$. 
This implies that physical collinear singularities, which originate from the
$\calC_{\alpha,+}\cap\, \calC_{\hat\alpha,-}$ regions, where 
$|\veck_{\alpha,+}|+|\veck_{\hat\alpha,-}|=|\vecp_{\alpha\hat\alpha}|$,
are represented as a superposition of their forms in the
$\alpha,+$ and $\hat\alpha,-$ sectors.
Instead, in the complementary ``supercollinear'' regions
$\calC_{\alpha,+}\setminus \calC_{\hat\alpha,-}$ and
$\calC_{\hat\alpha,-}\setminus \calC_{\alpha,+}$, 
where one of the momentum fractions exceeds one,
only the corresponding parametrisation is used.
As for soft singularities, they are shifted from each
$\calS_\alpha$ region to the $\vecq=0$ region
through the reparametrisations $\veck_{\alpha,+}\to \vecq$
or $\veck_{\alpha,-}\to \vecq$. As discussed below and in~\refse{subse:IRvirtSing},
exploiting the fact that the two soft reparametrisations
are connected through $\vecq\leftrightarrow -\vecq$,
we will combine them in a way that
guarantees the cancellation of spurious soft singularities.

Individual loop diagrams can involve multiple IR singularities that 
require different $\veck_{\alpha,\pm}\to \vecq$ reparametrisations
in different singular regions.
To this end, the $\vecqdef$ space is split into 
sectors by means of loop projectors 
\beqar
\vecqdef \,\to\, \epsloop_{\alpha,\pm}(\vecqdef)\in[0,1]
\quad\;\mbox{with}\quad\;
\sum_{\alpha=0}^{n-1}   \sum_{\lambda=\pm} 
\epsloop_{\alpha,\lambda}(\vecqdef)\,=\,1\,.
\eeqar
We introduce a loop sector $(\alpha,\lambda)$ for each IR singularity
that requires a $\veck_{\alpha,\lambda}\to \vecq$ reparametrisation.
For every loop diagram, this yields two loop sectors,
$(\alpha,+)$ and $(\hat\alpha,-)$, for each 
massless momentum $p_{\alpha\hat\alpha}$ that enters the loop.

Separating the integral~\refeq{eq:gentruncint}
into sectors as
\begin{eqnarray}
\label{eq:sectorsE}
\calW_\Gamma(\Phi_\rB)&=&  
\sum_{\alpha,\lambda} \int \rD^3 
\vecqdef\;
\epsloop_{\alpha,\lambda}(\vecqdef)
\,
\Delta \Iini_\Gamma(\Phi_\rB,\vecqdef)
\,, 
\end{eqnarray}
and applying the corresponding transformations~\refeq{eq:sectorsG} yields
\begin{eqnarray}
\label{eq:sectorsF}
\calW_\Gamma(\Phi_\rB)\;=\;
\int \rD^3 \vecq\,
\Delta \Ifin_\Gamma\left(\Phi_\rB,\vecq\right)
\quad\mbox{with}\quad
\Delta \Ifin_\Gamma\left(\Phi_\rB,\vecq\right)
\,=\,
\sum_{\alpha,\lambda} 
\epsloop_{\alpha,\lambda}\left(\vecq^{(\shift)}_{\alpha,\lambda}\right)\,
\Delta \Iini_\Gamma\left(\Phi_\rB,\vecq^{(\shift)}_{\alpha,\lambda}\right)
\,,%
\end{eqnarray}
where all IR singularities of the shifted integrand 
$\Delta \Ifin_\Gamma\left(\Phi_\rB,\vecq\right)$
are located in the required regions~\refeq{eq:standardIRregions}.
The loop projectors are constructed as
\beqar
\label{eq:sectorsB}
\epsloop_{\alpha,\lambda}(\vecqdef) \;=\;
\big|\rholoop_{\alpha,\lambda}(\vecqdef)\big| \bigg(
{\sum_{\beta,\sigma} \big|\rholoop_{\beta,\sigma} (\vecqdef)\big|}\bigg)^{-1}\,,
\eeqar
where each loop weight $\rholoop_{\alpha,\lambda}(\vecqdef)$ 
mimics the form of the IR singularities 
that require the $\veck_{\alpha,\lambda}\to \vecq$ mapping.
To this end, for each pair of sectors ($\alpha,+$) and $(\hat\alpha,-)$,
associated with a collinear singularity in the direction of an
external momentum $\vecp_{\alpha\hat\alpha}$, we define 
\beqar
\label{eq:loopproA}
\rholoop_{\alpha,+}(\vecqdef)
&\propto&
\frac{|\veck_{\hat\alpha,-}|^2}
{|\veck_{\alpha,+}|^2\left(
|\vecp_{\alpha\hat\alpha}||\veck_{\alpha,+}|-
\vecp_{\alpha\hat\alpha}\cdot \veck_{\alpha,+}
\right)}
\,,
\\[2mm]
\label{eq:loopproB}
\rholoop_{\hat\alpha,-}(\vecqdef)
&=&
\rholoop_{\alpha,+}(\vecqdef)\big|_{
\veck_{\alpha,+}\leftrightarrow\, \veck_{\hat\alpha,-}
}\,\,.
\eeqar
In this way, in the $\calC_{\alpha,+}$ and $\calC_{\hat\alpha,-}$
regions,
$\rholoop_{\alpha,+}(\vecqdef)\propto (1-\cos\theta_{\alpha,+})^{-1}$
and $\rholoop_{\hat\alpha,-}(\vecqdef)\propto (1-\cos\theta_{\hat\alpha,-})^{-1}$,
where
$\theta_{\alpha,+}$\,($\theta_{\hat\alpha,-}$)  is the
angle between $\veck_{\alpha,+}$ ($\veck_{\hat\alpha,-}$)
and  $\vecp_{\alpha\hat\alpha}$. 
In the physical collinear region $\calC_{\alpha,+}\cap\,\calC_{\hat\alpha,-}$,
where $\veck_{\alpha,+}=z\,\vecp_{\alpha\hat\alpha}$ 
and $\veck_{\hat\alpha,-}=(1-z)\,\vecp_{\alpha\hat\alpha}$ with $z\in[0,1]$, 
the weights~\refeq{eq:loopproA}--\refeq{eq:loopproB} 
are simultaneously divergent. Thus
collinear singularities manifest themselves as 
a superposition of their forms in
the ($\alpha,+$) and $(\hat\alpha,-)$ sectors, which are related via
an interchange of the collinear loop momenta
$\veck_{\alpha,+}$ and $\veck_{\hat\alpha,-}$. 
At the integrand level, upon reparametrisation of the loop momentum,
the generic form of the $\vecq\parallel\vecp_{\alpha\hat\alpha}$ singularity 
in the two relevant sectors is
\def\collreg{\alpha}
\beqar
\Delta \Iini_\Gamma\left(\vecq^{(\shift)}_{\alpha,+}\right)
\;=\;\Delta \Iini_\Gamma\left(\vecq^{(\shift)}_{\hat\alpha,-}\right)\bigg|_{\vecq \to \vecp_{\alpha\hat\alpha}-\vecq}
\underset{\vecq \to z\vecp_{\alpha\hat\alpha}}{\xrightarrow{\hspace{15mm}}}
\;\;
\frac{\calP_\collreg(z)}{|\vecq_\perp|^2}
\,,\qquad
\eeqar
where $\vecq_\perp=\vecq-z\vecp_{\alpha\hat\alpha}$, 
and $\calP_{\alpha}(z)$ describes the
$z$-dependence of the collinear singularity 
at hand,
and combining the two sectors with the associated loop projectors yields
\beqar
\label{eq:collsymmeffect}
\Delta \Ifin_\Gamma\left(\vecq\right)
\;\underset{\vecq \parallel \vecp_{\alpha\hat\alpha}}{\xrightarrow{\hspace{6mm}}}
\frac{\collsymm{\calP_\collreg(z)}}{|\vecq_\perp|^2}
\quad\;\mbox{with}\quad\;
\collsymm{\calP_\collreg(z)}\;:=\;
\frac{(1-z)^3}{z^3+(1-z)^3}\left[\calP_\collreg(z)+\calP_\collreg(1-z)\right]\,,
\eeqar
for $z\in[0,1]$.
This feature of the collinear loop sectors, which effectively turns
${\calP_\collreg(z)}$ into $\collsymm{\calP_\collreg(z)}$,  will be referred to as collinear symmetrisation.
It mixes the $(\alpha,+)$ and $(\hat\alpha,-)$
sectors in such a way that each sector contains only 
soft-collinear singularities at $z\to 0$, 
while the soft-collinear singularities
at $z\to 1$ are shifted to the  $z\to 0$ region of the 
complementary collinear sector.
Note also that the weights~\refeq{eq:loopproA}--\refeq{eq:loopproB} 
are chosen in such a way that the individual collinear sectors also cover the ``supercollinear'' regions with $|\vecq|>|\vecp_{\alpha\hat\alpha}|$,
where they guarantee the Jacobian suppression of integrable singularities
as discussed above.

Soft singularities from 
each  $\veck_{\beta}\to 0$ region 
are captured by 
two $(\beta,\pm)$ sectors, whose weights scale as
$\rholoop_{\beta,\pm}(\vecqdef)\propto |\veck_{\beta, \pm}|^{-3}$.
The resulting loop projectors 
$\epsloop_{\beta,\pm}\left(\vecq^{(\shift)}_{\beta,\pm}\right)$
feature a non-physical angular dependence that can alter the 
form of soft singularities. This is avoided through a 
symmetrisation of the 
full integrand under $\vecq\to-\vecq$, 
which we refer to as soft symmetrisation, and which yields
\beqar
\label{eq:sostsymmB}
\softsymm{\Delta \Ifin_\Gamma\left(\vecq\right)}\;:=\;
\Delta \Ifin_\Gamma\left(\vecq\right)\,+\,\Delta \Ifin_\Gamma\left(-\vecq\right)
\;\;\underset{\vecq\to 0}{\xrightarrow{\hspace{5mm}}}\;\;
\sum_{\beta}
\bigg[\Delta \Iini_\Gamma\left(\vecq^{(\shift)}_{\beta,+}\right)
\;+\;
\Delta \Iini_\Gamma\left(\vecq^{(\shift)}_{\beta,-}\right)
\bigg]
\,.
\eeqar
Here the dependence on the loop projectors cancels 
as a result of $\sum_{\lambda=\pm}\epsloop_{\beta,\lambda}\left(\vecq^{(\shift)}_{\beta,\sigma}\right)
\to 1$ 
for $\vecq\to 0$, and the $\vecq\to -\vecq$ symmetrisation corresponds to 
a symmetrisation under $\veck_{\beta,+}\leftrightarrow \veck_{\beta,-}$ 
in all relevant $\veck_\beta\to 0$ regions.

The entire loop sectorisation and reparametrisation approach 
has been implemented and automated in \OpenLoops in an efficient way.
In this algorithm, for every $\vecq$ point 
the subtracted integrand $\Delta\Iini_\Gamma$,
which involves all LTD
residues together with their UV and threshold subtraction terms,
must be evaluated as many times as the number of loop sectors,
i.e.~up to $2n$ times for an $n$-point diagram.
In order to keep the computing time under
control, instead of constructing the explicit LTD representation in each 
sector, all sectors are evaluated based on 
a single LTD representation corresponding 
to the default parametrisation~\refeq{eq:deflooppar}.
To this end we exploit the fact that the shifts and flips~\refeq{eq:sectorsG} 
can be accounted for through appropriate 
permutations of the positive- and negative-energy
LTD poles.

\begin{figure}[t]
\centering
\raisebox{-0.5\height}{\includegraphics[width=0.27\linewidth]{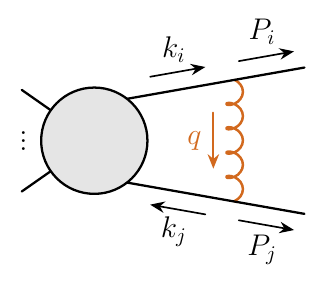}}%
\hspace{7em}%
\raisebox{-0.5\height}{\includegraphics[width=0.307\linewidth]{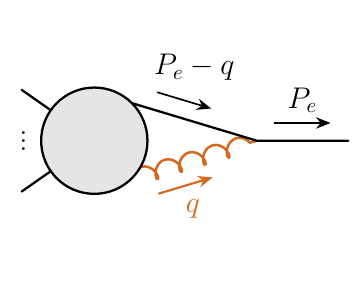}}
 \caption{Generic one-loop topologies 
involving soft (left) and collinear (right)
singularities. The former arise from the 
exchange of a soft virtual gluon between two on-shell 
external partons $i$ and $j$, while
the latter originate from a collinear virtual 
gluon that couples to an 
on-shell external parton $e$ and to 
off-shell internal lines.
The grey blobs represent the sum of all Feynman diagrams
that contribute to the factorised hard part of the 
amplitude.
}%
\label{fig:openRD}
\end{figure}
%

\subsection{Form of virtual IR singularities}
\label{subse:IRvirtSing}

Let us now consider the IR singularities of the complete virtual contribution 
$\Delta \Ifin_\rV(\Phi_\rB,\vecq)$ that results from the combination 
of all truncated loop diagrams with local UV and threshold subtraction terms.
Upon matching of the virtual and real momenta $\vecq$, 
the IR singularities of 
$\Delta \Ifin_\rV(\Phi_\rB,\vecq)$ and $I_\rR(\Phi_\rB,\vecq)$ in \refeq{eq:gennloxsB} should 
cancel. To this end, the IR limit of the virtual integrand should assume a
factorised form similar to~\refeq{eq:realIRfactform}, i.e.~ 
\beqar
\label{eq:virtIRfactform}
\Delta \Ifin_{\rV}(\Phi_\rB,\vecq) 
&\underset{\mathrm{IR}}{\xrightarrow{\hspace{5mm}}}&
K_\rV(\vecq)\odot \calW_\rB(\Phi_\rB)\,,
\eeqar
and, upon soft symmetrisation, $\softsymm{K_\rV(\vecq) + K_\rR(\vecq)}$
should be free from IR singularities.

Soft singularities arise from topologies as in the left panel of 
\reffi{fig:openRD}.
Applying the eikonal approximation, summing over all diagrams with gluon exchange between 
the legs $i,j$, 
and taking the interference with the Born amplitude, yields 
\begin{eqnarray}
\label{eq:DdimVeikapp}
\calW^{(\rsoft)}_{\rV}(\Phi_\rB) \;=\;
-4 \ri g^2\, 
\sum_{i,j=1 \atop i\neq j}^n\,
\mathbf{T}_i\cdot \mathbf{T}_j
\odot\calW_\rB(\Phi_\rB)
\int
\sfdlmeasure\;
\frac{P_i\cdot P_j}{q^2\,
k_i^2\,
k_j^2
}
\,,
\end{eqnarray}
with $k_i=q+P_i$ and $k_j=q-P_j$.
In the LTD representation, including loop projectors 
as well as the soft symmetrisation~\refeq{eq:sostsymmB},
the  positive-energy residue of the $1/k_i^2$ propagator,
located at  $k_i^0= |\veck_i|\to |\vecP_i|$,
yields a $(D-1)$-dimensional integral 
with an integrand corresponding to 
\beqar
\label{eq:fakeVsoftsing}
\softsymm{K^{(\mbox{\scriptsize sp-soft})}_\rV(\vecq)} \;=\;
g^2
\sum_{i,j=1 \atop i\neq j}^n
\mathbf{T}_i\cdot \mathbf{T}_j\;
\Softsymm{\frac{|\vecP_i|^2\,P_i\cdot P_j}{
\big((\vecP_i\cdot\vecq)^2-|\vecP_i|^2|\vecq|^2\big)
\big(|\vecP_j|(\vecP_i\cdot\vecq)-|\vecP_i|(\vecP_j\cdot\vecq)\big)
}}%
\,=\,0\,,
\eeqar
i.e.~this LTD residue gives rise to a spurious soft (``sp-soft'') singularity
that features an anti-symmetric dependence on $\vecq$ 
and cancels upon soft symmetrisation. The residue of the $1/k_j^2$ propagator does not give rise to any soft singularity, 
while the residue of the positive-energy pole of the $1/q^2$ propagator
located at $q^0=|\vecq|$ yields 
\beqar
\label{eq:univVsoftsing}
\softsymm{K^{(\rsoft)}_\rV(\vecq)} \;=\;
\frac{g^2}{2|\vecq|}
\sum_{i,j=1 \atop i\neq j}^n
\mathbf{T}_i\cdot \mathbf{T}_j\;
\Softsymm{
\frac{P_i\cdot P_j}{(P_i\cdot q) (P_j \cdot q)}
}%
\,
\,=\,
{}-\softsymm{K_{\rR}(\vecq)}
\,.
\eeqar
This guarantees the local cancellation of virtual against real soft singularities~\refeq{eq:univRsoftsing},
provided that the latter are also symmetrised in $\vecq$ in the soft region.

Collinear singularities arise from the collinear limit
of the soft contributions~\refeq{eq:univVsoftsing} plus complementary 
singularities stemming from topologies as in the right panel of 
\reffi{fig:openRD}.
Bringing the latter into the factorised form~\refeq{eq:virtIRfactform}
by means of Ward identities, and including loop sectors as well as 
soft symmetrisation,  in the $\vecq \to z\mathbf{P}_e$ limit
we arrive at 
\beqar
\label{eq:univVcollsing}
\softsymm{K_\rV (\vecq)}  &\underset{\vecq\to z\vecP_e}{\xrightarrow{\hspace{12mm}}} &
{}-\frac{g^2}{2}\,\frac{\collsoftsymm{{\hat P}^{(\rtrunc)}_{e}(z)}}{|\vecq|\,(P_e \cdot q)}
\;=\;{}
-g^2\,\frac{\collsoftsymm{{\hat P}^{(\rtrunc)}_{e}(z)}}{|\vecP_e|\,|\vecq_\perp|^2}
\,,
\eeqar
where $q^0=|\vecq|$ and
$\vecq_\perp= \vecq - z\vecP_e$,
while $\collsoftsymm{\dots}$ denotes a collinear symmetrisation followed by a soft symmetrisation,
and in the Feynman gauge
\beqar
\label{eq:univVcollsingB}
{\hat P}^{(\rtrunc)}_{e}(z)\,=\,
\mathbf{C}_e 
\left[\frac{2}{z}-K_e\right]
\quad\;\mbox{with}\quad\;
(\mathbf{C}_e,K_e) \,=\, 
\begin{cases}
(C_\rF,2) & $if$\; e\; $is a quark$ \\
(C_\rA,1) & $if$\; e\; $is a gluon$ \\
\end{cases}
\, .
\eeqar
The $2\mathbf{C}_e/z$ terms of such ``truncated'' splitting functions
agree with the soft divergence of 
the real splitting functions $\hat P_{ea}(z,q_\perp)$, 
thereby enabling the local cancellation of virtual soft-collinear singularities
against their 
real counterparts~\refeq{eq:univRcollsing} upon collinear and soft symmetrisation.
For the cancellation of hard-collinear singularities, as discussed in \refse{subse:FRC},
the terms $K_e$ in~\refeq{eq:univVcollsingB} still need to be supplemented by additional
collinear singularities from the field-renormalisation constants
associated with the external legs.

\subsection{IR divergences from field renormalisation}
\label{subse:FRC}

As observed in~\refse{subse:IRvirtSing}, in order to enable the 
cancellation of collinear singularities, 
the contributions from truncated loop diagrams
need to be combined with the additional virtual corrections stemming from the
renormalisation of the 
external on-shell (anti)quarks and gluons. The latter
contribute to the renormalisation counterterm in~\refeq{eq:genvirtsubt} through
\beqar
\calW_{\rCT}^{(\rren)}(\Phi_\rB)\big|_{\rFR}\;=\;
\left(n_{\rq}\,\delta Z_{\rq}\,+\,n_{\rg}\,\delta Z_{\rg}\right)\calW_\rB(\Phi_\rB)\,,
\eeqar
where $n_{\rq}$ and $n_{\rg}$ are the numbers of external (anti)quarks and gluons.
For massless QCD in $D=4-2\epsilon$ dimensions, 
the quark and gluon field-renormalisation constants (FRCs)
vanish as a 
result of the cancellation between $1/\epsilon$ poles of UV and IR kind,
\beqar
\label{eq:FRCOS}
\delta Z_\rq \;=\; {}-\frac{\alphas}{4\pi}\,C_\rF
\left(\frac{1}{\epsilon_\rUV}-\frac{1}{\epsilon_\rIR}\right)\;=\;0\,,
\quad
\delta Z_\rg \;=\; \frac{\alphas}{4\pi}
\left(\frac{5}{3}\,C_\rA-\frac{4}{3}\,{T_\rR}\, n_\rf\right)
\left(\frac{1}{\epsilon_\rUV}-\frac{1}{\epsilon_\rIR}\right)\;=\;0\,.
\eeqar
Nevertheless, the individual UV and IR poles in~\refeq{eq:FRCOS}
are subject to independent cancellation mechanisms 
against their counterparts in the virtual and real corrections. 
On the one hand, the $1/\epsilon_{\rUV}$ poles are cancelled by the 
corresponding poles in the analytically integrated 
UV subtraction terms $\Iini^{(\rUV)}_{\rST}(\Phi_\rB,\vecq)$ in~\refeq{eq:genvirtsubt}.
On the other hand, the $1/\epsilon_{\rIR}$ poles from the FRCs cancel
against corresponding real collinear singularities of  $I_{\rR}(\Phi_\rB,\vecq)$ 
in~\refeq{eq:gennloxsB}. This cancellation is mediated by the local subtraction term
$\Iini^{(\rFR)}_{\rST}(\Phi_\rB,\vecq)$ in~\refeq{eq:Isubtdef}, which cancels the
relevant singularities
of $I_{\rR}(\Phi_\rB,\vecq)$, while its integrated counterpart in~\refeq{eq:genvirtsubt}
cancels the $1/\epsilon_{\rIR}$ poles of $\calW_{\rCT}^{(\rren)}(\Phi_\rB)$.
The local FR subtraction term is constructed\footnote{This definition 
is imposed before the loop reparametrisation~\refeq{eq:diagrepar}.
The reparametrisation of the FR subtraction term 
is discussed below after~\refeq{eq:FRintCT}.
}%
\beqar
\label{eq:FRSTform}
\Iini_{\rST}^{(\rFR)}(\Phi_\rB,\vecq)\;=\;
\sum_e K^{(\rFR)}_e(\vecq)\odot\calW_\rB(\Phi_\rB)\,,
\eeqar
where the sum runs over all external on-shell (anti)quarks and gluons,
and $K^{(\rFR)}_e(\vecq)$ embodies the ``unintegrated''
collinear singularities of the relevant FRC in~\refeq{eq:FRCOS}. In order to match the form of
the real collinear singularities~\refeq{eq:univRcollsing}, 
we set
\beqar
\label{eq:KRF}
K^{(\rFR)}_e(\vecq)
\;=\;{}-g^2\,\frac{\Delta\hat P_{e}(z,q_\perp)}{|\vecP_e|\,|\vecq_\perp|^2}
\,\theta(|\vecP_e|-|\vecq|)
\,,
\eeqar
where $q_\perp$ and $z=(q\cdot n)/(P_e\cdot n)$ correspond to the 
Sudakov parametrisation~\refeq{eq:Sudakovparam},
the theta function restricts the support of $K^{(\rFR)}_e(\vecq)$
to the physical collinear region, and the
term $\Delta\hat P_{e}(z,q_\perp)$
fills the gap between the ``truncated'' splitting function
$\hat P^{(\rtrunc)}_{e}(z)$ in~\refeq{eq:univVcollsingB} 
and the sum of the real splitting functions
$\sum_a \hat P_{ea}(z,q_\perp)$ for the emitter $e$.
The explicit expressions for quark and gluon emitters read
\beqar
\label{eq:DeltaP}
\Delta\hat P_{\rq}(z,q_\perp)&=&
\hat P_{\rq\rg}(z)-\hat P^{(\rtrunc)}_{\rq}(z) 
\;=\;
C_\rF 
z\left(1 - \epsilon\right)
\nonumber\\[2mm]
\Delta\hat P_{\rg}^{\mu \nu}(z,q_\perp)&=&
\hat P_{\rg\rg}^{\mu \nu}(z,q_\perp)+
n_\rf \hat P_{\rg\rq}^{\mu \nu}(z,q_\perp)
+g^{\mu \nu}
\hat P^{(\rtrunc)}_{\rg}(z)  
\nonumber\\
&=&
\left(C_\rA- n_\rf T_\rR \right)\,g^{\mu \nu} +\left[ 4 n_\rf T_\rR - 2 C_\rA  \left(1 - \epsilon\right)\right]  z \left(1 - z\right) \frac{q_\perp^\mu q_\perp^\nu}{q_\perp^2}
\, ,
\eeqar
where the Lorentz indices $\mu\nu$ act as
helicity correlators to the relevant external gluons of the
Born amplitude in~\refeq{eq:FRSTform}.
The $\mathcal{O}(\epsilon)$ parts of the splitting functions in~\refeq{eq:DeltaP} have to be removed at the level of the complete, and locally finite three-dimensional integrand, while in the
analytically integrated counterpart of~\refeq{eq:FRSTform},
\beqar
\label{eq:FRintCT}
\calW_{\rCT}(\Phi_\rB)\big|_{\rFR}
\;=\;
{}-\int \stdlmeasure\; \Iini^{(\rFR)}_\rST(\Phi_\rB, \vecq)
\,,
\eeqar
their interplay with $1/\eps_{\rIR}$ poles 
gives rise to rational contributions.

Similarly as for the other ingredients of the subtracted virtual integrand~\refeq{eq:Isubtdef},
also the FR subtraction term~\refeq{eq:FRSTform} is split into loop sectors and 
reparametrised as described in~\refse{subse:loopsect}. The corresponding loop projectors 
are constructed by treating $K_e^{(\rFR)}(\vecq)$ as
the integrand of a self-energy diagram with loop momenta
$\vecq$ and $\vecP_e-\vecq$. Consequently, as for
the truncated loop diagrams in~\refeq{eq:collsymmeffect}, the collinear singularity of the 
FR subtraction terms assumes the
symmetrised form $\Delta\hat P_{e}(z,q_\perp)\to
\collsymm{\Delta\hat P_{e}(z,q_\perp)}$.

As a cross-check of the FR subtraction~\refeq{eq:FRSTform}--\refeq{eq:FRintCT}
we have implemented an alternative approach, where field-renormalisation 
constants are entirely replaced by unintegrated external-leg self-energy
insertions. In this case, besides IR singularities,
the self-energy diagrams also involve UV singularities 
that need to be compensated by tadpole subtraction terms 
and added back in analytic form.
We have checked that the two approaches yield
consistent results, and the approach of~\refeq{eq:FRSTform}--\refeq{eq:FRintCT}
turned out to be more efficient.

\FloatBarrier

\section{Real radiation and local IR cancellations}
\label{se:Real}

In this section we introduce mappings that 
connect virtual and real corrections in a way that 
enables local IR cancellations
for arbitrary $e^+e^-$ processes at NLO QCD. This requires a splitting of the 
virtual and real phase spaces into global sectors,
which are constructed in such a way that the real corrections undergo the same
collinear and soft symmetrisations as the virtual ones in~\refse{se:IRvirt}.

\subsection{Matching virtual and real IR singularities through dipole mappings}
\label{se:loccanc}

As anticipated in~\refeq{eq:gennloxsB}, virtual and real corrections 
are combined in a single integral as 
\beqar
\label{eq:RVcombA}
\delta \snlo &=& 
\int \rd\Phi_\rB\, 
\calW_{\rCT}(\Phi_\rB)
\,+\,
\int\stdVmeasure\; \Big[
\Isubtfin_\rV(\Phi_\rV)
\,+\,
I_\rR(\Phi_\rR)%
\Big]_{\Phi_\rR=\Phi^\alpha_\rR(\Phi_\rV)}
\,,
\eeqar
where we have introduced the notation $\Phi_\rV = (\Phi_\rB, \vecq)$ 
and $\stdVmeasure\,=\,\rd\Phi_\rB\,\stdlmeasure$
for the virtual phase space. As detailed in~\refeq{eq:RJacgen}, the
real integrand $I_\rR(\Phi_\rR)$
involves the relevant squared matrix elements as well as the Jacobian
${J_\alpha}(\Phi_\rV)$ of the mapping that connects the virtual and real 
phase spaces,\beqar
\label{eq:VRmaps}
\Phi^\alpha_\rR\,:\quad \Phi_\rV\;=\;(\Phi_\rB,\vecq)\;\longrightarrow\;
\Phi^\alpha_\rR(\Phi_\rV)\,,
\qquad
J_\alpha(\Phi_\rV)\;=\;\frac{\rd\Phi^\alpha_\rR}{\stdVmeasure}\,.
\eeqar
Here the label $\alpha$ distinguishes different mappings,
which are applied in different sectors as discussed in~\refse{se:globsect}.
The role of the mappings is to match
the IR singularities of $\Isubtfin_\rV(\Phi_\rB,\vecq)$ and $I_\rR(\Phi_\rR)$.
To this end, when $\vecq$ is soft 
the $\Phi_\rV\to \Phi_\rR$ mappings 
should generate a $\Phi_\rR$ event that corresponds
to the hard $\Phi_\rB$ event with an additional soft 
parton of momentum $\vecq$. 
When $\vecq$ is instead collinear 
to the momentum $\vecP_e$ of an outgoing QCD parton,
the mappings should generate a $\Phi_\rR$ event corresponding
to the hard $\Phi_\rB$ event where  
parton $e$ undergoes an $e\to ab$ splitting with final-state momenta\footnote{Note that,
as a 
result of the collinear symmetrisation discussed
in~Sections~\ref{subse:loopsect} and~\ref{se:globsect},
both in the virtual and real integrands
the momentum $\vecq$ is assigned to the two collinear partons
in a symmetric way.}
as in~\refeq{eq:Sudakovparam}.
Moreover, in the soft and collinear regions of the $\Phi_\rR$ space,
the inverse of the mapping~\refeq{eq:VRmaps}, which projects real events onto Born events, 
should behave as an IR-safe jet algorithm.

In order to fulfill these requirements we employ 
Catani--Seymour dipole mappings~\cite{Catani:1997vz}. More precisely, in 
each region where the virtual momentum $\vecq$ 
becomes collinear to the momentum of 
an external Born ``emitter'' $e$, we connect $(\Phi_\rB,\vecq)\to \Phi_\rR$ 
by means of an inverse dipole mapping corresponding to 
a collinear $e\to ab$ splitting with a certain spectator $s$,
and we set the momentum of the unresolved real parton $a$
equal to $q^\mu=(|\vecq|,\vecq)^{\rT}$.
The explicit mappings that turn
$(q,\tilde P_e,\tilde P_s)\subset \Phi_\rV$ into
$(P_a,P_b,P_s)\subset \Phi_\rR$, together with
their inverses,
which correspond to the usual dipole mappings, read
\begin{equation}
\label{eq:dipmapeqs}
\begin{array}{rcl@{\qquad\qquad\qquad}rcl}
P_a & = & q\,, 
&
q & = & P_a\,, 
\\[1mm]
P_b & = & \tilde{P}_{e}+y_{ab,s}\,\tilde{P}_s-q\,, 
& 
\tilde P_{e} &=& P_a+P_b-\xi_{ab,s}\,P_s\,,
\\[1mm]
P_s & = & (1-y_{ab,s})\tilde{P}_s\,,
&
\tilde P_{s} &=& (1+\xi_{ab,s})P_s\,,
\end{array}
\end{equation}
where
\beqar
y_{ab,s} &=&
\frac{\tilde{P}_{e} q}{\tilde{P}_s(\tilde{P}_{e}- q)}
\;=\;
\frac{P_a P_b}{P_s P_a+P_s P_b+P_a P_b}\,,
\quad\qquad
\xi_{ab,s} \;=\;
\frac{y_{ab,s}}{1-y_{ab,s}}
\,.
\eeqar
The corresponding Jacobian is\footnote{Note that, as compared to the Jacobian
of Catani--Seymour mappings, see~$(5.19)$ of~\cite{Catani:1997vz},
the Jacobian~\refeq{eq:CSJacobian} contains an additional
$(2|{\bf P}_a|)^{-1}=(2|\vecq|)^{-1}$ factor due to the difference between 
$\stdlmeasure$ and the standard real-radiation phase-space measure.
}%
\beqar
\label{eq:CSJacobian}
{J_\alpha}(\Phi_\rV)&=&\frac{\rd\Phi_\rR}{\rd\Phi_\rB\,\stdlmeasure}\;=\;
\theta(1- z_a)
\theta(1-y_{ab,s})\,
{\frac{1}{2 |{\bf P}_a|}}\,
\frac{1-y_{ab,s}}{ z_b}
\,,
\eeqar
with
\beqar
\label{eq:dipmapsD}
z_a &=& 1- z_b \;=\; \frac{q \tilde P_s}{\tilde P_{e}\tilde P_s}
\;=\;
\frac{P_aP_s}{P_aP_s+P_bP_s}
\,.
\eeqar
As usual, Born momenta carry a tilde, and the various 
$\Phi_\rB$ momenta that are not involved in the dipole mapping
are identical to the corresponding hard $\Phi_\rR$ momenta.

\subsection{Global sectors with collinear symmetrisation}
\label{se:globsect}

In order to match virtual and real IR singularities in
the whole phase space, we need different
$\Phi_\rV\to \Phi^\alpha_\rR$ dipole mappings 
in different phase space regions. To this end,
the $\Phi_\rV$ and $\Phi_\rR$ phase spaces 
are split into corresponding ``global'' sectors by means of 
virtual (V) and real (R) projectors of the form 
\beqar
\label{eq:globproj}
\eps^{(X)}_{\alpha}(\Phi_{X}) \;=\; 
\big|\rho^{(X)}_{\alpha}(\Phi_{X})\big| \bigg(
{\sum_{\beta} \big|\rho^{(X)}_{\beta} (\Phi_{X})\big|}\bigg)^{-1}
\quad\mbox{with}\quad\;
\sum_{\alpha}\eps^{(X)}_{\alpha}(\Phi_{X}) \;=\; 1
\quad\mbox{for}\quad
X\;=\;\rV, \rR
\,.
\eeqar
In the various $\alpha$ sectors we generate virtual events
$\Phi^\alpha_\rV=(\Phi_\rB,\vecq_\alpha)$
using the same underlying Born event in combination
with sector-dependent loop parametrisations
$\vecx\to \vecq_\alpha$ (see~\refse{subse:qpar}), and we connect them to
real events via sector-dependent dipole mappings
$\Phi^\alpha_\rV\to \Phi^\alpha_\rR$.
In this way, \refeq{eq:RVcombA}
becomes
\beqar
\label{eq:RVcombB}
\delta \snlo \;=\;
\int \rd\Phi_\rB\, 
\calW_{\rCT}(\Phi_\rB)
\,+\,
\sum_\alpha \int \stdVmeasure^\alpha
\; \Big[
\epsilon_\alpha^{(\rV)}(\Phi_\rV^\alpha)\,
\Isubtfin_\rV(\Phi_\rV^\alpha)
\,+\,
\epsilon_\alpha^{(\rR)}(\Phi_\rR^{\alpha})\,
I_\rR(\Phi^{\alpha}_\rR)%
\Big]_{\Phi^{\alpha}_\rR\;=\;\Phi^{\alpha}_\rR(\Phi_\rV^\alpha)}.
\eeqar
The cancellation of collinear singularities requires different mappings for
the collinear regions associated with the various emitters,
i.e.~the external QCD partons. Thus, for each emitter $e$ we introduce 
dedicated global sectors in which we apply dipole mappings
corresponding to $e\to ab$ splittings  with spectators $s$.
Such sectors and mappings are identified
through the label\footnote{Here and in the following,
the dependence of the dipole indices on the sector $\alpha$
is implicitly understood, 
i.e.~$(e,a,b,s)\equiv (e_\alpha,a_\alpha,b_\alpha,s_\alpha)$. Note also 
that $\{e,s\}$ and $\{a,b,s\}$ identify,
respectively,
two Born momenta and three real-emission momenta.}
$\alpha\equiv(e,a,b,s)$,
and for each emitter $e$ we can introduce sectors with multiple 
spectators $s$,
or restrict ourselves to a single $s$. 
For 
all sectors
associated with a certain emitter $e$,
we apply the same $\vecx\to \vecq_\alpha$
parametrisation. Moreover, each sector $\alpha$ is always supplemented
by a ``swapped'' sector $\alpha_\rc$, where the roles of the collinear
partons $a$ and $b$ are interchanged, i.e.
\beqar
\label{eq:collswap}
\alpha\,\equiv\, (e,a,b,s)\quad \Longleftrightarrow\quad
\alpha_\rc\,\equiv\, (e,b,a,s)\,.
\eeqar
This duplication of the global sectors will be referred to as
collinear symmetrisation. As discussed below,
its effect is to turn real collinear singularities into the same symmetrised 
form~\refeq{eq:collsymmeffect} as virtual ones.
The global sector weights %
in~\refeq{eq:globproj}
are constructed as
\beqar
\label{eq:grhoform}
\rho^{(X)}_{\alpha}(\Phi_{X})\;=\;
\Theta^{(X)}_{\alpha}(\Phi_{X})\,
\Omega^{(X)}_{\alpha}(\Phi_{X})
\quad\;
\mbox{for}\quad\; X\,=\,\rV,\rR\,,
\eeqar
where $\Theta^{(X)}_{\alpha}(\Phi_{X})$ controls the coverage of the $\Phi_{X}$ space,
while $\Omega^{(X)}_{\alpha}(\Phi_{X})$ mimics the IR singularity that should be 
captured by the $\alpha$ sector. 

For real global sectors, the latter is chosen as
\beqar
\label{eq:rhoRglobal}
\Omega_\alpha^{(\rR)}(\Phi_\rR)
\;=\;
\frac{(P_{b}P_{s})\,Q^3_\alpha}{
2|\vecP_{a}|
(P_{a} P_{b})
[P_{a}(P_{b}+P_{s})]
}%
\,,
\eeqar
where $Q_\alpha$ is a freely adjustable hard scale, while
the functional form of $\Omega_\alpha^{(\rR)}(\Phi_\rR)$
is similar to a dipole subtraction term~\cite{Catani:1997vz} for
an $e\to ab$ splitting with $s$ as spectator.\footnote{The main difference w.r.t.~a dipole subtraction term
is that the physical splitting function is replaced by the flavour-blind factor $(P_bP_s)/|\vecP_a|$.}
For the phase space coverage we set 
\beqar
\label{eq:Rglobsectboundary}
\Theta_\alpha^{(\rR)}(\Phi_\rR)
\;=\;
\omega(y_{ab,s})
\theta(z_a(1-z_a))
\theta(y_{ab,s}(1-y_{ab,s}))
\,,
\eeqar
where the theta functions define the physical boundaries of the
whole $\Phi_\rR$ space,
and $\omega(y)\in [0,1]$ is a smearing function that controls the
extension of the global sectors far away from the IR regions.
In the collinear limit $\vecq\parallel \vecP_e$, 
the real-sector weights
yield 
\beqar
\label{eq:rhoRglocoll}
\rho_\alpha^{(\rR)}(\Phi_\rR)\;=\;
\rho_{\alpha_\rc}^{(\rR)}
\big(\Phi_\rR\big|_{P_a\leftrightarrow P_b}\big)
\;&\underset{\vecq_\perp\to 0}{\xrightarrow{\hspace{8mm}}}&
\;
\omega(y_{ab,s})\,
\frac{z^2_b\, Q^3_\alpha}{z_a\,|\vecq_\perp|^2|\vecP_e|}\,,
\eeqar
where $\vecq_\perp$ and $z_a,z_b$ are as in~\refeq{eq:Sudakovparam}.
Note that the singularity~\refeq{eq:rhoRglocoll} is independent
of the spectator momentum $P_s$. As a consequence,
in the collinear limit the real-sector projectors assume the simple form
\beqar
\epsilon_\alpha^{(\rR)}(\Phi_\rR^{\alpha})\,\big|_{\vecq\parallel \vecP_e}
\;=\;
\epsilon_{\alpha_\rc}^{(\rR)}(\Phi_\rR^{\alpha_\rc})\,
\big|_{\vecq\parallel \vecP_e}
\;=\;
\frac{1}{N_\rs}\frac{\rho_\alpha^{(\rR)}(\Phi_\rR^{\alpha})}{
\rho_\alpha^{(\rR)}(\Phi_\rR^{\alpha})
+
\rho_{\alpha_\rc}^{(\rR)}(\Phi_\rR^{\alpha})
}
\;\underset{\vecq\to z \vecP_e}{\xrightarrow{\hspace{8mm}}}\;
\frac{1}{N_\rs}\frac{(1-z)^3}{z^3+(1-z)^3}\,,
\eeqar
where $N_\rs$ is the number of dipole sectors with
different spectators that are used in the collinear region at hand.
Combining the contributions of a single real sector
$\alpha$ and its swapped counterpart $\alpha_\rc$,
on the r.h.s.~of~\refeq{eq:RVcombB}, we obtain the collinear limit
\beqar
\label{eq:Rglobcollsymm}
\sum_{\beta=\alpha,\alpha_\rc}
\epsilon_\beta^{(\rR)}(\Phi_\rR^{\beta})\,
I_\rR(\Phi^{\beta}_\rR)
&\underset{\vecq\to z \vecP_e}{\xrightarrow{\hspace{10mm}}}&
\frac{1}{N_\rs}\big\langle I_\rR(\Phi^{\alpha}_\rR)\big\rangle_\rc
\;=\;
\frac{1}{N_\rs}\frac{(1-z)^3}{z^3+(1-z)^3}\big[
I_\rR(\Phi^{\alpha}_\rR)\,+\,
(P_a\leftrightarrow P_b)
\big]\,,
\nonumber\\
\eeqar
i.e.~the interplay of the $\alpha$ and $\alpha_\rc$ sectors turns real-collinear 
singularities into the same symmetrised form~\refeq{eq:collsymmeffect}
as virtual ones, thereby enabling their local cancellation.
Note that the $1/N_\rs$ factors disappear when summing over all 
global sectors with the same emitter.

In order to guarantee the correct cancellation of IR singularities, the 
virtual weights need to feature the same divergences as the real ones. 
To this end,  we define\footnote{Using the dipole mappings~\refeq{eq:dipmapeqs}--\refeq{eq:dipmapsD},
one can express the virtual weights~\refeq{eq:globVweights} 
in terms of the $\Phi_\rV$ kinematics as
\beq
\Omega^{(\rV)}_{\alpha}(\Phi_{\rV})
\;=\;
\frac{Q^3_\alpha}
{2|\vecq|(\tilde{P}_e\tilde{P}_s)}
\frac{z_b(1-y_{ab,s})}
{y_{ab,s}(z_a+z_b y_{ab,s})
}%
\,.
\eeq
}%
\beqar
\label{eq:globVweights}
\Omega^{(\rV)}_{\alpha}(\Phi_{\rV})
\;=\;\Omega^{(\rR)}_{\alpha}(\Phi^\alpha_{\rR}(\Phi_\rV))\,,
\qquad
\Theta_\alpha^{(\rV)}(\Phi_\rV)
\;=\;
\omega(y_{ab,s})
\theta(z_a)
\theta(y_{ab,s})
\,,
\eeqar
where, in contrast to~\refeq{eq:Rglobsectboundary}, $\Theta_\alpha^{(\rV)}$ 
extends the support of the virtual sector
to the UV regions of the  $\Phi_\rV$ space, 
which do not have a counterpart in the $\Phi_\rR$ space.

Regarding the collinear symmetrisation~\refeq{eq:collswap}
of the virtual global sectors,
combining the
$\alpha\to \alpha_\rc$ transformation of the real-sector weights~\refeq{eq:rhoRglocoll} with the
relation between real and virtual weights~\refeq{eq:globVweights},
one can show that
\beqar
\label{eq:VrhoGsymm}
\rho_{\alpha_\rc}^{(\rV)}(\Phi_\rV)
\;=\;
\rho_{\alpha}^{(\rV)}
(\Phi_\rV )\quad\Longrightarrow\quad
\epsilon_{\alpha_\rc}^{(\rV)}(\Phi_\rV)
\;=\;
\epsilon_\alpha^{(\rV)}(\Phi_\rV)\,,
\eeqar
i.e.~the virtual sectors $\alpha$ and $\alpha_\rc$ are identical. 
Moreover, as discussed above, all virtual global
sectors associated with the same emitter employ the same
$\Phi_\rB$ and $\vecq$ parametrisation,\footnote{Note that 
all virtual sectors that are
associated with the same emitter $e$, and thus share
the same $\Phi^\alpha_\rV$,
can in principle be regarded as a single sector with weight
$\rho^{(\rV)}_e(\Phi_\rV)=\sum_\alpha \delta_{e_\alpha e}\,\rho^{(\rV)}_\alpha(\Phi_\rV)
$.}
i.e.~the same
$\Phi_\rV=\Phi_\rV^{\alpha}=\Phi_\rV^{\alpha_\rc}$, 
and they all feature the same collinear singularity in the
$\vecP_e$ direction.
As a consequence, 
in the $\vecq\parallel \vecP_e$ limit 
\beqar
\epsilon_\alpha^{(\rV)}(\Phi_\rV)
\;\;\underset{\vecq\parallel \vecP_e}{\xrightarrow{\hspace{5mm}}}\;\;
\frac{1}{N_\rs}\frac{\rho_\alpha^{(\rV)}(\Phi_\rV)}{
\rho_\alpha^{(\rV)}(\Phi_\rV)
+
\rho_{\alpha_\rc}^{(\rV)}(\Phi_\rV)
}
\;\underset{\vecq\to z \vecP_e}{\xrightarrow{\hspace{8mm}}}\;
\frac{1}{2N_\rs}\,.
\eeqar
Thus, combining the $\alpha$ and $\alpha_\rc$ virtual global sectors 
on the r.h.s.~of~\refeq{eq:RVcombB} yields
\beqar
\label{eq:Vglobcollsymm}
\sum_{\beta=\alpha,\alpha_\rc}
\epsilon_\beta^{(\rV)}(\Phi_\rV)\,
\Isubtfin_\rV(\Phi_\rV)
&\underset{\vecq\to z \vecP_e}{\xrightarrow{\hspace{10mm}}}&
\frac{1}{N_\rs}\Isubtfin_\rV(\Phi_\rV)\,,
\eeqar
i.e.~global virtual sectors do not alter the form of collinear singularities,
in line with the fact that the collinear symmetrisation of 
the virtual integrand~\refeq{eq:collsymmeffect} is already implemented 
at the level of loop sectors.

\subsection{Soft symmetrisation}
\label{se:globsoftsymm}

As observed in~\refse{se:IRvirt}, in order to ensure the cancellation of
spurious soft singularities, the subtracted virtual 
integrand needs to be symmetrised as $\langle \Isubtfin_\rV(\vecq)\rangle_\rs =
 \Isubtfin_\rV(\vecq)+\Isubtfin_\rV(-\vecq)$.
In the case of the sectorised integrand~\refeq{eq:RVcombB}, 
this cancellation mechanism works only if
\beqar
\big\langle \eps^{(\rV)}_\alpha (\Phi_{\rV}^\alpha)\,
\Isubtfin_{\rV}(\Phi_{\rV}^\alpha)\big\rangle_\rs
\;=\;
\eps^{(\rV)}_\alpha (\Phi_{\rV}^\alpha)\,
\big\langle \Isubtfin_{\rV}(\Phi_{\rV}^\alpha)\big\rangle_\rs\,,
\eeqar
i.e.~if the symmetrisation of 
$\Isubtfin_{\rV}(\Phi_{\rV}^\alpha)\equiv\Isubtfin_{\rV}(\vecq)$ is not spoiled by the virtual
projectors. To this end, the latter need to be invariant under~$\vecq\to
-\vecq$, and to meet this requirement, we implement a systematic
symmetrisation of all virtual and real global sectors.
This procedure is based on the duplication of all global sectors.
For the bookkeeping of these new sectors,
we introduce an additional index $\sigma$, with $\sigma=+$ for the original 
sectors introduced in \refse{se:globsect},
and $\sigma=-$ for ``soft-reflected'' sectors.
To keep track of pairs of sectors that are related through a soft reflection,
we use the notation 
\beqar
\label{eq:softswap}
\alpha\,\equiv\, (e,a,b,s,\sigma)\quad \Longleftrightarrow\quad
\alpha_\rs\,\equiv\, (e,a,b,s,-\sigma)\,.
\eeqar
Such pairs of sectors are based on the same dipole mapping, while the
associated loop momenta are related through a reflection,
$\vecq_{\alpha_\rs}=-\vecq_\alpha$, i.e.
\beqar
\label{eq:alphasparam}
\Phi_{\rV}^{\alpha_\rs}\;=\;\Phi_{\rV}^{\alpha}\big|_{\vecq_\alpha\to\,- \vecq_\alpha}\,.
\eeqar
In order to achieve the desired symmetrisation, the 
weights of the original and reflected virtual sectors are related via
\beqar
\label{eq:rhoVrefl}
\rho_{\alpha_\rs}^{(\rV)}(\Phi_{\rV})
\;=\;
\rho_{\alpha}^{(\rV)}\big(\Phi_{\rV}\big|_{\vecq\to\, -\vecq}\big)\,,
\eeqar
which implies 
\beqar
\rho_{\alpha_\rs}^{(\rV)}(\Phi_{\rV}^{\beta_\rs})
\;=\;
\rho_{\alpha}^{(\rV)}(\Phi_{\rV}^{\beta})
\;\;
\forall\; \alpha,\beta
\qquad
\Rightarrow
\qquad
\eps_{\alpha_\rs}^{(\rV)}(\Phi_{\rV}^{\alpha_\rs})
\;=\;
\eps_{\alpha}^{(\rV)}(\Phi_{\rV}^{\alpha})
\;\;\forall\;\;\alpha
\,.
\eeqar
As a consequence, the combined contribution of each pair of symmetrised sectors,
$\alpha$ and $\alpha_\rs$, to the virtual integrand in~\refeq{eq:RVcombB} yields
\beqar
\label{eq:Vintsoftsymm}
\sum_{\beta=\alpha,\alpha_\rs} 
\eps_\beta^{(\rV)}(\Phi_{\rV}^\beta)
\Isubtfin_\rV(\Phi_{\rV}^\beta)\;=\;
\eps_\alpha^{(\rV)}(\Phi_{\rV}^{\alpha})
\left[
\Isubtfin_\rV(\Phi_{\rV}^\alpha)
\,+\,
\big(\vecq_\alpha\to {}-\vecq_\alpha\big)
\right]
\;=\;
\eps_\alpha^{(\rV)}(\Phi_{\rV}^{\alpha})
\,\big\langle \Isubtfin_\rV(\Phi_{\rV}^\alpha)\big\rangle_\rs
\,,
\eeqar
where the factorisation of the virtual projector enables the
exact symmetrisation of $\Isubtfin_\rV$ and thus the
cancellation of spurious soft singularities.

In order to preserve the local cancellation of IR singularities, real global sectors are symmetrised 
analogously to the virtual ones. To this end, in the $\alpha$ and $\alpha_\rs$ sectors
we use the same $\Phi_\rV\to \Phi_\rR$ mappings, i.e.
\beqar
\label{eq:Ralphasmap}
\Phi_{\rR}^{\alpha_\rs}(\Phi_\rV)\;:=\;
\Phi_{\rR}^{\alpha}(\Phi_\rV)\,.
\eeqar
Moreover, the weights of real and virtual reflected sectors
are related through the same general relation~\refeq{eq:globVweights} 
as for non-reflected sectors. In combination with~\refeq{eq:rhoVrefl} and~\refeq{eq:Ralphasmap}, 
this implies\footnote{The explicit formula for a generic real event $\Phi_\rR$, in terms of the inverse mapping 
$\Phi_{\rV,\alpha} = \mathrm{Inv}\left(\Phi_{\rR}^\alpha\right)$, reads
\beqar
\label{eq:RrhoGsymmB}
\Omega_{\alpha_\rs}^{(\rR)}(\Phi_{\rR})
\;=\;
\Omega_{\alpha}^{(\rV)}\big(\Phi_{\rV,\alpha}(\Phi_\rR)
\big|_{\vecq\to\,-\vecq}\,\big)\,,
\eeqar
}%
\beqar
\label{eq:RrhoGsymmA}
\Omega_{\alpha_\rs}^{(\rR)}(\Phi_{\rR}^{\alpha_\rs}(\Phi_\rV))
\;=\;
\Omega_{\alpha_\rs}^{(\rV)}(\Phi_\rV)
\;=\;
\Omega_{\alpha}^{(\rV)}\big(\Phi_\rV\big|_{\vecq\to\,-\vecq}\,\big)\,.
\eeqar
As a result of these definitions, in the soft limit, real and virtual weights, as well as the 
associated projectors, are connected to each other via
\beqar
\label{eq:softrealweights}
\rho^{(\rR)}_\beta(\Phi_\rR^\alpha(\Phi_\rV))
\;\underset{\vecq \to 0}{\xrightarrow{\hspace{6mm}}}\;
\rho^{(\rV)}_\beta(\Phi_\rV)\;\;\forall\;\alpha,\beta\qquad\Longrightarrow\qquad
\eps^{(\rR)}_\beta(\Phi_\rR^\beta(\Phi_\rV))
\;\underset{\vecq \to 0}{\xrightarrow{\hspace{6mm}}}\;
\eps^{(\rV)}_\beta(\Phi_\rV)\quad\forall\;\beta\,.
\eeqar
Consequently, real corrections undergo 
a symmetrisation similar to that of virtual corrections 
in~\refeq{eq:Vintsoftsymm}, and for the combined real plus virtual contribution 
to~\refeq{eq:RVcombB} we have
\beqar
&&\sum_{\beta=\alpha,\alpha_\rs}
\; \Big[
\epsilon_\beta^{(\rV)}(\Phi_\rV^\beta)\,
\Isubtfin_\rV(\Phi_\rV^\beta)
\,+\,
\epsilon_\beta^{(\rR)}(\Phi_\rR^{\beta})\,
I_\rR(\Phi^{\beta}_\rR)%
\Big]
\nonumber\\
&&\hspace{13mm}\underset{\vecq \to 0}{\xrightarrow{\hspace{6mm}}}\;\;
\epsilon_\alpha^{(\rV)}(\Phi_\rV^\alpha)\,
\bigg\{\Big[
\Isubtfin_\rV(\Phi_\rV^\alpha)
\,+\,
I_\rR(\Phi^{\alpha}_\rR)%
\Big]
\;+\;(\vecq_\alpha\to\,-\vecq_\alpha)
\bigg\}\,.
\eeqar
This factorisation property enables local soft cancellations in the
presence of global sectors.
As for the local cancellation of
collinear singularities, we only note that the
soft symmetrisation has no effect other than
generating a mirror image of the original
real and virtual singularities, without spoiling their cancellation.

\FloatBarrier

\section{NLO Monte Carlo generator}
\label{se:genimp}

In this section we introduce a fully differential Monte Carlo 
algorithm for the combined 
numerical integration of the virtual and real NLO
corrections 
\beqar
\label{eq:reweithE}
\delta\sigma_{\nloq}
 &=&
\sum_{\alpha}\int\stdVmeasure^\alpha
\left[
\eps_{\rV}^{(\alpha)}(\Phi_\rV^{\alpha})\,
\Delta \hat I_\rV
(\Phi_\rV^{\alpha})
\;+\;
\eps_{\rR}^{(\alpha)}(\Phi_\rR)\,
I_\rR
(\Phi_\rR^{\alpha})
\,
\right]\,,
\eeqar
i.e.~of all contributions in~\refeq{eq:RVcombB} that 
require numerical integration\footnote{The 
label $\nloq$ on the l.h.s.~of~\refeq{eq:reweithE}
indicates that we
omit the CT contributions to~\refeq{eq:RVcombB}, which 
live in $\Phi_\rB$-space.}
over $\Phi_\rV=(\Phi_\rB,\vecq)$.
As detailed in~\refse{se:Real}, 
each global sector $\alpha$ involves 
virtual and real events, $\Phi_\rV^\alpha=(\Phi_\rB,\vecq_\alpha)$ and
$\Phi_\rR^\alpha=\Phi_\rR^\alpha(\Phi_\rV^\alpha)$,
that are generated from the same underlying Born event
$\Phi_\rB$ through $\alpha$-dependent mappings.
As discussed in~\refses{se:globsect}{se:globsoftsymm},
the interplay of the various sectors 
results in a collinear and soft symmetrisation 
of the integrand and guarantees the
local cancellation of all 
spurious and physical IR singularities.

\subsection{Reweighting of LO event samples}
\label{subse:RW}

Our NLO Monte Carlo approach is based on the reweighting of LO event samples, which are
generated with standard tools, in combination with an efficient 
sampling in $\vecq$-space for each individual Born event.
In this way, the integration over $\Phi_\rB$-space
benefits from the highly optimised importance sampling of
existing LO generators, while the integration over $\vecq$ is
carried out with a generic, process-independent parametrisation that
is tailored to the scaling behaviour 
of the subtracted integrand in the IR and UV regions.
This approach is based on a systematic Born factorisation of type
\beqar
\label{eq:reweithA}
\int\stdVmeasure\; I_{\rm NLO}(\Phi_\rV)
\;=\;\int \rd\Phi_\rB\, {\calW_\rB(\Phi_\rB)}
\int\rD^3\vecq\, \frac{I_{\rm NLO}(\Phi_\rB,\vecq)}{\calW_\rB(\Phi_\rB)}
\,,
\eeqar
where the NLO integrand\footnote{Here $I_{\rm NLO}(\Phi_\rV)$ should be regarded as a
representative contribution to the integrand in~\refeq{eq:reweithE},
i.e.~it can be identified with the virtual and/or real contribution 
from a certain sector $\alpha$, 
and the linear operations described in~\refeq{eq:reweithA}--\refeq{eq:reweithC}
can be directly extended to the entire integral~\refeq{eq:reweithE},
as shown in~\refeq{eq:reweithG}.} %
$I_{\rm NLO}$ is replaced by a Born contribution
$\calW_\rB$, which lives in $\Phi_\rB$-space and
is reweighted by a $\vecq$-dependent 
correction $I_{\rm NLO}/\calW_\rB$. 
In this way, the strong variations of the squared matrix elements 
in $\Phi_\rB$-space are
entirely captured by $\calW_\rB(\Phi_\rB)$, 
while the integration over $\vecq$
acts only on the relative NLO correction.
As a result, the integration over $\Phi_\rB$ can be carried 
out with the same importance sampling as for the LO cross section, 
and the additional $\vecq$-integration
needs to cope only with the strongly reduced variance 
of the relative NLO correction.

The integral~\refeq{eq:reweithA} is evaluated in two steps.
First, an unweighted sample of Born events
$\{\Phi^{(i)}_\rB\}$ with $i\in [1,n_\rB]$, distributed according to
$\calW_\rB(\Phi_\rB)/\slo$, is generated with a standard LO generator such as
\Sherpa~\cite{Gleisberg:2008ta,Sherpa:2019gpd}. 
Second, the relative NLO correction is implemented via reweighting of the
unweighted Born sample using
\beqar
\label{eq:reweithB}
\label{eq:RWbornsample}
\langle R_{\rm NLO}\rangle_\rB\;=\;
\int \rd\Phi_\rB\,\calW_\rB(\Phi_\rB)\,R_{\rm NLO}(\Phi_\rB)
\;\mceq\;
\frac{\slo}{n_\rB}\sum_{i=1}^{n_\rB} R_{\rm NLO}\big(\Phi^{(i)}_\rB\big)\,,
\eeqar
where $R_{\rm NLO}(\Phi_\rB)$ plays the role of the integrated 
relative NLO correction
on the r.h.s.~of~\refeq{eq:reweithA}. 
Regarding the integration over $\vecq$, this is implemented in a way that 
corresponds to a combined MC integration in $(\Phi_\rB,\vecq)$-space.
More precisely, for each $\Phi^{(i)}_\rB$ event we generate
a moderate number $n_q\ge 1$ of unresolved momenta
$\vecq^{(ij)}_{\alpha}=\vecq_{\alpha}(\vecx^{(ij)})$, where
$j\in[1,n_q]$ and  $\vecx^{(ij)}\in[0,1]^3$
are uniformly distributed random numbers,
while $\vecx\to\vecq_{\alpha}(\vecx)$ 
is a generic parametrisation of~$\vecq$.\footnote{For fixed
 $i$ and $j$, in~\refeq{eq:reweithH} 
the random numbers $\vecq^{(ij)}_{\alpha}$
are applied in a correlated way across all global sectors $\alpha$,
and the explicit 
form of $\vecq_{\alpha}(\vecx)$ is discussed in~\refse{subse:qpar}.}
Applying this $\vecq$-sampling approach to the 
integrand 
on the r.h.s.~of~\refeq{eq:reweithA},
$r_{\rm NLO}(\vecq)=I_{\rm NLO}(\Phi_\rB,\vecq)/\calW_\rB(\Phi_\rB)$,
yields
\beqar
\label{eq:reweithC}
\int\rD^3\vecq\,r_{\rm NLO}(\vecq)\;=\;
\int\rd^3\,\vecx\, J^\alpha_\rV(\vecx)\, r_{\rm NLO}(\vecq_\alpha(\vecx))
\;\mceq\;\frac{1}{n_q}\sum_{j=1}^{n_q}
J^\alpha_\rV(\vecx^{(ij)}) \, r_{\rm NLO}(\vecq_\alpha^{(ij)})
\,,
\eeqar
with the Jacobian 
\beqar
\label{eq:Vjac}
J_\rV^\alpha(\vecx)\;=\;\frac{\rD^3\vecq_\alpha}{\rd^3\vecx}\, .
\eeqar

Applying the linear operations~\refeq{eq:reweithA}--\refeq{eq:reweithC} 
to the virtual and real contributions from all $\alpha$-sectors 
in~\refeq{eq:reweithE} yields the following~\refeq{ItotweightsA}
MC representation of the NLO correction,
\beqar
\label{eq:reweithG}
\delta\sigma_{\nloq}
&\mceq&
\sum_{i=1}^{n_\rB}\sum_{j=1}^{n_q}\sum_\alpha\;
\left[
\Delta\hat\uI^{(\bar\alpha)}_\rV
(\Phi_\rV^{\bar\alpha})
\;+\;
\uI^{(\bar\alpha)}_\rR
(\Phi_\rR^{\bar\alpha})
\,
\right]\,,
\eeqar
where the multi-index $\bar\alpha \equiv(i,j,\alpha)$ embodies all
labels that identify a unique pair of 
virtual and real MC events, 
$\Phi_\rV^{\bar \alpha} \equiv(\Phi_\rB^{(i)},\vecq_\alpha^{(ij)})$
and $\Phi_\rR^{\bar \alpha} \equiv \Phi_\rR^{\alpha}
\left(\Phi_\rV^{\bar \alpha}\right)$.
The above formula corresponds to an unweighted LO sample, 
where every pair of
virtual and real events receives the reweighting factors
\beqar\label{eq:reweithD}
\Delta\hat \uI_\rV^{(\bar\alpha)}(\Phi^{\bar\alpha}_\rV)\;=\;
\eta_{\bar\alpha}\,\,
\frac{\eps^{(\alpha)}_\rV(\Phi_\rV^{\bar\alpha})
\,\Delta \hat I_\rV(\Phi_\rV^{\bar\alpha})}
{\calW_\rB(\Phi_\rB)}
\quad\;\mbox{and}\quad\;
\uI_\rR^{(\bar\alpha)}(\Phi^{\bar\alpha}_\rR)\;=\;
\eta_{\bar\alpha}\,\,
\frac{\eps^{(\alpha)}_\rR(\Phi_\rR^{\alpha})
\,I_\rR(\Phi_\rR^{\bar\alpha})}
{\calW_\rB(\Phi_\rB)}
\,,
\eeqar
with the MC weights
\beqar
\label{eq:etaMCweights}
\eta_{\bar\alpha}
\;=\;
\frac{\sigma_\rB}{n_\rB}\frac{J^\alpha_\rV(\vecx^{(ij)})}{n_q}\,.
\eeqar
For the calculation of differential observables $O$, 
the reweighting formula~\refeq{eq:reweithG} is
generalised to 
\beqar
\label{eq:reweithH}
\langle O\rangle_{\nloq}
&\mceq&
\sum_{i=1}^{n_\rB}\sum_{j=1}^{n_q}\sum_\alpha\;
\left[
\Delta\hat\uI^{(\bar\alpha)}_\rV(\Phi_\rV^{\bar\alpha})\,
O_{\rB}(\Phi_\rB^i)
\;+\;
\Delta\uI^{(\bar\alpha)}_\rR(\Phi_\rR^{\bar\alpha})\,
O_{\rR}(\Phi_\rR^{\bar\alpha})
\right]\,,
\eeqar
where virtual and real events
contribute through the values of the observable at hand
in the Born and real phase spaces, respectively.
Note that $O_\rB(\Phi^{i}_\rB)$ is independent on 
the loop momentum $\vecq_\alpha^{(ij)}$, while
$O_\rR(\Phi^{\bar\alpha}_\rR)$ 
is sector-sensitive.
We also observe that all virtual and real events that originate from the
same Born event $\Phi^{(i)}_\rB$ are correlated. 
Thus, whenever they contribute to the same bin of a distribution, they
should be treated as a single event group when estimating statistical
uncertainties, in analogy with real-emission events and their corresponding
counterevents in conventional subtraction approaches. 
For later convenience, we define the combined virtual and real
weigths
\beqar
\label{ItotweightsA}
\uIV(\Phi_\rB,\vecx)
\;=\;
\sum_\alpha\;
\uIV^{(\bar\alpha)}
(\Phi_\rV^{\bar\alpha})\,,
\qquad
\uIR(\Phi_\rB,\vecx)
\;=\;
\sum_\alpha\;
\uI^{(\bar\alpha)}_\rR(\Phi_\rR^{\bar\alpha})\,,
\eeqar
and their sum
\beqar
\label{ItotweightsB}
\label{eq:IRscanweights} %
\uInLO(\Phi_\rB,\vecx)
\;=\;
\uIV(\Phi_\rB,\vecx)\,+\,
\uIR(\Phi_\rB,\vecx)\,.
\eeqar

For distributions in any IR-safe observable, the fully local nature
of our cancellation approach guarantees that IR singularities are
carried by virtual and real events that undergo pairwise cancellations
inside the same bins of any differential distribution. This 
fully differential nature of the cancellations is 
guaranteed also by our subtraction of spurious and threshold singularities.

In practice, the reweighting~\refeq{eq:reweithG}--\refeq{eq:reweithH}
is implemented at the level of a
\Rivet analysis~\cite{Bierlich:2019rhm}. In this way, any unweighted LO sample
can be reweighted on-the-fly to NLO, without storing the LO event configurations, and
standard \Rivet analyses can be employed for the histogramming of arbitrary observables.
Further details are given in~\refse{se:numerics}.

\subsection{Parametrisation of the loop momentum}
\label{subse:qpar}

As discussed in~\refse{subse:loopsect}, the parametrisation of $\vecq$
should be chosen such that the Jacobian suppresses the integrable remnants of the
singularities that survive after local cancellations. 
In practice, we employ spherical parametrisations with
\beqar 
\label{eq:qparsph} 
\rd^3 \vecq \;=\;
|\vecq|^2\,\rd |\vecq|\,\rd\cos\theta\,\rd\phi\,, 
\eeqar
where $|\vecq|$, $\theta$, and $\phi$ are generated from
$\vecx=(x_q,x_\theta,x_\phi)\in[0,1]^3$. 
For the modulus of the loop momentum we use
the ``tan-parametrisation''~\cite{Becker:2012aqa}
\beqar
\label{eq:qparmod}
|\vecq| \;=\; 
\mutan\tan{\alpha}\,,\qquad
\alpha\;=\;\frac{\pi}{2}x_q\,,
\eeqar 
where $\mutan$ is a freely adjustable parameter
to which we typically assign
a hard scale of the Born process, e.g.~$\mutan=\sqrt{s}$.
The advantage of the tan-parametrisation
lies in the fact that the soft and UV limits of 
its Jacobians ensure a constant scaling
of IR- and UV-subtracted integrands.
In the $|\vecq|\to 0$ region,
after IR cancellations, 
the integrand in~\refeq{eq:RVcombA}
behaves as $(\Delta \hat I_{\rV}+I_{\rR})\propto |\vecq|^{-2}$,
and the tan-parametrisation yields 
$\rd^3\vecq\, (\Delta \hat I_{\rV}+I_{\rR})\propto \rd x_q$,
which corresponds to a flat integrand in $x_q$. 
As for the $|\vecq|\to\infty$ scaling of UV-subtracted integrands, 
and for any finite integrand with degree of UV divergence
$X=-1$, see~\refeq{eq:UVexpscaling},
the tan-parametrisation yields again 
$\rd^3\vecq \, I_\Gamma(\vecq)\propto \rd|\vecq|\,|\vecq|^{-2}
\propto \rd x_q$. 

For the angular variables we use
\beqar 
\label{eq:qparang}
\theta \;=\; \pi x_\theta \,,\qquad \phi \;=\; 2 \pi x_{\phi}\,, 
\eeqar 
and in each global sector $\alpha$ associated with an emitter with momentum
$\vecP_e$, the polar angle $\theta$ describes the angular separation between
the loop momentum and $\vecP_e$ in the CM frame of the Born process.
In this way, the collinear region $\vecq_{\alpha}\parallel\vecP_e$ of sector
$\alpha$ is located at $\theta\to 0$, and the collinear scaling of 
$\rd^3\vecq \propto\sin\theta$  flattens the integrable $1/\theta$ sigularities
that are left after local IR cancellations.
The same holds in the $\theta\to\pi$ region, 
which involves related singularities and cancellations
due to the $\vecq\to-\vecq$ symmetrisation
that is encoded in the global sectors.
In the remaining collinear regions that 
are not aligned with the polar axis,
i.e.~the regions $\vecq_{\alpha}\parallel\vecP_{e'}$ with
$e'\neq e$,  integrable collinear singularities are suppressed by the
global sector projectors $\epsilon^{(\rV,\rR)}_{\alpha}$.

The above parametrisation is fully generic and process independent. Possible
improvements, which we leave for future work, include adaptive remappings of
the $\vecx$ variables based on the VEGAS algorithm~\cite{Lepage:1977sw} or
on machine-learning
techniques~\cite{Bothmann:2020ywa,Gao:2020vdv,Heimel:2022wyj}, quasi-random
sampling of $\vecx$ as used e.g. in~\cite{Borowka:2018goh}, as well as
methods like the numerical quadrature algorithm of~\cite{Dolz:2026vdi}.

\subsection{Monte Carlo uncertainties and efficiency}
\label{subse:MCerr}

In the following we discuss the MC integration uncertainty of the NLO correction~\refeq{eq:reweithG}, 
which can be expressed as the expectation value of the NLO weights\footnote{For the analysis of 
statistical uncertainties we consider the weights~\refeq{ItotweightsB}, 
where the sums over all $\alpha$ sectors combines events that are statistically
correlated.}
in~\refeq{ItotweightsB}, i.e.
\beqar
\delta\sigma_{\nloq}\;=\;\baruInLO
\;=\;
\big\langle\uInLO \big\rangle_{\Phi_\rB,\vecx}\,.
\eeqar
Let us first consider the limit of very large $n_q$, 
where the $\vecx$-sampling tends to an exact integration over $\vecx$, such that
\beqar
\label{eq:MCstatA}
\baruInLO
\;\;\underset{n_q\to \infty}{\xrightarrow{\hspace{8mm}}}\;\,
\frac{1}{n_\rB}\sum_i\mcint\rd^3\vecx\; \uInLO(\Phi^{(i)}_\rB,\vecx)\,.
\eeqar
In this case, MC uncertainties arise only from sampling in $\Phi_\rB$-space, 
and the corresponding relative error is
\beqar
\label{eq:MCstatD}
\delta^2\;=\;
\left(\frac{\Delta \uInLO}{\baruInLO}\right)^2
\;\;\underset{n_q\to \infty}{\xrightarrow{\hspace{8mm}}}\;\,
\frac{1+\dRSEB^2}{n_\rB}\,.
\eeqar
Here $\dRSEB$ is the conventional
relative standard error (RSE) 
associated with the $\Phi_\rB$-integration. It is 
related to the variance of the
$\vecx$-marginalised integrand in $\Phi_\rB$-space via
\beqar
\label{eq:MCstatC}
\dRSEB^2\;=\;
\frac{\mathrm{Var}_{\Phi_\rB}\left(\big\langle\uInLO({\Phi_\rB}) \big\rangle_{\vecx}\right)}{\baruInLO^2}\,
\quad\;\mbox{with}\quad\;
\big\langle\uInLO(\Phi_\rB) \big\rangle_{\vecx}\;=\;
\int\rd^3\vecx\; \uInLO(\Phi_\rB,\vecx)\,.
\eeqar
Note that in the limit of vanishing variance, i.e.~$\dRSEB\to 0$,
the relative uncertainty~\refeq{eq:MCstatD}  tends to 
$\delta = 1/\sqrt{n_\rB}$, and not to zero.
This is due to the fact that our integration is based on 
an unweighted Born sample with limited statistics.

Let us now consider the case where the exact $\vecx$-integration is replaced by 
$\vecx$-sampling with a number $n_q\ge 1$ of $\vecx$ points 
for each $\Phi_\rB$. This yields an additional
statistical uncertainty that depends on $n_q$ and on
the variance of the $\Phi_\rB$-marginalised integrand in $\vecx$-space via
\beqar
\label{eq:MCstatB}
\dRSEx^2\;=\;
\frac{\mathrm{Var}_\vecx\left(\big\langle\uInLO(\vecx) \big\rangle_{\Phi_\rB}\right)}{\baruInLO^2}
\quad\;\mbox{with}\quad\;
\big\langle\uInLO(\vecx) \big\rangle_{\Phi_\rB}\;=\;
\frac{1}{n_\rB}\sum_i \uInLO(\Phi^{(i)}_\rB,\vecx)\,.
\eeqar
The combined relative uncertainty as a function of $n_\rB$ and $n_q$ is
\beqar
\label{eq:MCstatE}
\delta_{\rm stat}^2\;=\;
\left(\frac{\Delta \uInLO}{\baruInLO}\right)^2\;=\;
\frac{1}{n_\rB}\left(1\,+\,\dRSEB^2\,+\,\frac{\dRSEx^2}{n_q}\right)
\;\simeq\;
\frac{1}{n_\rB}\left(1\,+\,\frac{\dRSEx^2}{n_q}\right)
\,,
\eeqar
where in the second step we have neglected the variance in $\Phi_\rB$-space
since the shape of the relative NLO corrections upon integration
over $q$ is typically very smooth, and thus $\dRSEB\ll 1$.
The quantity that drives the efficiency of our MC integration is therefore the 
relative standard error $\dRSEx$.

In practice, as shown in~\refse{se:numerics_bvi}, the local cancellation of UV, threshold
and IR singularities results in relative standard errors 
$\dRSEx$ of the order of one. Thus, the MC uncertainty of the
NLO correction is of the same order of the statistical uncertainty 
of the LO sample itself.
The impact of $\dRSEx$ on~\refeq{eq:MCstatE} can be reduced in a systematic way 
by increasing the number $n_q$ of $\vecq$ points per Born event.
This is particularly efficient in the \OpenLoops framework, where
the tensor coefficients of the loop numerators~\refeq{eq:OLoneloopcoeff}
depend only on $\Phi_\rB$ and need to be computed only once per Born event, while
for each $\vecq$ point the LTD residues~\refeq{eq:LTDintegB} and the related
subtraction terms are obtained through fast evaluations of the numerator polynomials.
As a result, the CPU time $t_q$ per $\vecq$ point is typically 
much smaller than the
CPU time $t_\rB$ per Born point.
Minimising
$\delta^2\times T$,
where $T=n_\rB\,(t_\rB+n_q\,t_q)$ is the total CPU time,
yields the optimal number of $\vecq$ points per Born event,
\beqar
\label{eq:RWNqopt}
n_q^{\mathrm{opt}}\;=\;
\dRSEx\,
\sqrt{{t_\rB}/{t_q}}\,.
\eeqar
In practice, the $\vecq$-space contribution to the
MC uncertainty can be reduced by up to a factor $\sqrt{N_q}$,
and we typically use a number $N_q$ of $\vecq$ points of the order of ten.

Besides $\dRSEx$, also  the differential distribution of the relative correction weights
$\uInLO(\Phi_\rB,\vecx)$ that enter~\refeq{eq:MCstatB}
provides useful information 
on the smoothness of the fully differential integrand.
Such distributions can be investigated in $\vecx$-space for fixed Born kinematics,
or in the full $(\Phi_\rB,\vecq)$ space.
As discussed in~\refse{se:numerics_bvi}, after the local cancellation of IR singularities
positive weights  dominate, while the tails of distributions at 
large $|\uInLO|$ provide a
measure of the quality of the singularity cancellations.

\section{Numerical results}
\label{se:numerics}

In this section we present NLO QCD numerical results for $e^+e^-$ scattering processes 
obtained with the new \OpenLoops\!\!+LTD algorithm, hereafter referred to as \OLTD.
In~\refse{se:numerics_ir} we show that the local cancellation of UV, threshold and IR
singularities renders the LTD integrand regular in the entire $\vecq$ space.
In~\refse{se:numerics_bvi} we validate the cancellation of UV, threshold 
and IR singularities at the level of the virtual integrand. 
To this end we
introduce a technical test where IR cancellations are achieved 
by replacing the exact real-emission amplitudes by 
CS dipoles. This approach enables high-statistics $\vecq$-integration 
at fixed Born kinematics, and the resulting predictions 
of \OLTD are validated against benchmarks obtained 
with \OpenLoops~2, hereafter refered to as~OL2.
Finally, in~\refse{subse:fiducial} we present fiducial cross sections and differential
distributions obtained with \OLTD, and we compare them
against NLO predictions from OL2+\Sherpa.

\subsection{Regular LTD integrand}
\label{se:numerics_ir}

\begin{figure}[t]
\centering
\includegraphics[width=.49\textwidth]{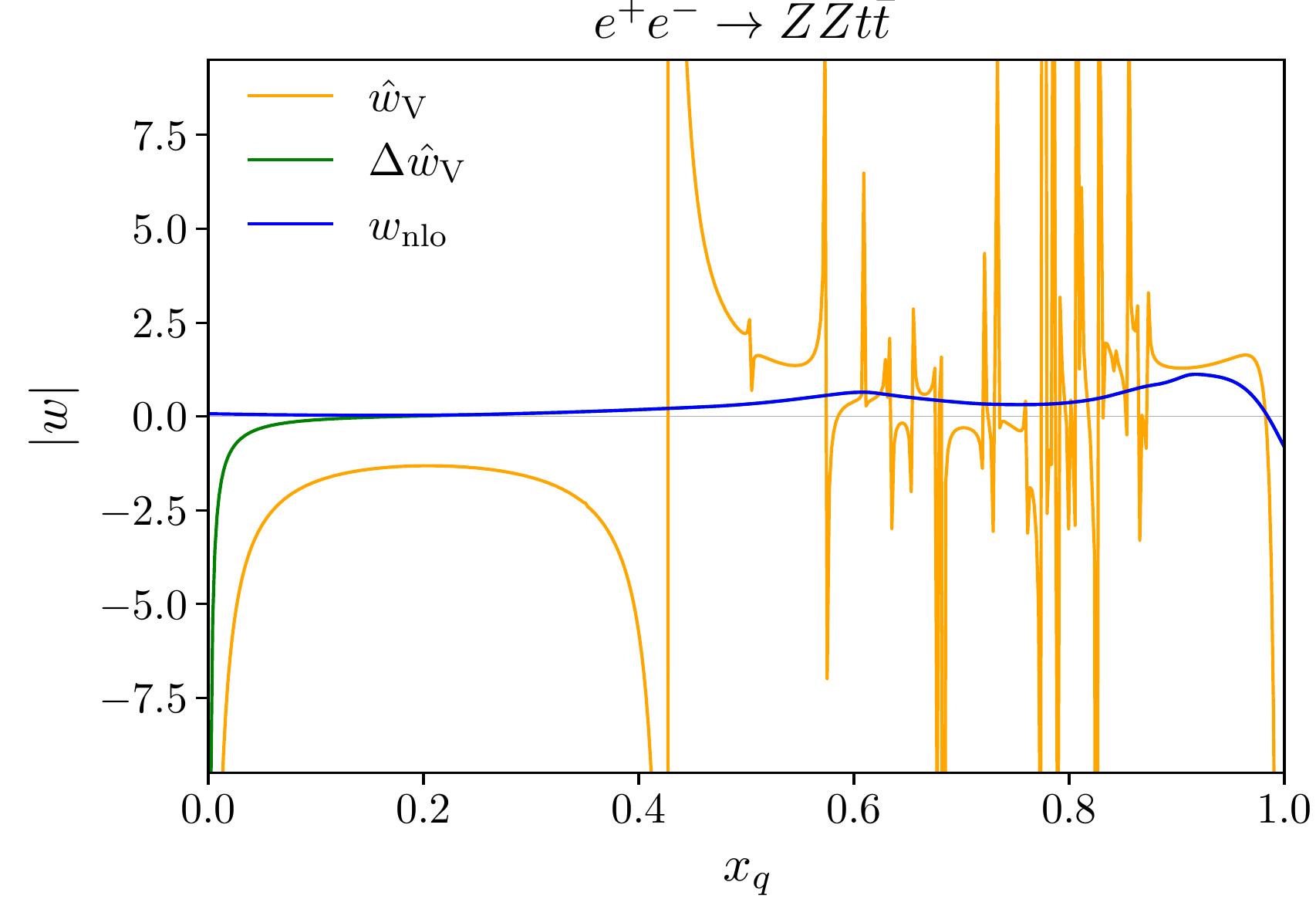}
\hspace{0.2mm}
\includegraphics[width=.49\textwidth]{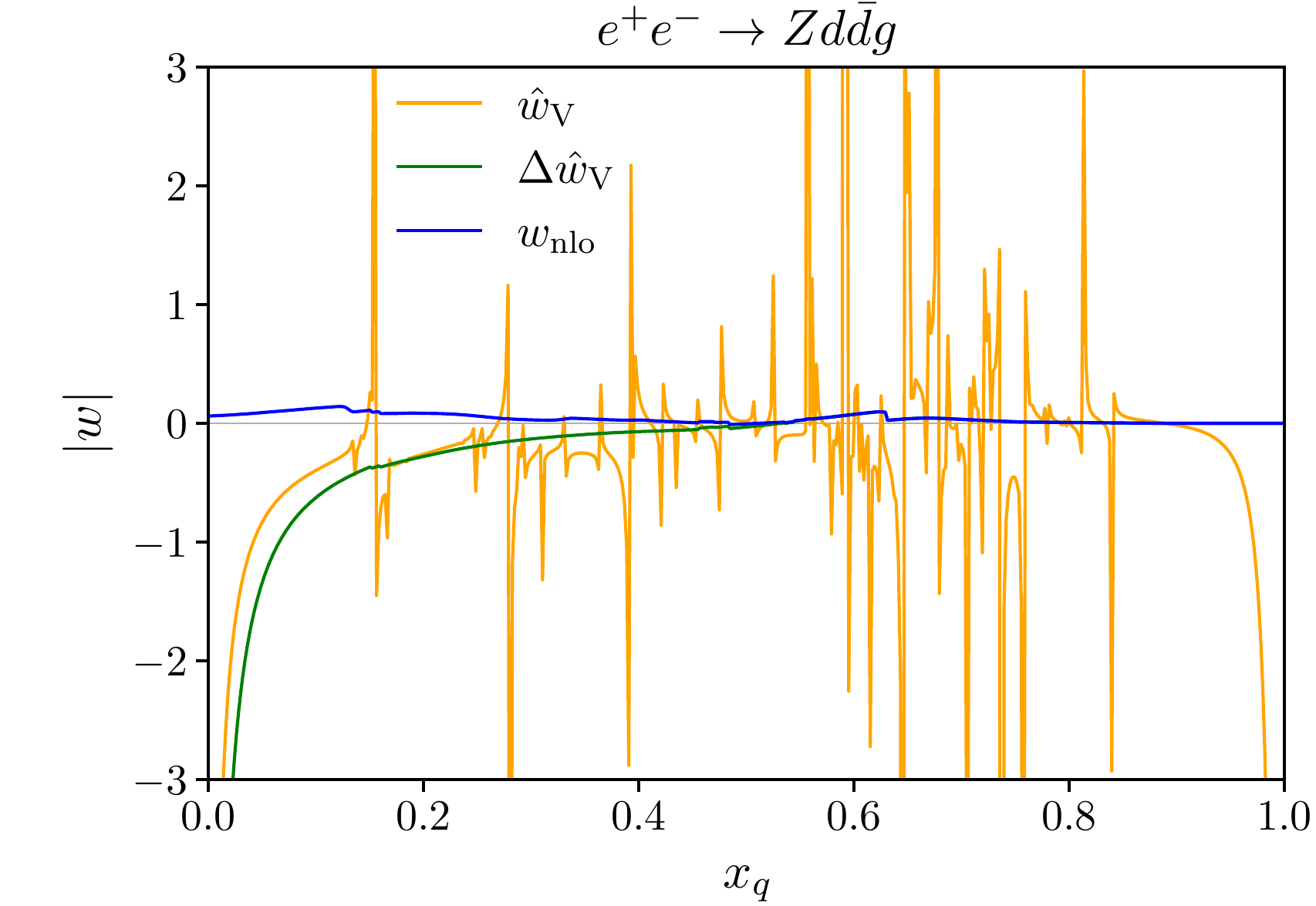}
\caption{   
Bare virtual LTD integrand weight $\hat w_\rV$ (orange),
subtracted virtual integrand $\Delta \hat w_{\rV}$ 
including threshold, UV and FRC subtraction terms (green),
and full combination of virtual and real integrands $w_{\nloq}$ (blue)
as a function of $x_q$ at fixed $x_\theta=0.3$ and $x_\phi=0.6$.
The results correspond to a random Born point for the processes
$e^+e^-\to ZZt\bar t$ at $\sqrt{s}=1050$~GeV (left)
and $e^+e^-\to Zd\bar dg$ at $\sqrt{s}=400$~GeV (right).
All weights are in arbitrary units.
}
\label{fig:ltdintegrand}
\end{figure}

We first illustrate how the local subtraction of threshold and UV singularities,
together with the local cancellation of virtual and real IR singularities,
renders the LTD integrand regular in the entire $\vecq$ space.
To this end, we showcase the behaviour of the integrand along one-dimensional slices of the
$\vecx$ space of~\refeq{eq:qparmod}--\refeq{eq:qparang},
first for fixed Born kinematics and then for a large sample of random Born phase-space points.
Besides the contribution of the NLO weights $\uInLO(\Phi_\rB,\vecx)$, 
which correspond to the complete and regular LTD integrand,
we also show the contribution of the subtracted virtual weights 
$\uIV(\Phi_\rB,\vecx)$, 
defined in~\refeq{ItotweightsA}--\refeq{ItotweightsB},
as well as the contribution of the bare virtual weights 
$\uIVbare(\Phi_\rB,\vecx)$, where all UV and threshold 
subtraction terms are disabled.
In \reffi{fig:ltdintegrand}, we plot these weights as a function of $x_q$ at fixed
angular variables $x_\theta$ and $x_\phi$, for a random Born point.
We consider $e^+e^-\to ZZt\bar t$ and
$e^+e^-\to Zd\bar dg$.
Since the top quarks are massive, the former process is free of collinear singularities,
and global sectors are switched off,
while for the latter process we sum over all six global sectors, which implement 
$\vecq\to-\vecq$ soft symmetrisation as discussed in~\refses{se:IRvirt}{se:Real}.
All integrand weights include the 
Jacobians~\refeq{eq:Vjac}
of the sector-depending $\vecx\to\vecq_\alpha(\vecx)$ mappings,
which ensure a flat behaviour in $x_q$-space, 
making the integrand particularly well suited to MC integration.

The bare virtual integrand $\uIVbare(\Phi_\rB,\vecx)$
features a UV singularity at $x_q\to 1$, a soft singularity at $x_q\to 0$,
and a large number of threshold singularities. The latter 
arise from the superposition of individual loop diagrams,
each of which can involve multiple cuts.        
In the  subtracted virtual integrand 
$\uIV$, the threshold and UV singularities are cancelled locally.
What remains after inclusion of the FRC contribution  
is a logarithmically divergent
$x_q^{-1}$ behaviour due to the physical soft singularity at 
$x_q\to 0$.
Since the chosen direction of $\vecq$ is not collinear to any of the external partons,
collinear singularities are not visible in this slice.
The soft singularity is cancelled locally by the real-emission integrand,
mapped to the $\Phi_\rV$ space as described in~\refse{se:Real},
such that the full combination of virtual and 
real 
weights $\uInLO$
is regular in the entire
$x_q$ range.

\begin{figure}[t]
\centering
\includegraphics[width=.49\textwidth]{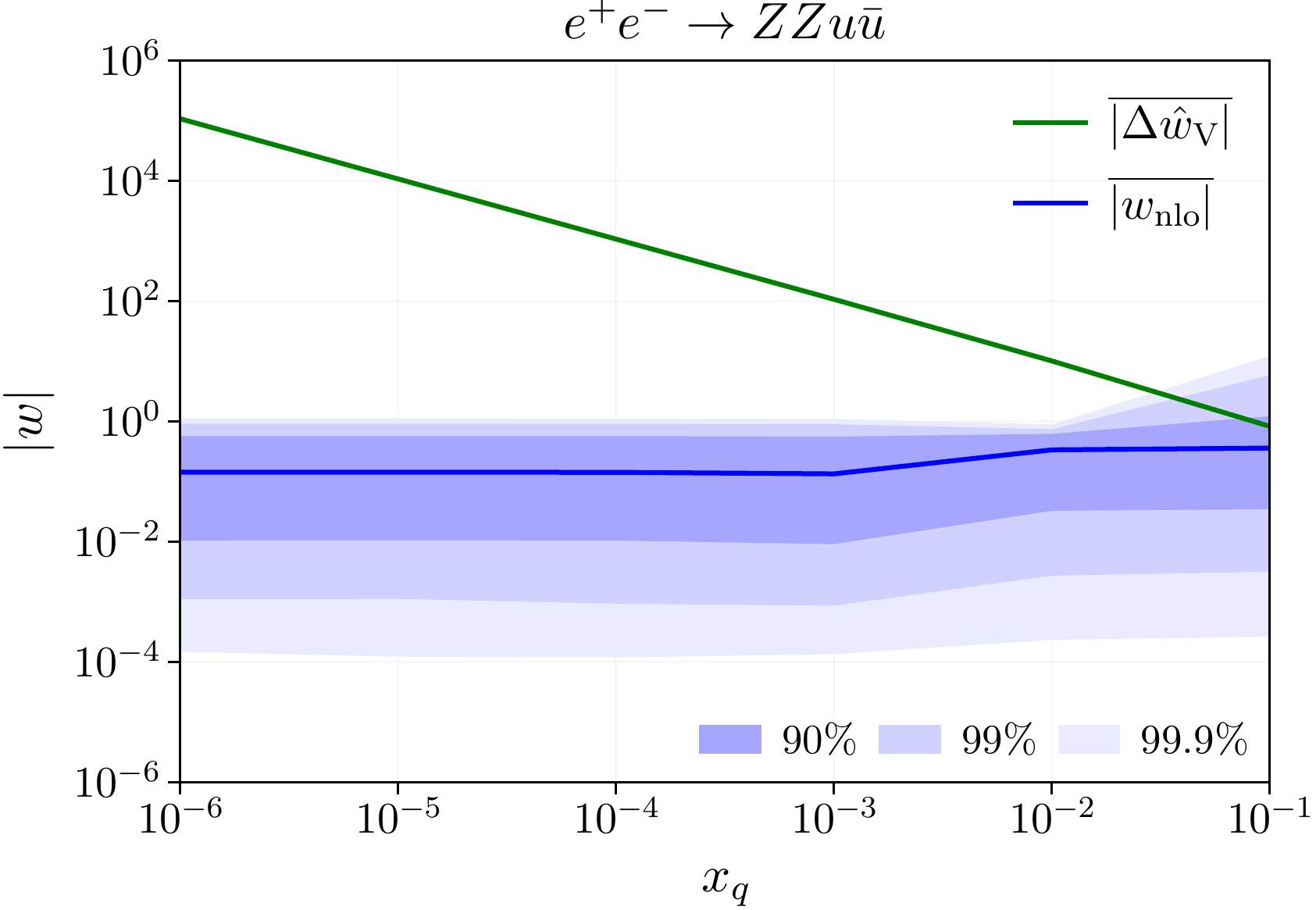}
\hspace{0.3mm}
\includegraphics[width=.49\textwidth]{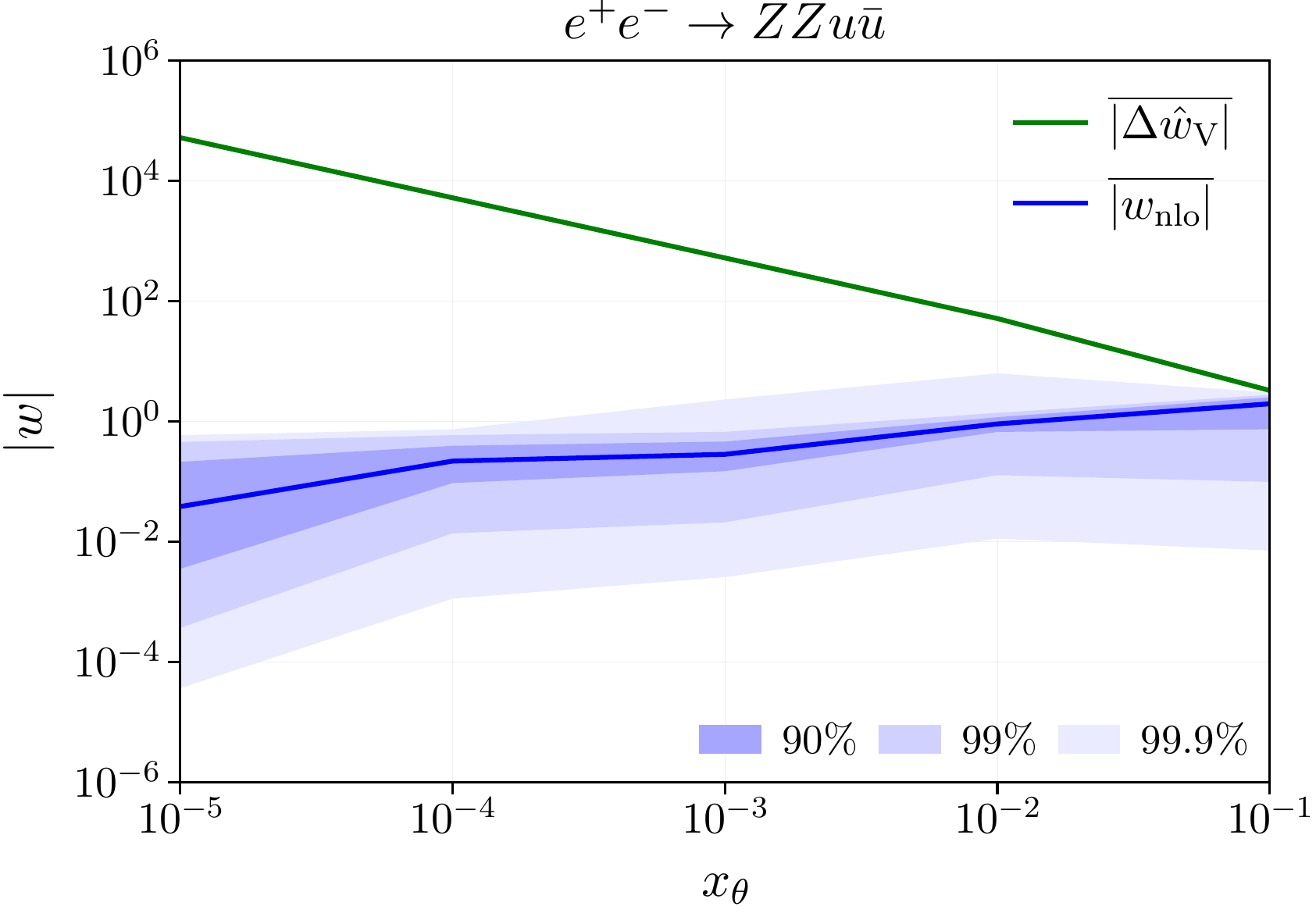}
\caption{
Soft (left) and collinear (right) scaling  of the
Born-normalised NLO weights $w_\nloq$ (blue) 
and their virtual contributions $\Delta \hat w_\rV$ (blue)
for a sample of $10^4$ randomly distributed Born events 
for the process $e^+e^-\to ZZu\bar u$.
The soft (left) and collinear (right) scaling 
are investigated by transporting 
each Born event along the 
IR trajectories~\refeq{eq:IRscan}.
The plotted curves show the
median of
the Born-normalised NLO weights $|w_\nloq|$ (green) 
and the mean of the virtual weights
$|\Delta\hat w_\rV|$ (blue) in arbitrary units. 
The bands for $|w_\nloq|$ correspond to 90\%, 99\% and 99.9\% 
of the events, where the largest fluctuations w.r.t.~the median are excluded.
}
\label{fig:irscan}
\end{figure}

In \reffi{fig:irscan}, we demonstrate that the
local cancellation of IR singularities holds 
for arbitrary Born kinematics
and in all soft and collinear regions.
To this end, we consider $e^+e^-\to ZZu\bar u$, which features both soft and collinear
singularities, and a sample of $n_\rB=10^4$ random Born points.
For each Born point, 
we investigate the IR scaling behaviour of the Born-normalised weights
\refeq{ItotweightsA}--\refeq{ItotweightsB} along soft and collinear trajectories
 $\vecx(\lambda)=(x_q(\lambda),x_\theta(\lambda),x_\phi(\lambda))$ with
\beqar
\label{eq:IRscan}
\vecx^{(\rm soft)}(\lambda)\;=\;(\lambda,\, 0.2,\, 0.3)
\quad\;\mbox{and}\quad\;
\vecx^{(\rm coll)}(\lambda)\;=\;(0.2,\,\lambda,\, 0.2)\,.
\eeqar
Since the polar angle $\theta=\pi x_\theta$ is defined w.r.t.~the emitter of the respective global sector,
see~\refse{subse:qpar}, the $\vecx^{(\rm coll)}(\lambda)$
trajectory approaches the collinear regions
$\vecq\parallel\vecP_e$ of all global sectors simultaneously.
In \reffi{fig:irscan}, we illustrate the mean of 
$|\uIV|$
and the median of 
$|\uInLO|$
over the
Born sample as a function of $\lambda$. 
In addition, for the IR finite weights
$|\uInLO|$ we show bands that contain
90\%, 99\% and 99.9\% of the points, where we exclude 
events that feature the largest deviations w.r.t.~the median due to 
numerical cancellations.
In both limits, the virtual weights grow as 
$\langle|\uIV|\rangle\propto\lambda^{-1}$,
which confirms the expected scaling of virtual IR singularities 
in the presence of the $J_\rV(\vecx)\propto E^{2}\theta$ suppression 
provided by the MC Jacobians~\eqref{eq:Vjac}. 
In contrast, the combined weights 
$\uInLO$
remain finite.
In the soft limit, their distribution becomes independent of 
$\lambda$ for $\lambda\lesssim 10^{-2}$,
while in the collinear limit the weights 
$\uInLO$
even decrease for $\lambda\to 0$.
At $\lambda=10^{-5}$, the median of 
$|\uInLO|$
is suppressed by about five (soft) and
six (collinear) orders of magnitude w.r.t.~the mean of 
$|\uIV|$.
Moreover, also the 0.1\% of points that are
not shown in the bands are well behaved,
i.e.~the local IR cancellations hold for
all Born points in the sample, without any outliers.
For $\lambda\lesssim 10^{-5}$, where the cancellations between virtual and real contributions
involve about five significant digits, numerical instabilities start to set in, and we use a corresponding technical cutoff $\lambda\ge 10^{-5}$ within our MC integration.

\subsection{Virtual validation for fixed Born kinematics}
\label{se:numerics_bvi}

For the validation of the subtracted virtual integrand,
including local UV and threshold subtraction, loop sectors, the field renormalisation
and the numerical integration over $\vecq$, 
we have developed a technical test
that is applicable at fixed Born kinematics in combination with 
high-statistics integration over $\vecq$. 
This approach also allows for 
precise comparisons against standard 
one-loop amplitudes.

The underlying idea is to replace the exact real-emission amplitudes
by CS dipole terms~\cite{Catani:1997vz,Catani:2002hc}.
In practice, we remove $I_\rR(\Phi_\rR)$ from~\refeq{eq:gennloxsB}
and, in order to  ensure local IR cancellations, we 
add to~\refeq{eq:Isubtdef} a subtraction term based on CS dipoles,
\beqar
\label{eq:VVdipoles}
I^{(\rIR)}_{\rST}(\Phi_\rB,\vecq)\;=\;
\sum_{ab,s}\,
\calW^{(\rIR)}_{\rST,ab,s}\big(\Phi_\rV \big)\,
J^{(ab,s)}(\Phi_\rV)
\,.
\eeqar
Here $\calW^{(\rIR)}_{\rST,ab,s}(\Phi_\rV)$ are the relevant CS subtraction terms, 
$J^{(ab,s)}(\Phi_\rV)$ are the associated Jacobians, and
the sum runs over all dipoles, which correspond to all 
possible $e\to ab$ splittings and spectators~$s$.
Each CS dipole is generated for the same event in $\Phi_\rV$ space
by means of the corresponding inverse CS mapping~\refeq{eq:dipmapeqs}, 
where $\vecq$ is identified with the momentum of the unresolved parton, 
similarly as in~\refeq{eq:RJacgen}.

In combination with loop sectors, this approach guarantees a direct 
cancellation of IR singularities without global sectors.
More precisely, the combination $\Delta \hat I_\rV+I^{(\rIR)}_{\rST}$  
becomes integrable after $\vecq\to-\vecq$ symmetrisation.
In this way, 
the IR singularities of the virtual integrand are locally cancelled 
at fixed Born kinematics, and the dipole-subtracted virtual contribution
\beqar
\label{eq:VVoltd}
\;\;\overline w^{\tOLTD}_{\rm dip}(\Phi_\rB)
\;=\; \int\stdlmeasure\,\Big[\Delta \hat I_\rV+I^{(\rIR)}_{\rST}\Big](\Phi_\rB,\vecq)
\,+\,\calW_{\rCT}(\Phi_\rB)
\eeqar
can be computed through a numerical integration over $\vecq$ with high MC statistics.
This result can be compared against an evaluation in \OpenLoops~2 based on analytical master integrals,
\beqar
\label{eq:VVol2}
\;\;\overline w^{\tOL}_{\rm dip}(\Phi_\rB)
 \;=\;\calW_\rV(\Phi_\rB)+
\calW^{(\rm ren)}_{\rCT}(\Phi_\rB)
+\calW^{(\rIR)}_{\rCT}(\Phi_\rB) \,,
\eeqar
where $\calW^{(\rIR)}_{\rCT}(\Phi_\rB)=\int\stdlmeasure\,I^{(\rIR)}_{\rST}(\Phi_\rB,\vecq)$ is the
integrated dipole contribution, which is described by 
the Catani $\mathbf{I}$-operator~\cite{Catani:1997vz},
whose $\eps$-poles cancel against those of $\calW_\rV(\Phi_\rB)$.
Note that the identity of~\refeq{eq:VVoltd} and~\refeq{eq:VVol2} 
can be regarded as a virtual incarnation of the CS subtraction approach 
at fixed $\Phi_\rB$, where the dipoles connect numerical 
IR divergences on the \OLTD side to 
analytic ones in \OpenLoops{}~2.

In order to test this identity, we consider $e^+e^-$ processes with two, three and four massless QCD partons in association
with up to three on-shell $Z$~bosons, as listed in Table~\ref{tab:BVIfixed}.
These multi-particle processes involve both quark and gluon emitters.
For each process, we consider a random hard Born phase-space point at a CM energy $\sqrt{s}$
depending on the number of jets and $Z$~bosons.

\begin{table}[t]
\begin{center}
\begin{tabular}{l|l|c|c|l|c|c|c|c}
process & class &$\sqrt{s}$& $n_q$ &
\multicolumn{1}{c|}{$\overline w^{\tOLTD}_{\rm dip}(\Phi_\rB)$}
& $\delta_{\rm stat}$
 & $\dRSEx$ & 
\multicolumn{2}{c}{$\overline w^{\tOLTD}_{\rm dip}/\overline w^{\tOL}_{\rm dip}-1$}
\\[1.5mm] 
& &\small[GeV]& &
& \small[$\text{\textperthousand}$]
& &\hspace{3mm} \small[$\text{\textperthousand}$]\hspace{3mm} & \small[$\sigma$]  \\
 \hline\hline
$e^+e^-\to  u\bar u $ & $jj$ &$180$ & $10^{8}$& $2.3456\!\cdot\! 10^{-4}$ & $0.70$ &  3 & $ 1.13$&$1.60$  \\
$e^+e^-\to Z u\bar u $ & $Zjj$ &310& $10^{8}$& $7.7823\!\cdot\! 10^{-8}$ & $0.97$ & 1.5 & $0.45$ & $0.47$ \\
$e^+e^-\to ZZu\bar u $ &$ZZjj$  &440& $5 \!\cdot\! 10^{7}$ & $4.1865\!\cdot\! 10^{-12}$  & $1.23$ & 2 & $0.42$ & $0.34$ \\
$e^+e^-\to ZZZu\bar u$ &$ZZZjj$ & $570$& $3 \!\cdot\! 10^{8}$& $-2.735\!\cdot\! 10^{-18}$  & $5.98$ & 3 & $ 0.29$ & $0.05$ \\
$e^+e^-\to  d\bar d g $ & $jjj$ & 200 & $5 \!\cdot\! 10^{7}$& $3.9336\!\cdot\! 10^{-7}$ &$0.41$ & 1.8 & $0.28$ & $0.68$ \\
$e^+e^-\to Zd\bar d g$  &$Zjjj$ & 400&  $5 \!\cdot\! 10^{7}$& $2.4138\!\cdot\! 10^{-11}$ &$0.40$ & 1.6 & $0.07$ & $0.16$ \\
$e^+e^-\to ZZd\bar d g$ &$ZZjjj$  & 530& $10^{7}$& $ 6.0687 \!\cdot\! 10^{-16}$ & $1.03$ & 1.7 & $1.12$ & $1.09$ \\
$e^+e^-\to d\bar d gg$ &$jjjj$  &360& $5 \!\cdot\! 10^{7}$& $1.1285 \!\cdot\! 10^{-9}$ & $0.77$ & 3 & $0.56$ & $0.72$ \\
$e^+e^-\to Z d\bar d gg$ &$Zjjjj$  & 490 & $ 10^{7}$ & $1.1599 \!\cdot\! 10^{-13}$ & $1.32$ & 3 & $1.26$ & $0.96$ \\\hline
\end{tabular}
\end{center}
\caption{Comparison of the dipole-subtracted virtual contribution
$\overline w^{\tOLTD}_{\rm dip}(\Phi_\rB)$, defined in~\refeq{eq:VVoltd},
and computed numerically with \OLTD, againts the analytic benchmark
$\overline w^{\tOL}_{\rm dip}(\Phi_\rB)$, defined in~\refeq{eq:VVol2} 
and obtained with~OL2. 
The reported statistical information include the number
$n_q$ of $\vecq$ evaluations, the statistical error $\delta_{\rm stat}$ 
of the MC integration and the relative standard error $\dRSEx$
of the $\vecq$-integrand, defined in~\refeq{eq:MCstatB}--\refeq{eq:MCstatE}.
The last two columns report the relative difference w.r.t.~the benchmark
in permille and in units of the MC error ($\sigma$).
The $Z$ bosons are kept on shell, and the results are 
based on realistic input parameters.
}
\label{tab:BVIfixed}
\end{table}

The results of this validation are listed in Table~\ref{tab:BVIfixed}.
For all considered processes, the results of OLTD and OL2
agree at the
permille level, and the deviations are consistent with the MC uncertainties
within less than two standard deviations.
This holds for processes with quark and gluon emitters and with up to five
final-state particles, which demonstrates the correctness of the local UV, threshold and
FRC subtraction terms and of the loop sectors for non-trivial multi-leg processes.
Table~\ref{tab:BVIfixed} also lists the RSE of the $\vecq$-integrand, 
$\dRSEx$ in \refeq{eq:MCstatB} for fixed Born kinematics.
For all processes, we find promising $\dRSEx$ values between $1.5$ and $3$.
As discussed in~\refse{subse:MCerr}, this implies that the MC uncertainty of the
NLO correction scales like the statistical uncertainty of the LO sample.

\begin{figure}[t]
\centering
\includegraphics[width=.49\textwidth]{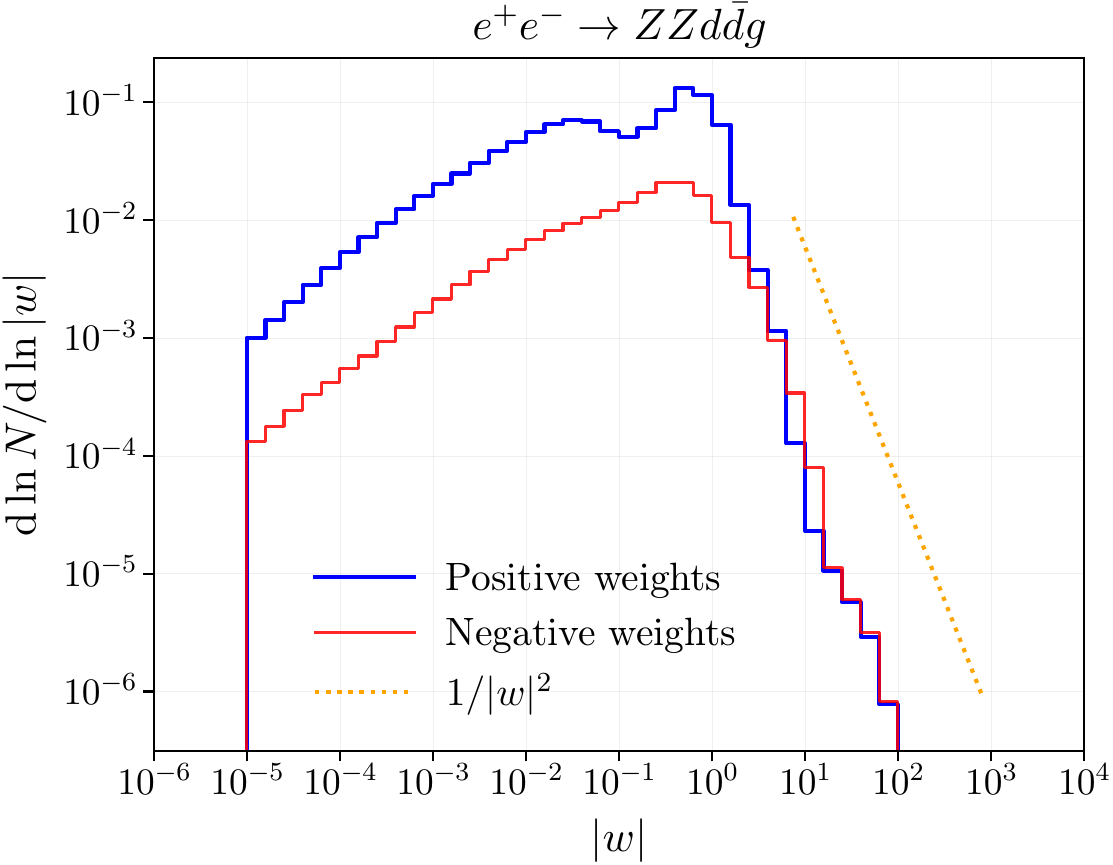}
\hspace{0.6mm}
\includegraphics[width=.49\textwidth]{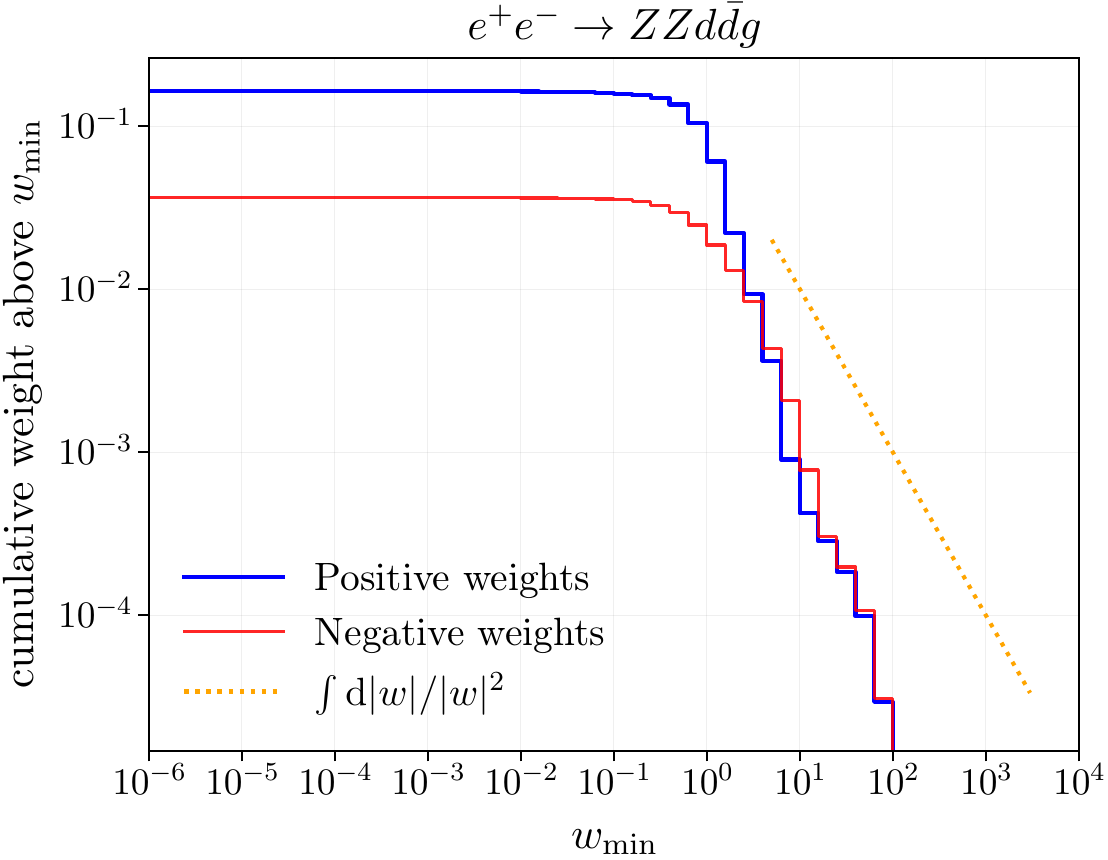}
\caption{Differential (left) and cumulative (right) distributions~\refeq{eq:VVweightdist}
based on a sample of $N=10^7$ $\vecq$ points 
at fixed Born kinematics for the process $e^+e^-\to ZZd\bar d g$.
The weights $w=w_\nloq$ correspond to the dipole-subtracted virtual integrand
and are shown separately for positive (blue) and negative (red) weights.
The orange lines represent a $|w|^{-2}$ scaling of the tails,
which marks the borderline for a finite variance.
The normalisation of the left distribution
corresponds to the fraction of points per bin.
}
\label{fig:VVweights}
\end{figure}

Additional information on the quality of the local cancellations can be obtained from the
distribution of the weights 
$\uInLO\equiv\uInLO(\Phi_\rB,\vecx)$ 
of the individual $\vecq$ points.
For a sample of $N$ $\vecq$ points we consider the differential and cumulative distributions
\beqar
\label{eq:VVweightdist}
\frac{1}{N}\frac{\rd N}{\rd\ln|\uInLO|
}\,,\qquad
F_\pm\left(\uI_\rmin\right)\;=\;
\sum_{\bar\alpha} 
|\uInLO^{(\bar \alpha)}|
\,\theta\left(\pm
\uInLO^{(\bar \alpha)}
-\uI_{\mathrm{min}}\right)\,,
\eeqar
where $F_\pm(\uI_\rmin)$
corresponds to the contribution of positive or negative weights with modulus
$|\uInLO|$ above $\uI_\rmin$, 
and $F_+(0)+F_-(0)=\langle \uInLO\rangle$.

As an example, in~\reffi{fig:VVweights} we show these distributions for $e^+e^-\to ZZ d\bar d g$, evaluated at the same Born point as in Table~\ref{tab:BVIfixed}.
After the local cancellation of IR singularities, positive weights clearly dominate,
and negative weights account for only about one fifth of 
$\langle|\uInLO|\rangle$.

The tails of the distribution provide a sensitive diagnostic of the local cancellation of
singularities. For $\rd N/\rd\ln|\uInLO|\propto|\uInLO|^{-k}$, the mean 
$\langle|\uInLO|\rangle$ is finite for $k>1$
and the variance $\mathrm{Var}(\uInLO)$ for $k>2$.
As can be seen in~\reffi{fig:VVweights}, the tails fall off faster than 
$|\uInLO|^{-2}$,
such that both the mean and the variance of the weights are finite.
Moreover, the tails at large $|\uInLO|$ 
are populated by positive and negative weights in
equal measure, and weights with $|\uInLO|>10$ 
contribute less than 1\% to $\langle|\uInLO|\rangle$.
We observe a similar suppression of large weights in the distributions for all considered processes.

\FloatBarrier

\subsection{Fiducial cross sections and differential distributions at NLO}
\label{subse:fiducial}

Finally, we investigate fiducial cross sections and differential distributions at NLO QCD
for $e^+e^-$ processes with two, three and four jets in association with up to 
two $Z$ bosons. For this family of processes, we compare 
the results of the new \OLTD generator against benchmarks obtained with
\Sherpa~2.2~\cite{Gleisberg:2008ta,Sherpa:2019gpd},
which is based on CS subtraction~\cite{Catani:1997vz,Gleisberg:2007md}, 
 combined with one-loop amplitudes from
\OpenLoops~2~\cite{Buccioni:2019sur}.
In contrast to the validation in~\refse{se:numerics_bvi}, this comparison tests the full combination of
virtual and real corrections in \OLTD, including global sectors and soft symmetrisation,
in the entire $(\Phi_\rB,\vecq)$ space.

Technically, the $Z$ bosons are included through their off-shell decays into
neutrino pairs of different flavour, i.e.~we consider
$e^+e^-\to\nu_\mu\bar\nu_\mu+n_j$~jets and
$e^+e^-\to\nu_\mu\bar\nu_\mu\nu_\tau\bar\nu_\tau+n_j$~jets,
and requiring $p_\rT>50$~GeV  
for each same-flavour $\nu\bar\nu$ pair and for the total missing $p_\rT$.
Jets are reconstructed with the anti-$k_t$ algorithm~\cite{Cacciari:2011ma} with $R=1$,
requiring $p_{\rT,j}>30$~GeV and $|\eta_j| < 2.5$, as well as 
$m_{jj}>50$~GeV for any pair of hard jets in multi-jet processes.
These fiducial cuts ensure that the Born kinematics do not involve large
ratios of scales.
All predictions are based on the complex mass scheme~\cite{Denner:2005fg}
with physical input parameters and  finite gauge-boson widths.

As a basis for the \OLTD NLO generator, we produce unweighted LO samples with 
\Sherpa. In doing so, as discussed in~\refse{subse:RW},
we implement LO generation cuts that restrict the $\Phi_\rB$ space
without affecting the fiducial $\Phi_\rR$ region that needs to be populated 
through $\Phi_\rB\to\Phi_\rR$ mappings by \OLTD. To this end, we check that 
\beqar
\label{eq:FIDgencuts}
\Theta_{\rm fid}\big(\Phi_{\rR}^{\alpha}(\Phi_\rB,\vecq)\big)\;=\;1
\quad\Rightarrow\quad
\Theta_{\rm gen}(\Phi_\rB)\;=\;1
\qquad\forall\;\alpha,\,\vecq\,,
\eeqar
where $\Theta_{\rm fid}$ and $\Theta_{\rm gen}$ denote the fiducial and generation cuts, 
respectively.
In practice, we have verified ~\refeq{eq:FIDgencuts} by varying 
$\Theta_{\rm gen}$. In addition, for efficiency reasons,
we have employed  \Sherpa samples that are largely unweighted 
in the fiducial region, while the rest of the 
$\Theta_{\rm gen}=1$ region is populated with
partially unweighted events.
The NLO reweighting~\refeq{eq:reweithG}--\refeq{eq:reweithH} is implemented in the form 
of a \Rivet~\cite{Bierlich:2019rhm} analysis,
which can be called as part of any \Sherpa event generation, 
and no intermediate LO event samples need to be stored. 

\begin{table}[t]
\begin{center}
\begin{tabular}{l|c|c|l|c|c|c|c|c}
process & class & $\sqrt{s}$ & \multicolumn{1}{c|}{$\sigma^{\mathrm{\OLTD}}_{\mathrm{NLO}}$}
& $\delta^{\mathrm{\OLTD}}_{\mathrm{stat}}$ & $\delta^{\mathrm{\Sherpa}}_{\mathrm{stat}}$
& $K_{\mathrm{NLO}}$ & 
\multicolumn{2}{c}{\footnotesize \OLTD{}/\Sherpa${}-1$}
\\[1.5mm] 
& & \small[GeV] & \multicolumn{1}{c|}{\small[fb]} & \small[\textperthousand] 
& \small[\textperthousand] & & \small[\textperthousand] & \small[$\sigma$] \\
\hline\hline
$e^+e^-\to u\bar u $ & $jj$ & 180 & $6.2342\!\cdot\! 10^{3}$ & $0.11$ & $0.07$  &  1.004 & $0.003$ & $0.03$ \\
$e^+e^-\to\nu_\mu\bar\nu_\mu\, u\bar u $  & $Zjj$& 310 & $4.4436$ & $0.06$ & $0.05$ & 0.968 & $0.04$ & $0.56$ \\
$e^+e^-\to\nu_\mu\bar\nu_\mu\nu_\tau\bar\nu_\tau\, u\bar u$ & $ZZjj$ & 440 & $3.4471\!\cdot\! 10^{-4}$ & $0.37$ & $0.09$ & 0.956 & $0.02$ & $0.04$ \\
$e^+e^-\to d\bar d g$ & $jjj$ & 200 & $1.6127 \!\cdot\! 10^{2}$ &$0.35$ & $0.18$& 1.087 & $0.25$ & $0.64$ \\
$e^+e^-\to\nu_\mu\bar\nu_\mu\, d\bar d g$ & $Zjjj$& 400 & $1.3966 \!\cdot\! 10^{-2}$ &$2.50$ & $2.98$& 1.048 & $1.2$ & $0.32$ \\
$e^+e^-\to d\bar d g g$ & $jjjj$& 360 & $6.6380$ & $2.17$ & $1.46$ & 1.20 & $2.6$ & $1.01$ \\
%
\hline
\end{tabular}
\end{center}
\caption{Fiducial NLO cross sections $\snlo^{\rm OLTD}$  computed with the \OLTD 
generator  are compared against \Sherpa{} benchmarks.
The relative statistical uncertainties,
$\delta^{\rm OLTD}_{\rm stat}$ and $\delta^{\rm Sherpa}_{\rm stat}$,
are given in permille, and the relative differences 
(\OLTD{}/\Sherpa-1) are shown in permillle and 
in units of the combined MC error ($\sigma$).
The factor $K_{\rm NLO}=\snlo/\slo$ quantifies 
the impact of the NLO corrections.
In the process classes, $j$ denotes a massless QCD parton and $Z$ a same-flavour
neutrino--anti-neutrino pair. 
}
\label{tab:fiducial}
\end{table}

The predictions of \OLTD and \Sherpa{}+OL2
for fiducial cross sections at NLO are compared in Table~\ref{tab:fiducial}.
Here for simplicity, we compute the $n_j=3$ processes with $n_\rf=1$, and the $n_j=4$ processes with $n_\rf=0$ (i.e. no $g\to q\bar q$ splittings). The latter choice allows for a consistent and IR finite definition of the corresponding processes in terms of a single partonic channel.
For all considered processes, \OLTD and \Sherpa{}+OL2 agree at the
permille level, and the deviations are consistent with the MC uncertainties
within about one standard deviation.
This holds for processes with up to four jets and up to two $Z$ bosons,
where the NLO corrections range from $-4\%$ to $+20\%$.
Thus, the observed differences are well below the size of the NLO corrections themselves.

\begin{figure}[t]
\centering
\includegraphics[width=.49\textwidth]{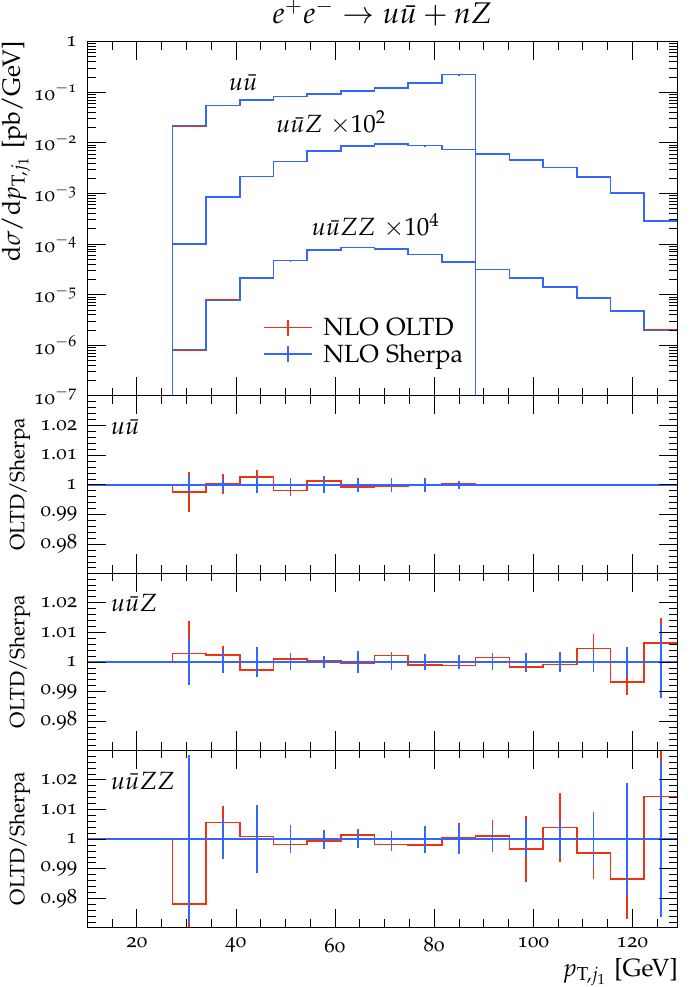} 
\hfill
\includegraphics[width=.49\textwidth]{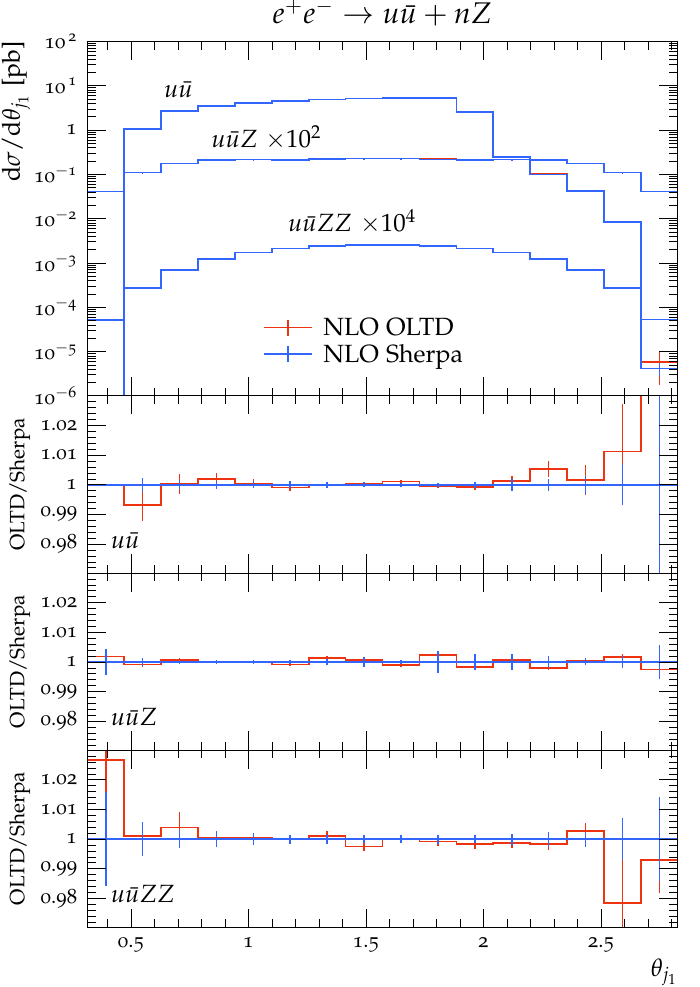} 
\caption{Differential distributions in the transverse momentum (left) and 
in the polar angle (right) of the leading jet for
$u\bar u$, $u\bar u Z$ and $u\bar u ZZ$ production in 
$e^+e^-$ collisions at
$\sqrt{s}= 180\, \GeV, 310\, \GeV$ and $440\, \GeV$. 
The main panels show \Sherpa benchmarks (blue), and the 
comparison against OLTD (red) is presented in the form 
OLTD/Sherpa ratios in a separate panel for each process.
The error bars correspond to statistical
uncertainties.
}
\label{fig:nlo_differential_Tower2J}
\end{figure}

\begin{figure}[t]
\begin{center}
\includegraphics[width=.49\textwidth]{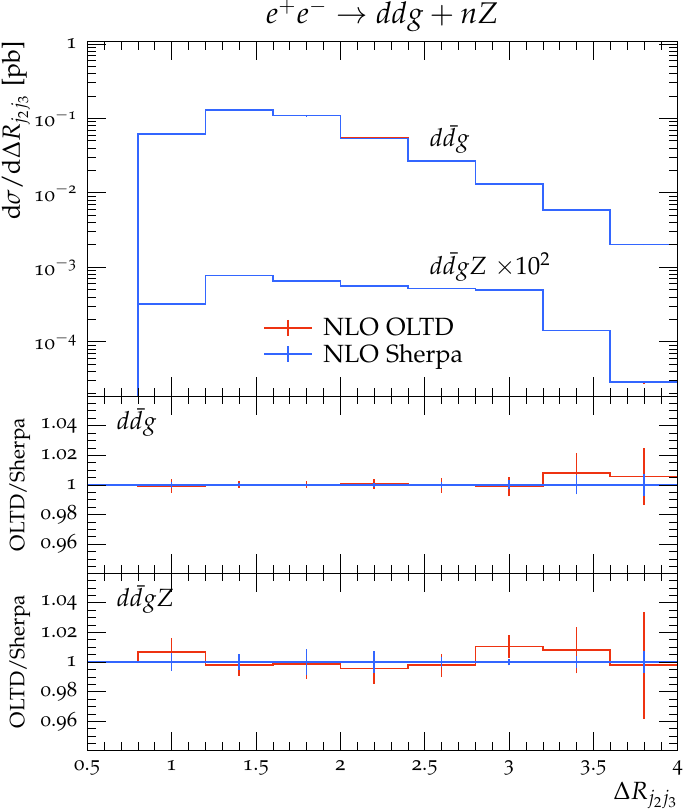} 
\hfill
\includegraphics[width=.49\textwidth]{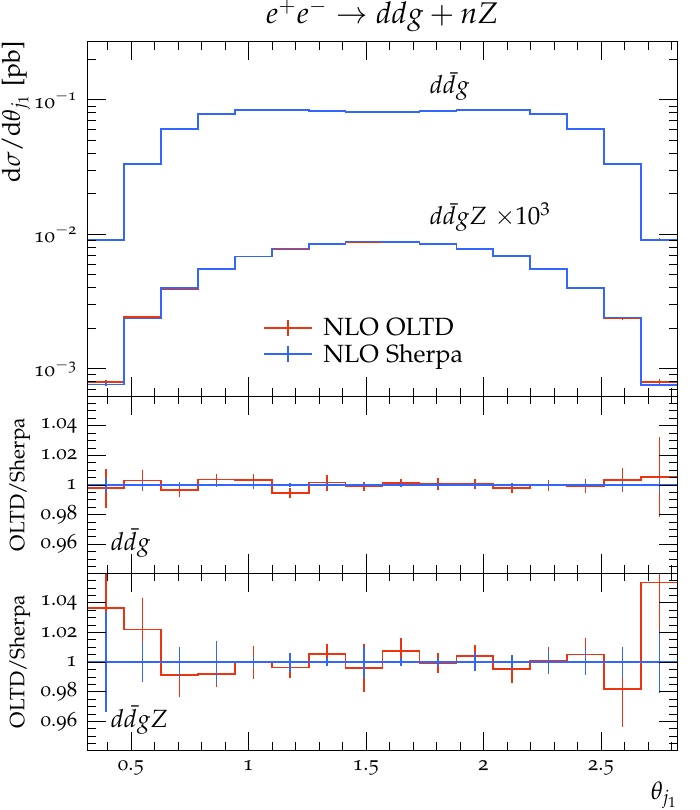} 
\end{center}
\caption{Differential distributions in the $\Delta R$ separation
between the second and the third leading jet
(left) and in the polar angle  of the leading jet (right)
for $d\bar dg$ and  $d\bar dg Z$ production in 
$e^+e^-$ collisions at
$\sqrt{s}= 200\, \GeV$ and $400\, \GeV$. 
Predictions obtained with the OLTD (red) and
\Sherpa (blue) generators are compared in the same
format as in~\reffi{fig:nlo_differential_Tower2J}.
}
 \label{fig:nlo_differential_Z3j}
\end{figure}

Differential distributions are obtained by histogramming 
the virtual and real event weights according to~\refeq{eq:reweithH}.
In the soft and collinear limits, apart from migrations across bin edges,
virtual and real events with very large weights of opposite sign fall 
into the same bins, thereby ensuring finite differential predictions
as discussed in~\refse{subse:RW}.
As an example, in~\reffi{fig:nlo_differential_Tower2J} we show distributions in the   transverse momentum (left), $p_{\rT,j_1}$, and the scattering angle (right), $\theta_{j_1}$, of the hardest jet  
for $e^+e^-\to u\bar u +0,1,2$~Z-bosons. 
As a second example, in~\reffi{fig:nlo_differential_Z3j} we show the separation in $\Delta R=\sqrt{(\Delta\eta)^2+(\Delta \phi)^2}$ between the second and third hardest jet (left), $\Delta R_{j_2 j_3}$, and the scattering angle of the hardest jet (right), $\theta_{j_1}$,
for $e^+e^-\to d\bar dg +0,1$~Z-bosons.

For all processes, the predictions of \OLTD and \Sherpa{}+OL2 agree within statistical
uncertainties in all bins, both in the bulk of the distributions, where statistical uncertainties are
at (or below) the percent level, and in the kinematic tails.
This demonstrates that the local cancellation of IR singularities holds also at the level of
differential distributions, and that the \OLTD 
 generator can be applied to arbitrary IR-safe observables.

\FloatBarrier

\section{Conclusions}
\label{sec:conclusions}

We have presented a fully numerical NLO generator that combines the
\OpenLoops algorithm with the 
LTD approach.
In this way, for the first time an automated NLO generator
merges virtual and real corrections into a single, locally finite integrand 
in a process-independent way.
The key ingredients of our method are:
\begin{enumerate}
\item asymptotic tadpole expansions to generate local UV subtraction terms
and to cure dual instabilities in the deep UV region;
\item local threshold subtraction terms constructed in the CM frame of the
relevant cuts;
\item a nested subtraction of triple and double cuts in combination with a dedicated 
treatment of the intersections of threshold and IR singularities;
\item loop sectors and loop-momentum reparametrisations 
that align virtual IR singularities with their real
counterparts;
\item global sectors in combination with inverse CS dipole mappings, guaranteeing
the local cancellation of IR singularities between real and virtual contributions.
\end{enumerate}
The resulting integrand is free from singularities, and can be 
integrated through a reweighting of LO event samples, such that the NLO corrections enter as a local, fully differential
$K$-factor.
For $e^+e^-$ processes with up to four jets and up to two $Z$ bosons, we
have found agreement with conventional NLO predictions at the permille
level, both for fiducial cross sections and differential distributions.

Compared to conventional NLO calculations, the presented approach entails a
substantial shift in complexity.
In our approach loop amplitudes are constructed evaluating the \OpenLoops tensor
coefficients on the different LTD poles.
In this way the reduction of tensor integrals to master integrals,
which is one of the numerically most involved ingredients of conventional one-loop
calculations and a well-known source of numerical instabilities, is
entirely avoided.
Moreover, the integrations over the loop momentum and over the phase space of unresolved partons are carried out simultaneously in three dimensions,
 and no real subtraction terms are required.

The presented approach is very flexible. LO samples from any standard generator
can be reweighted to NLO on-the-fly, and arbitrary IR-safe observables can
be analysed with standard \Rivet analyses.
Sector definitions and weights, smearing functions, and loop-momentum parametrisations
involve free parameters that do not affect the results and can be tuned to
improve the efficiency.
The presented implementation leaves ample room for further optimisation,
e.g.~through an adaptive sampling of the loop momentum, quasi-random or machine-learning based integration methods, and a statistical selection of global sectors.
A more detailed discussion of the subtraction of triple cuts, and of their
interplay with IR and spurious singularities, will be presented in a
separate technical publication.

The LTD integrand and local UV subtraction terms are already available
for arbitrary processes in the full Standard Model in \OpenLoops. 
However, the present treatment of IR singularities is restricted to final-state radiation at NLO QCD.
Natural next steps are the extension to initial-state radiation and thus
hadronic collisions, as well as to NLO EW corrections at $e^+e^-$ colliders,
and the matching to parton showers.
More generally, by avoiding master integrals and analytic integrations over
unresolved emissions, the presented approach opens the door towards automated  
fully numerical calculations at NNLO and beyond.

\section*{Acknowledgements}
We would like to thank Dario Kermanschah for insightful discussions, Stefan H\"oche for valuable insight into the partial unweighting in Sherpa, and Christian G\"utschow for \Rivet support. 
This work was supported by the Swiss National Science Foundation (SNSF) under Project Grant No.~200021\_212729,
and by 
the Science and Technology Facilities Council (STFC) under the Consolidated Grants ST/T00102X/1 and ST/C004242/1 (UKRI4242).
We acknowledge the use of computing resources made available by the Cambridge Service for Data Driven Discovery (CSD3), part of which is operated by the University of Cambridge Research Computing on behalf of the STFC DiRAC HPC Facility (www.dirac.ac.uk). The DiRAC component of CSD3 was funded by BEIS capital funding via STFC capital grants ST/P002307/1 and ST/R002452/1 and STFC operations grant ST/R00689X/1. DiRAC is part of the UK National e-Infrastructure.

\appendix

\bibliography{literature}

\end{document}